\documentclass[11pt,twoside]{article}
\usepackage{fancyhdr}
\usepackage[colorlinks,citecolor=blue,urlcolor=blue,linkcolor=blue,bookmarks=false]{hyperref}
\usepackage{amsfonts,epsfig,graphicx}
\usepackage{afterpage}
\usepackage{comment}
\usepackage{amsmath,amssymb,amsthm} 
\usepackage{fullpage}
\usepackage[T1]{fontenc} 
\usepackage{epsf} 
\usepackage{graphics} 
\usepackage{amsfonts,amsmath}
\usepackage{mathtools}
\usepackage{natbib} 
\usepackage{psfrag,xspace}
\usepackage{color,etoolbox}
\usepackage{xcolor}
\usepackage{subcaption} 
\usepackage{dsfont}
\usepackage[page]{appendix}
\usepackage{thmtools}
\usepackage{booktabs}
\usepackage{array}
\usepackage{longtable}
\usepackage{soul} 
\usepackage{enumerate}
\usepackage{pgf,tikz}
\usetikzlibrary{positioning}
\usetikzlibrary{shapes}
\usepackage{pgfplots}
\pgfplotsset{compat=1.18}
\usetikzlibrary{matrix}       
\usetikzlibrary{arrows,shapes,positioning,shadows,trees}

\def\indist{\rightsquigarrow}
\def\ind{\perp\!\!\!\perp}

\newcommand{\var}{\text{var}}

\newcommand{\Pb}{\mathbb{P}}
\newcommand{\Pn}{\mathbb{P}_n}

\newcommand{\E}{\mathbb{E}}
\newcommand{\R}{\mathbb{R}}

\DeclareMathOperator*{\argmin}{arg\,min}
\DeclareMathOperator*{\argmax}{arg\,max}
\DeclareMathOperator{\sgn}{sgn}
\DeclareSymbolFont{bbold}{U}{bbold}{m}{n}
\DeclareSymbolFontAlphabet{\mathbbold}{bbold}
\newcommand{\one}{\mathbbold{1}}
\newtheorem{theorem}{Theorem}
\newtheorem{lemma}{Lemma}
\newtheorem{corollary}{Corollary}
\newtheorem{proposition}{Proposition}

\newtheorem{assumption}{Assumption}

\theoremstyle{definition}
\newtheorem{model}{Model}

\theoremstyle{remark}

\begin{document}
	
	\def\spacingset#1{\renewcommand{\baselinestretch}%
		{#1}\small\normalsize} \spacingset{1}
	
	\raggedbottom
	\allowdisplaybreaks[1]
	
	\renewcommand\thmcontinues[1]{Continued}
	

	\title{\vspace*{-.4in} {Sharp mediation analysis with recanting witnesses \\ }} \author{Alexander W. Levis$^1$ and Matteo Bonvini$^2$ \\  \\ 
		$^1$Center for Causal Inference \\ 
		Department of Biostatistics, Epidemiology, and Informatics \\
		University of Pennsylvania \\
		\\
		$^2$Department of Statistics \\ 
		Rutgers, The State University of New Jersey \\
		\\
		\texttt{alexander.levis@pennmedicine.upenn.edu}; \texttt{mb1662@stat.rutgers.edu}
		\date{} }
	
	\maketitle
	\thispagestyle{empty}
	
	\begin{abstract}
		Causal mediation analysis invariably relies on strong untestable identifying assumptions. The standard approach for point identifying natural direct and indirect effects assumes that there are no \textit{recanting witnesses}, that is, post-treatment confounders of the mediator-outcome relationship---in practice, we argue that one should expect there to be many such variables. Alternatives include replacing estimands with less interpretable but identifiable randomized analogues, or assuming the treatment decomposes into components that do not simultaneously affect the same post-treatment confounders. Here, we pursue partial identification of readily interpretable mediation quantities: (i) natural path-specific effects under a nonparametric structural equation model with independent errors, and (ii) separable effects under a weaker model but assuming that the treatment can be decomposed into two distinct components. Notably, for (ii), we allow both components to impact the same set of post-treatment confounders.
		For path-specific effects, we show that sharp bounds arise as solutions to a challenging optimal transport problem. We provide a general solution by regularizing the bound functionals using entropic optimal transport, and derive flexible, nonparametric efficient estimators for the smoothed bounds. Under the separable effects model, we show that sharp bounds can remain quite uninformative. As a partial remedy, we propose a new, interpretable sensitivity analysis model that can improve inference, and develop nonparametric estimators of the resulting bound quantities. Our development demonstrates the added identifying strength of the cross-world independence assumptions in the independent errors model. Finally, we illustrate the proposed methods in simulations and in the National Job Corps Study, examining pathways from randomized program assignment to year-3 earnings through both first-year potential recanting witnesses and second-year employment.
	\end{abstract}
	
	\bigskip
	
	
	\pagebreak
	
	\section{Introduction}
	Mediation analysis is the subfield of causal inference concerned with mechanism. That is, one often wishes to move beyond the total effect of an exposure on an outcome, and aims to understand \textit{how} this effect operates, say by teasing apart the treatment's independent effects and those that are caused by its intermediate effects on a mediating variable. Indeed, methods for mediation analysis are routinely applied across many fields, including economics, epidemiology, and psychology. Classically, quantitative mediation analysis was pursued in the context of structural equation models, which often impose simple linear models for the variables under study~\citep{wright1921correlation}. Later, \citet{robins1992identifiability} and \citet{pearl2001direct} formalized mediation effects through the language of nested counterfactuals and without the appeal to specific parametric structural models. Notably, these authors introduced \textit{natural} direct and indirect effects, which nonparametrically decompose the total average effect of treatment.

	Without further assumptions, natural direct and indirect effects are not nonparametrically identified when there are post-treatment confounders of the relationship between the mediator and outcome, also referred to as recanting witnesses~\citep{pearl2001direct}. We contend that one should generally expect there to be \textit{many} such post-treatment confounders. For example, \citet{miles2024central} argues that often the mediator-outcome relationship is confounded by earlier measurements or latent values of the mediator itself. More broadly, just as we expect in non-experimental settings for there to be many potential common causes of the treatment and outcome, it would seem perilous to assume that the same will not be true of mediator variables that arise naturally (i.e., that are not subject to direct experimental control).
	
	Once we appreciate the potential presence of recanting witnesses, we may decide to elucidate and measure a sufficient set of these post-treatment confounders. Still, there remain crucial challenges. First, beyond not being point identified, standard natural direct and indirect effects may no longer be of primary scientific interest. Indeed, \textit{path-specific} effects, which decompose the treatment's impacts through and not through both the post-treatment confounders and the mediator, give a more detailed mechanistic account~\citep{avin2005identifiability, shpitser2013counterfactual, diaz2024nonagency}. Second, these path-specific effects are---for the same reasons as the usual natural effects---not point identified in the presence of recanting witnesses. The most common workaround has been the introduction of \textit{randomized interventional effects} for the natural direct and indirect effects~\citep{vanderweele2014effect} or path-specific effects~\citep{diaz2024nonagency}. This approach involves replacing the post-treatment confounders or mediators by cleverly chosen auxiliary random draws (i.e., decoupled from an individual's actual counterfactual values) that match a target distribution. Unfortunately, \citet{miles2023causal} shows that these constructions do not satisfy sharp null or monotonicity properties that allow for a mechanistic interpretation.
	An alternative to this change-of-estimand approach is to derive bounds on natural effects or their path-specific analogues. To our knowledge, the closest result that takes into account measured recanting witnesses is Theorem 2 of~\citet{miles2017natural} which gives sharp bounds for the natural indirect effect under certain conditions, including that the support of the post-treatment confounders is a finite set.
	
	One criticism of natural and analogous path-specific mechanistic effects is that they involve nested counterfactuals that do not correspond to any intervention that could feasibly be implemented in practice. Moreover, in addition to ruling out the presence of recanting witnesses, identification of natural mediation effects relies on so-called \textit{cross-world independence} assumptions that cannot be enforced, even in principle~\citep{pearl2001direct,robins2010alternative}. Thus, one may prefer alternative strategies for mediation analysis that are more interventionist in nature and do not require cross-world independence. One such approach is to target \textit{controlled direct effects}, which are defined in terms of joint interventions on the treatment and the mediator~\citep{robins1992identifiability, pearl2001direct}. Another framework introduced by~\citet{robins2010alternative} attempts to decompose a treatment into components with distinct effects and to estimate the joint effects of different levels of the components; these have more recently been termed \textit{separable effects} \citep{stensrud2021generalized, stensrud2023conditional}. Perhaps unsurprisingly, post-treatment confounders play an important role in determining whether and how separable effects are identified. When the components of treatment affect the same post-treatment confounders, it is known that these estimands are not identified~\citep{robins2022interventionist}, but there is no existing work that characterizes sharp bounds.
	
	In this work, we develop a suite of strategies for probing treatment effect mechanism in the presence of post-treatment confounding. In Section~\ref{sec:overview}, we lay out notation, describe the mediation setting and the structural causal models we will work with, introduce path-specific and separable effects, and motivate the proposed partial identification-based approaches. In Section~\ref{sec:path}, we develop point and partial identification results, and corresponding efficient estimators for path-specific effects under an independent errors model that assumes cross-world independence. In Section~\ref{sec:separable}, we consider instead separable effects under an otherwise relaxed causal model, and provide partial identification results and sensitivity analysis approaches for the case where both treatment components affect the same post-treatment confounders. In Section~\ref{sec:simulation}, we assess the finite-sample performance of the proposed estimators in a set of simulation studies. In Section~\ref{sec:application}, we apply our mediation analysis methodology to the National Job Corps Study to examine pathways from program assignment to average weekly earnings three years later. Finally, we end with a discussion in Section~\ref{sec:discussion}.
	
	\section{Setting, Motivation, and Overview}\label{sec:overview}
	\subsection{Structural Causal Models}
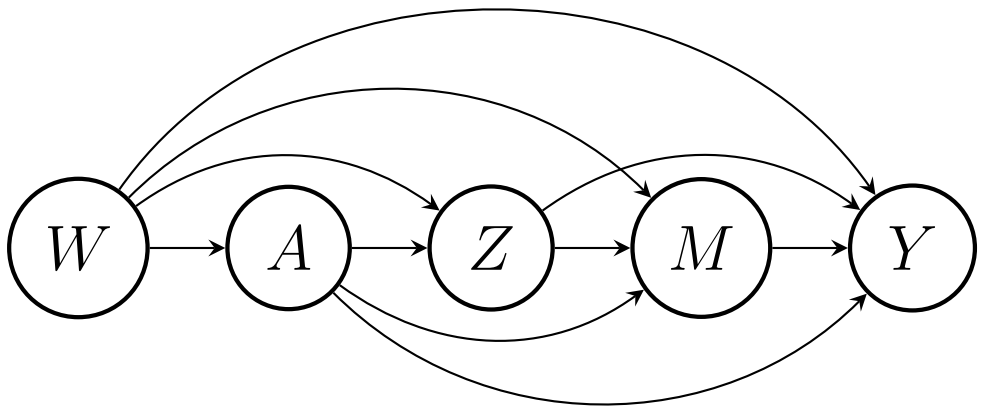
\begin{figure}
		\centering
		\large{\begin{tikzpicture}[%
				->,
				>=stealth,
				node distance=0.5cm,
				pil/.style={
					->,
					thick,
					shorten =2pt,},
				regnode/.style={circle, draw=black, fill=none, thick, minimum size=8mm},
				bluenode/.style={circle, draw=blue, fill=none, thick, minimum size=8mm},
				boxednode/.style={rectangle, draw=black, fill=none, thick, minimum size=8mm},
				leftsplitnode/.style={semicircle, draw=black, fill=none, thick, minimum size=9mm, shape border rotate=90},
				rightsplitnode/.style={semicircle, draw=red, fill=none, thick, minimum size=9mm, shape border rotate=270},
				rednode/.style={circle, draw=red, fill=none, thick, minimum size=8mm},
				redbox/.style={rectangle, draw=red, fill=none, thick, minimum size=8mm},
				]
				\node[regnode] (1) {$W$};
				\node[regnode, right=of 1] (2) {$A$};
				\node[regnode, right=of 2] (3) {$Z$};
				\node[regnode, right=of 3] (4) {$M$};
				\node[regnode, right=of 4] (5) {$Y$};
				\draw [->] (1) to (2);
				\draw [->] (1) to [out=36, in=144] (3);
				\draw [->] (1) to [out=45, in=135] (4);
				\draw [->] (1) to [out=55, in=125](5);
				\draw [->] (2) to (3);
				\draw [->] (2) to [out=324, in=216] (4);
				\draw [->] (2) to [out=315, in=225] (5);
				\draw [->] (3) to (4);
				\draw [->] (3) to [out=36, in=144] (5);
				\draw [->] (4) to (5);
		\end{tikzpicture}}
		
		\caption{Directed acyclic graph corresponding to nonparametric structural equation model with post-treatment confounding.}
		\label{fig:DAG}
	\end{figure}

	Consider the mediation analysis setting where we observe the ordered vector of measurements $O = (W, A, Z, M, Y) \sim \mathbb{P}$, where $W \in \mathcal{W} \subseteq \mathbb{R}^d$ are baseline covariates, $A \in \mathcal{A}$ is a treatment or exposure, $Z \in \mathcal{Z} \subseteq \mathbb{R}^q$ a set of post-treatment covariates, $M \in \mathcal{M}$ a mediator, and $Y \in \mathcal{Y} \subseteq \mathbb{R}$ a scalar outcome variable of interest. We consider the case that $A$ is discrete, namely that $\mathcal{A}$ is a finite set, but note that our identification results generalize beyond this case.
	We will assume the existence of all counterfactual variables $Z(a), M(a,z), Y(a, z, m)$, for $(a, z, m) \in \mathcal{A} \times \mathcal{Z} \times \mathcal{M}$, by way of the following nonparametric structural equation model~\citep{pearl2009}: we assume that there exist functions $f_Z, f_M, f_Y$ and auxiliary variables $\epsilon_Z, \epsilon_M, \epsilon_Y$ such that
	\[Z = f_Z(W, A, \epsilon_Z), \, M = f_M(W, A, Z, \epsilon_M), \, Y = f_Y(W, A, Z, M, \epsilon_Y).\]
	This structural model is illustrated via a directed acyclic graph (DAG) in Figure~\ref{fig:DAG}. In the context of this model, counterfactuals are defined by recursively setting previously intervened upon variables to their set values in subsequent structural equations. In particular, this implies the existence of nested counterfactuals, e.g., 
	\begin{align*}
		Y(a, M(a')) &= f_Y(W, a, Z(a), M(a', Z(a')), \epsilon_Y) \\
		&= f_Y(W, a, f_Z(W, a, \epsilon_Z), f_M(W, a', f_Z(W, a', \epsilon_Z), \epsilon_M), \epsilon_Y) \\
		&\equiv Y(a, Z(a), M(a', Z(a'))),
	\end{align*}
	for $a, a' \in \mathcal{A}$. We can similarly obtain $Y(a_1, Z(a_2), M(a_4, Z(a_3)))$ for any $a_1, a_2, a_3, a_4 \in \mathcal{A}$ through analogous recursive substitutions. Moreover, this assumed modularity encodes the usual consistency assumptions, e.g., $Y(a,z,m) = Y$ when $A = a, Z = z, M = m$. The following two models---the nonparametric structural equation model with independent errors (NPSEM-IE) of \citet{pearl2009}, and the finest fully randomized causally interpretable structured tree graph (FFRCISTG) of \citet{robins1986new, robins2010alternative}---are commonly adopted and augment the above structural equations with additional independence assumptions.
	
	\begin{model}[NPSEM-IE]
		The variables $(A, \epsilon_Z, \epsilon_M, \epsilon_Y)$ are mutually independent conditional on $W$.
	\end{model}
	
	\begin{model}[FFRCISTG]
		For any $(a, z, m) \in \mathcal{A} \times \mathcal{Z} \times \mathcal{M}$, the single-world counterfactuals $\{A, Z(a), M(a, z), Y(a, z, m)\}$ are mutually independent conditional on $W$.
	\end{model}
	
	\noindent Both models essentially encode that there are no unmeasured common causes of the measured variables, i.e., that any additional variation beyond the effects of the previous variables is ``exogenous''. The NPSEM-IE, however, is stronger, and implies the FFRCISTG; namely, as pointed out for example by~\citet{miles2023causal}, the NPSEM-IE is equivalent to the assumption that $A, \{Z(a): a \in \mathcal{A}\}, \{M(a, z): a \in \mathcal{A}, z \in \mathcal{Z}\}, \{Y(a, z, m): a \in \mathcal{A}, z \in \mathcal{Z}, m \in \mathcal{M}\}$ are mutually independent given $W$. This distinction is particularly important in the context of mediation analysis, as the NPSEM-IE implies so-called cross-world independencies, e.g., $Y(a, z, m) \ind M(a', z') \mid W$, where $a \neq a'$ and/or $z \neq z'$. 
	
	\subsection{Path-Specific Effects with a Binary Treatment}\label{sec:path-intro}
	Acknowledging the crucial causal role of post-treatment confounders $Z$, we may be interested in decomposing the total effect of treatment along all paths from $A$ to $Y$. If treatment is binary (i.e., $\mathcal{A} = \{0,1\}$), we may follow~\citet{diaz2024nonagency} and consider: 
	\[\mathbb{E}(Y(a = 1) -Y(a = 0)) = \chi_{P_1} + \chi_{P_2} + \chi_{P_3} + \chi_{P_4},\]
	where
	\begin{align*}
		\chi_{P_1} &= \mathbb{E}(Y(1, Z(1), M(1, Z(1))) - Y(0, Z(1), M(1, Z(1)))), \\
		\chi_{P_2} &= \mathbb{E}(Y(0, Z(1), M(1, Z(1))) - Y(0, Z(0), M(1, Z(1)))), \\
		\chi_{P_3} &= \mathbb{E}(Y(0, Z(0), M(1, Z(1))) - Y(0, Z(0), M(1, Z(0)))), \\
		\chi_{P_4} &= \mathbb{E}(Y(0, Z(0), M(1, Z(0))) - Y(0, Z(0), M(0, Z(0)))).
	\end{align*}
	The paths $P_j$, $j\in \{1,2,3,4\}$ in the subscripts have different interpretations: these are effects along the paths $P_1: A \to Y$, $P_2: A \to Z \to Y$, $P_3: A \to Z \to M \to Y$, and $P_4: A \to M \to Y$. Moreover, these are referred to as \textit{natural} path-specific effects, and they encode a very intuitive notion of mechanism along these paths that preserves individual-level transmission of effects from $A$ to $Y$. For instance, we would naturally say that there is an effect along the path $P_2$ if there exist individuals for which a change in $A$ would result in a change in $Z$, and for the same individuals this would in turn result in a change in $Y$, while keeping $M$ ``fixed'' at a natural reference value~\citep{miles2023causal}, e.g., $Z(0) \neq Z(1)$ and $Y(0, Z(1), M(1, Z(1))) \neq Y(0, Z(0), M(1, Z(1)))$. Indeed, this intuition motivates the path-specific sharp null criterion developed in~\citet{diaz2024nonagency}.
	
	As we will see below in Proposition~\ref{prop:point_identification}, $\chi_{P_1}$ and $\chi_{P_4}$ are point identified under the NPSEM-IE. Only $\mathbb{E}(Y(0, Z(0), M(1, Z(1))))$ is not identified, due to a mismatch in the counterfactual $Z(a)$ in its direct role in affecting $Y$ and its indirect role through $M$. Consequently, $\chi_{P_2}$ and $\chi_{P_3}$ are not point identified from the observed data distribution alone under the NPSEM-IE. Due to this lack of identifiability, \citet{diaz2024nonagency} introduced \textit{randomized interventional analogues} of these path-specific effects, building on the ideas of~\citet{vanderweele2014effect}. In particular, \citet{diaz2024nonagency} defined
	\begin{align*}
		\widetilde{\chi}_{P_2} &= \mathbb{E}(Y(0, Z(1), M(1, \widetilde{Z}_1)) - Y(0, Z(0), M(1, \widetilde{Z}_1))), \\
		\widetilde{\chi}_{P_3} &= \mathbb{E}(Y(0, \widetilde{Z}_0, M(1, Z(1))) - Y(0, \widetilde{Z}_0, M(1, Z(0)))),
	\end{align*}
	where for $a \in \{0,1\}$, $\widetilde{Z}_a$ is an auxiliary (i.e., independent) random draw from the distribution of $Z(a) \mid W$, or equivalently the identified distribution $Z \mid W, A = a$, under the causal model. By decoupling the two conflicting post-treatment confounder distributions, these estimands only depend on the joint distribution of $(Z(0), Z(1)) \mid W$ through their identified marginals. As such, $\widetilde{\chi}_{P_2}$ and $\widetilde{\chi}_{P_3}$ are point identified. 
	
	Despite the advantage of point identification, however, the interpretation of $\widetilde{\chi}_{P_2}$ and $\widetilde{\chi}_{P_3}$ is subtle. First, one cannot, in general, decompose the total treatment effect as the sum of $\chi_{P_1}$, $\widetilde{\chi}_{P_2}$, $\widetilde{\chi}_{P_3}$, and $\chi_{P_4}$. \citet{diaz2024nonagency} shows that the gap between the total effect and this sum is zero when $Z$ is in fact not an intermediate confounder, but beyond such special cases, not much has been determined. Second, the estimands themselves involve complex, stochastic interventions. For example $\mathbb{E}(Y(0, Z(0), M(1, \widetilde{Z}_1)))$ is the mean outcome under an intervention that sets $A$ to 0, and $M$ to the value it would take when setting $A$ to 1 and $Z$ to an independent random draw from the distribution of $Z \mid W, A = 1$. By nature of this last stochastic component, $(Z(0), \widetilde{Z}_1)$ may be quite different from the ``natural'' pair $(Z(0), Z(1))$, or possibly a value altogether outside the joint distribution of $(Z(0), Z(1))\mid W$. Correspondingly, the reference $M$ value in $\widetilde{\chi}_{P_2}$, $M(1, \widetilde{Z}_1)$, may differ substantially from the natural reference value for $M$ in $\chi_{P_2}$, $M(1, Z(1))$. As an illustration of the subtle interpretation of these randomized interventional effects, in Section~\ref{sec:toy-example} we describe a simple data generating scenario where the signs of the natural path-specific effects are identified, but are opposite to their interventional counterparts.

	\subsection{Bounds for Binary Mediators: Introduction to Optimal Transport}\label{sec:binary-mediator}
	Here, we illustrate the general strategy for partial identification of $\chi_{P_2}$ and $\chi_{P_3}$ introduced in Section~\ref{sec:path-intro}. Suppose now for simplicity that there are no baseline covariates (i.e., $W = \emptyset$), so we omit $W$ from the regression arguments, and again that $A$ is binary. By consistency, we have
	\begin{align*}
		\mathbb{E}(Y(0, Z(0), M(1, Z(1))))
		&= \int\!\!\!\!\int \mu_{0}^*(z, m) \, d\mathbb{P}_{M(1, z') \mid Z(0)=z, Z(1)=z'}(m) \, d\mathbb{P}_{Z(0), Z(1)}(z,z'),
	\end{align*}
	where $\mu_{a}^*(z, m) = \mathbb{E}(Y(a, z, m) \mid Z(0) = z, Z(1) = z', M(1, z') = m)$. The NPSEM-IE further implies, under sufficient support conditions that \[d\mathbb{P}_{M(1, z') \mid Z(0)=z, Z(1)=z'}(m) \equiv d\mathbb{P}_{M \mid A = 1, Z = z'}(m),\]
	and $\mu_{a}^*(z, m) = \mathbb{E}(Y \mid A = a, Z = z, M = m) \eqqcolon \mu_{a}(z, m)$. The only remaining unknown quantity is the joint distribution of $(Z(0), Z(1))$. But notice that while the dependence structure is completely unidentified, the marginals of this joint distribution are determined by $\mathbb{P}$, i.e., $d\mathbb{P}_{Z(a)}(z) \equiv d\mathbb{P}_{Z \mid A = a}(z)$, for $a \in \{0,1\}$.
	
	From this discussion, we can see that non-trivial partial identification of the challenging mean counterfactual functional, $\mathbb{E}(Y(0, Z(0), M(1, Z(1)))) $, is possible. To fix ideas, we will further assume that $M$ is binary---this assumption and the requirement that $A$ is binary will be relaxed in Section~\ref{sec:path}. Letting $\eta_{1\mid a}(z) = \mathbb{P}(M = 1 \mid A = a, Z = z)$, and $\mathcal{J}_{0,1}$ be the set of joint distributions that have marginals $\mathbb{P}_{Z \mid A = 0}, \mathbb{P}_{Z \mid A = 1}$, sharp bounds on $\mathbb{E}(Y(0, Z(0), M(1, Z(1))))$ are obtained by the following optimization problems:
	\[\operatorname*{inf/sup}_{\Gamma \in \mathcal{J}_{0,1}} \int \big[\mu_{0}(z, 0)\{1 - \eta_{1\mid 1}(z')\} + \mu_{0}(z, 1)\eta_{1\mid 1}(z')\big] \, d\Gamma(z,z').\]
	This is an example of a Monge-Kantorovich optimal transport problem~\citep{monge1781memoire, kantorovich1942translocation}: minimizing an expected cost depending on $(z,z')$ subject to known marginal distributions for $z$ and $z'$. In this case, since $\int \mu_{0}(z, 0) \, d\Gamma(z,z') = \mathbb{E}(\mu_{0}(Z, 0) \mid A = 0)$ for any $\Gamma \in \mathcal{J}_{0,1}$, it suffices to solve
	\[\operatorname*{inf/sup}_{\Gamma \in \mathcal{J}_{0,1}} \int  \{\mu_{0}(z, 1) - \mu_{0}(z, 0)\}\eta_{1\mid 1}(z') \, d\Gamma(z,z').\]
	This is a particularly nice one-dimensional transport problem where the solutions take a known closed-form: letting $U \overset{d}{=} \{\mu_{0}(Z, 1) - \mu_{0}(Z, 0)\} \mid A = 0$ and $V \overset{d}{=} \eta_{1\mid 1}(Z) \mid A = 1$ with quantile functions $F_U^{-1}$ and $F_V^{-1}$, \citet{ruschendorf1983solution} shows via rearrangement arguments that the infimum and supremum are attained at $\int_0^1 F_U^{-1}(t) F_V^{-1}(1 - t) \, dt$ and $\int_0^1 F_U^{-1}(t) F_V^{-1}(t) \, dt$, respectively. The upper (lower) bound is attained by a comonotone (countermonotone) coupling between $U$ and $V$. Beyond this binary mediator case, closed form solutions will no longer generally be available, but in Section~\ref{sec:path} we will show that similar optimal transport problems characterize sharp bounds on path-specific effects under the NPSEM-IE.
	
	\subsection{Motivating Example}\label{sec:toy-example}
	
\begin{figure}[ht]
		\centering
		\includegraphics[width=0.95\linewidth]{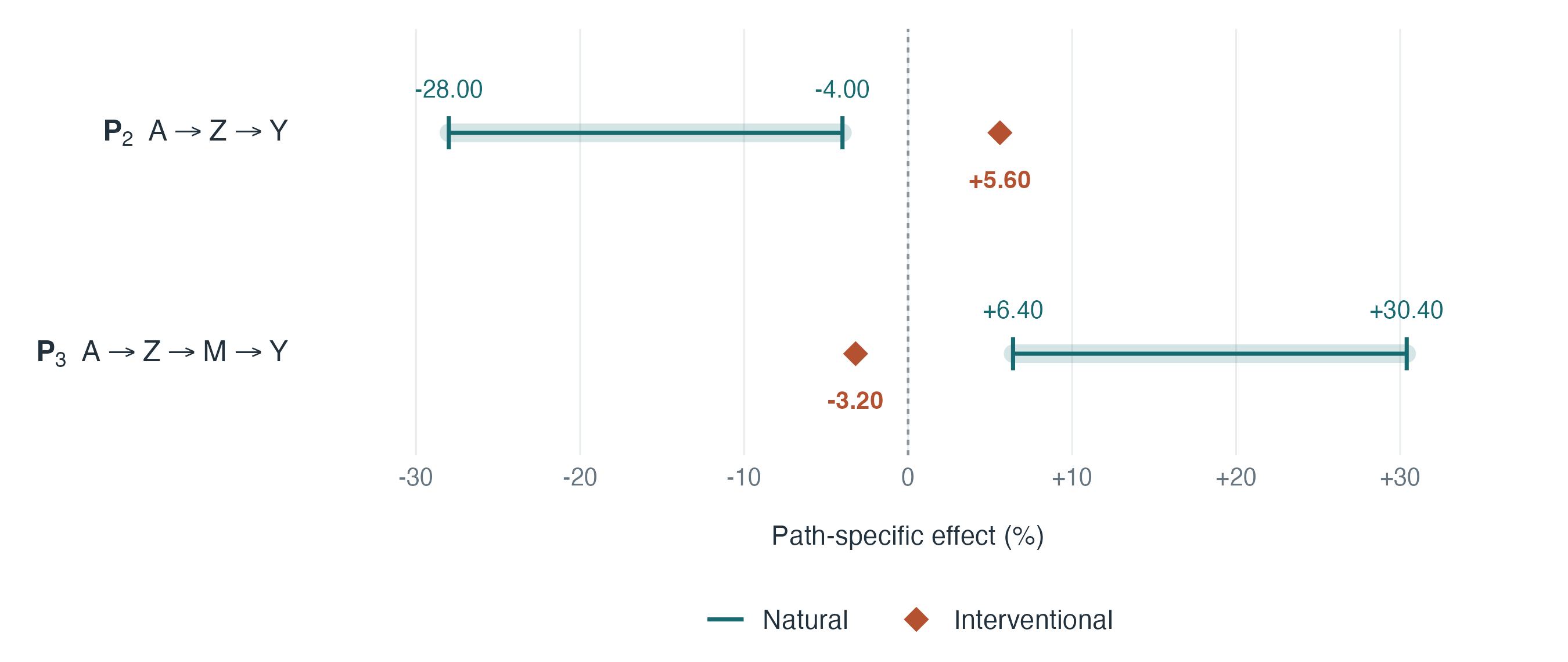}  \caption{Comparison of bounds on natural path specific effects and their point identified interventional analogues in an illustrative data generating scenario.}
		\label{fig:toy-example}
	\end{figure}

	To motivate the proposed partial identification-based  approach, let us consider a setting with no covariates, and binary treatment, recanting witness, mediator, and outcome. In particular, consider the following structural model which satisfies the NPSEM-IE: draw $A \sim \mathrm{Bernoulli}(0.5)$, independent of $\epsilon_Z, \epsilon_M, \epsilon_Y \overset{\mathrm{iid}}{\sim} \mathrm{Uniform}(0,1)$, and
	\begin{align*}
		Z &= (1 - A)\one(\epsilon_Z < 0.30) + A \one(\epsilon_Z \in (0.15, 0.85)), \\
		M &= \one(\epsilon_M < 0.1 + 0.8Z), \\
		Y &= \one(\epsilon_Y < 0.1 + 0.8Z + 0.2M - ZM).
	\end{align*}
	This structural model induces the following observed data distribution on $(A, Z, M, Y)\sim \mathbb{P}$: 
	\begin{align*}
		A &\sim \mathrm{Bernoulli}(0.5), \\
		Z \mid A &\sim \mathrm{Bernoulli}(0.3 + 0.4A), \\
		M \mid A, Z &\sim \mathrm{Bernoulli}(0.1 + 0.8Z), \\
		Y \mid A, Z, M &\sim \mathrm{Bernoulli}(0.1 + 0.8Z + 0.2M - ZM).
	\end{align*}
	From $\mathbb{P}$, we can derive the sharp bounds on the $P_2$ and $P_3$ natural path-specific effects, $\chi_{P_2}$ and $\chi_{P_3}$, using the approach in Section~\ref{sec:binary-mediator}. These are illustrated in Figure~\ref{fig:toy-example}, along with the point identified randomized interventional analogues proposed by~\citet{diaz2024nonagency}, $\widetilde{\chi}_{P_2}$ and $\widetilde{\chi}_{P_3}$.

	This example is striking for at least two reasons. First, despite the lack of point identification of the natural path-specific effects, the bounds for both estimands exclude zero, and hence the correct direction of the effects can be inferred. Second, the values of the interventional analogues for these two paths are not contained within the bounds of the natural effects. Stranger yet, in this example, neither analogue recovers the appropriate sign for its corresponding natural effect. For $P_3$, it is straightforward to verify that \[Y(0, Z(0), M(1, Z(1))) - Y(0, Z(0), M(1, Z(0))) \geq 0\] for all individuals, yet $\widetilde{\chi}_{P_3}$ is negative. This mismatch reflects the very different interpretation that these interventional analogues possess relative to their natural counterparts. In our view, the natural path-specific effects are typically of primary scientific interest, and as such one will likely be tempted to ascribe their interpretation to their interventional analogues; this example should serve as a cautionary tale. In parallel work, motivated by the similar pursuits of~\citet{miles2023causal}, we study the general mediation properties of these interventional analogues.
	
	\subsection{Overview of Separable Effects}\label{sec:sep-intro}
	
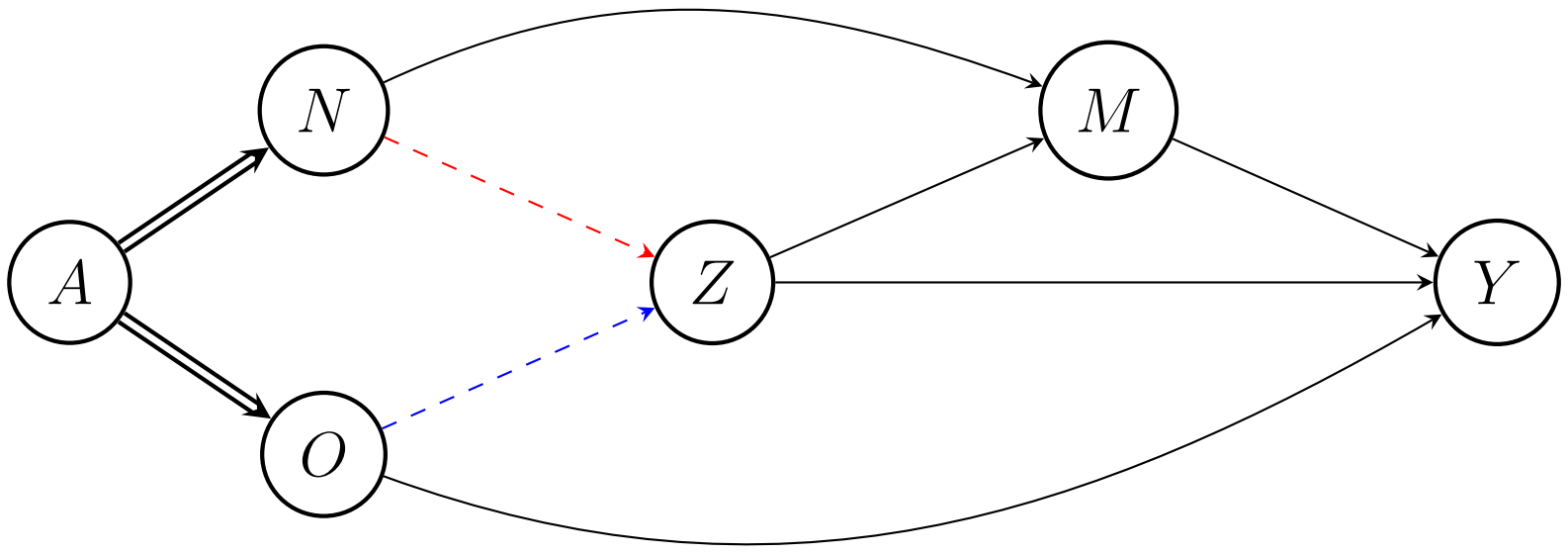
\begin{figure}
		\centering
		\large{\begin{tikzpicture}[%
				->,
				>=stealth,
				node distance=0.5cm,
				pil/.style={
					->,
					thick,
					shorten =2pt,},
				regnode/.style={circle, draw=black, fill=none, thick, minimum size=8mm},
				bluenode/.style={circle, draw=blue, fill=none, thick, minimum size=8mm},
				boxednode/.style={rectangle, draw=black, fill=none, thick, minimum size=8mm},
				leftsplitnode/.style={semicircle, draw=black, fill=none, thick, minimum size=9mm, shape border rotate=90},
				rightsplitnode/.style={semicircle, draw=red, fill=none, thick, minimum size=9mm, shape border rotate=270},
				rednode/.style={circle, draw=red, fill=none, thick, minimum size=8mm},
				redbox/.style={rectangle, draw=red, fill=none, thick, minimum size=8mm},
				]
				\node[regnode] (A) at (-4.3,0) {$A$};
				\node[regnode] (N) at (-2.6,1.15) {$N$};
				\node[regnode] (O) at (-2.6,-1.15) {$O$};
				
				\node[regnode] (Z) at (0,0) {$Z$};
				\node[regnode] (M) at (2.65,1.15) {$M$};
				\node[regnode] (Y) at (5.25,0) {$Y$};
				
				\draw [=>, thick, double, double distance=1.2pt] (A) to (N);
				\draw [=>, thick, double, double distance=1.2pt] (A) to (O);
				
				\draw [dashed, red, ->] (N) to (Z);
				\draw [dashed, blue, ->] (O) to (Z);
				
				\draw [->] (N) to [out=25, in=160] (M);
				\draw [->] (Z) to (M);
				\draw [->] (Z) to (Y);
				\draw [->] (M) to (Y);
				\draw [->] (O) to [out=-20, in=210] (Y);
		\end{tikzpicture}}
		
		\caption{Separable effects directed acyclic graph. The treatment $A$ deterministically decomposes (denoted by double-lined arrows) into components $N$ and $O$. Both components may (depending on the presence of the {\color{red} red} or {\color{blue} blue} arrow) affect the recanting witness $Z$, which affects both the mediator $M$ and outcome $Y$; in addition, $N$ causes $M$, $M$ causes $Y$, and $O$ causes $Y$ directly.}
		\label{fig:separable-effects-dag}
	\end{figure}

	Point and partial identification of the path-specific effects laid out previously depend heavily on the cross-world independence assumptions embedded in the NPSEM-IE. An emerging interventionist alternative for probing causal mechanisms is the separable effects framework, which assumes only the FFRCISTG. The framework additionally assumes, in lieu of additional independence conditions,  that the treatment consists of two components, where one directly affects the outcome and one only affects the outcome through an intermediate effect on a mediator. The DAG in Figure~\ref{fig:separable-effects-dag} depicts this model, particularly when one suspects post-treatment confounding by $Z$. For the sake of clarity, the illustration omits baseline confounders $W$, but one can interpret this model as holding within levels of $W$; equivalently, arrows from $W$ to each of $A$, $Z$, $M$, $Y$ are implicitly included.
	
	In this setting, interest lies in estimating $\psi_{aa'} = \mathbb{E}(Y(n = a, o = a'))$ for $a, a' \in \mathcal{A}$, i.e., the joint effect had treatment components $N$ and $O$ been set to $a$ and $a'$, respectively. The apparent challenge is that, in the present data-generating context, it deterministically holds that $N = O = A$. As such, it is clear that $\psi_{aa'}$ may be identified when $a = a'$, but not otherwise. Nevertheless, $\psi_{aa'}$ for $a \neq a'$ represents a target of great practical interest for the purposes of \textit{designing} new interventions, e.g., if $\psi_{10} \geq \psi_{11}$ and larger outcomes are favorable, one will be motivated to design a new version of treatment that ``removes'' the impact of $o = 1$.
	
	\citet{robins2022interventionist} studied these separable effects under the FFRCISTG model for the DAG in Figure~\ref{fig:separable-effects-dag}. They showed that $\psi_{aa'}$ is point identified when $a \neq a'$, either in the absence of the arrow from $N$ to $Z$, or alternatively in the absence of an arrow from $O$ to $Z$. In the former case, $\psi_{aa'}$ looks like a component of the path-specific effect along $A \to M \to Y \equiv A \!\!\! \implies \!\!\! N \to M \to Y$, and similarly for the latter case but the effect is along $A \to Y \equiv A  \!\! \implies \!\! O \to Y$. While these are important special cases, it may be that both treatment components affect $Z$, in which case~\citet{robins2022interventionist} notes that point identification of $\psi_{aa'}$ fails. In our view, the outright exclusion of an arrow from one component of treatment to the post-treatment confounders often represents a very strong substantive assumption. We therefore, in Section~\ref{sec:separable}, consider strategies for partial identification of $\psi_{aa'}$ and sensitivity analysis for these effects when both $N$ and $O$ affect $Z$.
	
	\subsection{Notation}
	We use $\one$ for the indicator function and $P\ll Q$ for absolute continuity of $P$ with respect to $Q$. For nonnegative sequences, $a_n\lesssim b_n$ means $a_n\leq Cb_n$ for a constant $C$ independent of $n$. We write $\Pb f=\int f(o) d\Pb(o)$ and $\Pn f=n^{-1}\sum_{i=1}^n f(O_i)$. For simplicity, we present the estimators with nuisance functions estimated on a training sample $D^n$ independent of the observations used to evaluate them. Cross-fitting can be used to restore the efficiency lost through sample splitting by rotating the training and evaluation samples across folds and averaging the resulting estimates. The outcome regression and, for discrete $M$, mediator probabilities are
	\begin{align*}
		\mu_a(W,Z,M) = \E(Y\mid A=a,W,Z,M) \quad \text{and} \quad \eta_{m\mid a}(W,Z) = \Pb(M=m\mid A=a,W,Z).
	\end{align*}
	For $S=(W,Z)$ or $(W,Z,M)$, we write $\lambda_a(s)=\Pb(A=a\mid S=s)$, with the conditioning variables implicit from its arguments. For the propensity score conditional only on $W$, we write $\lambda_a^\dagger(w)=\Pb(A=a\mid W=w)$. For a scalar function $f$ of $S$, let us define $ \|f\|_{2,S}^2=\int f(s)^2d\Pb(s)$ and $\|f\|_{2,P}^2=\Pb f^2$ when $S = O$. Thus $\|\cdot\|_{2,W}$, $\|\cdot\|_{2,WZ}$, and $\|\cdot\|_{2,WZM}$ specify which variables are integrated out. Arguments are suppressed inside norms when identified by their subscripts; undaggered propensity functions in $\|\cdot\|_{2,WZ}$ and $\|\cdot\|_{2,WZM}$ condition on $(W,Z)$ and $(W,Z,M)$, respectively. For vector-valued functions, we replace the square by the squared Euclidean norm. We write $\|f\|_\infty$ for the supremum norm over the domain of $f$.

    Throughout the estimation results, we assume that there exists a constant $c>0$, independent of the sample size, such that all true probabilities appearing in the denominators of inverse-probability weighting factors are bounded below by $c$ on their relevant supports. We assume that the corresponding estimated probabilities satisfy the same uniform lower bound with probability tending to one.
	
	\section{Path-Specific Effects under Cross-World Independence}\label{sec:path}
	Under the NPSEM-IE, we study identification and estimation of the mean nested counterfactual functionals
	\[
	\psi_{\overline a}=\E(Y(a_1,Z(a_2),M(a_4,Z(a_3)))), \qquad \overline a=(a_1,a_2,a_3,a_4)\in\mathcal A^4.
	\]
	Table~\ref{tab:effect-notation} summarizes path-specific and natural effects as contrasts of $\psi_{\overline a}$. Here $a_0$ denotes a reference treatment level; the natural effects compare $a$ with $a_0$.
	
	\begin{center}
		\begin{minipage}{\linewidth}
        \captionsetup{type=table}
			\centering
			\caption{Examples of effects expressed as contrasts of $\psi_{\overline a}$.}
			\label{tab:effect-notation}
			\small
			\setlength{\tabcolsep}{4pt}
			\renewcommand{\arraystretch}{1.25}
			\begin{tabular}{@{}l@{\hspace{2em}}l@{}}
				\toprule
				Effect & Contrast of $\psi$ \\
				\midrule
				$A\to Y$ & $\psi_{(a_1,a_2,a_3,a_4)}-\psi_{(a_0,a_2,a_3,a_4)}$ \\
				\addlinespace
				$A\to Z\to Y$ & $\psi_{(a_1,a_2,a_3,a_4)}-\psi_{(a_1,a_0,a_3,a_4)}$ \\
				\addlinespace
				$A\to Z\to M\to Y$ & $\psi_{(a_1,a_2,a_3,a_4)}-\psi_{(a_1,a_2,a_0,a_4)}$ \\
				\addlinespace
				$A\to M\to Y$ & $\psi_{(a_1,a_2,a_3,a_4)}-\psi_{(a_1,a_2,a_3,a_0)}$ \\
				\addlinespace
				Pure/natural direct effect & $\psi_{(a,a,a_0,a_0)}-\psi_{(a_0,a_0,a_0,a_0)}$ \\
				\addlinespace
				(Total) natural indirect effect & $\psi_{(a,a,a,a)}-\psi_{(a,a,a_0,a_0)}$ \\
				\bottomrule
			\end{tabular}
		\end{minipage}
	\end{center}
	In the following we consider both point and partial identification of $\psi_{\overline{a}}$, as well as estimators based on efficient influence functions (EIFs) and semiparametric efficiency theory. Table~\ref{tab:results-summary} summarizes the main identification results, influence-function formulas, and $\sqrt n$-consistency and asymptotic normality ($\sqrt n$-CAN) results contained in our manuscript. The last row of the table concerns the sensitivity analysis for separable effects that we propose in Section \ref{sec:separable}.
	
	\begin{center}
		\begin{minipage}{\linewidth}
        \captionsetup{type=table}
			\centering
			\caption{Summary of identification, influence functions, and asymptotic results.$^\dagger$}
			\label{tab:results-summary}
			\small
			\setlength{\tabcolsep}{3pt}
			\renewcommand{\arraystretch}{1.3}
			\begin{tabular}{@{}llllll@{}}
				\toprule
				Estimand & Z-type & M-type & Identification & EIF & $\sqrt n$-CAN \\
				\midrule
				$\E(Y(a_1,Z(a_2),M(a_3,Z(a_2))))$ & Arbitrary & Arbitrary & Proposition~\ref{prop:point_identification} & \eqref{eq:if-point-identified} & Theorem~\ref{thm:estimator_point_identified} \\
				\addlinespace
				\begin{tabular}[t]{@{}l@{}}$\E(Y(a_1,Z(a_2),M(a_4,Z(a_3))))$,\\$a_2\neq a_3$\end{tabular} & Discrete & Arbitrary & Proposition~\ref{prop:population_bounds} & \eqref{eq:if-discreteZ-bounds} & Theorem~\ref{thm:estimator_bounds_discreteZ} \\
				\addlinespace
				\begin{tabular}[t]{@{}l@{}}$\E(Y(a_1,Z(a_2),M(a_4,Z(a_3))))$,\\$a_2\neq a_3$\end{tabular} & Arbitrary & Binary & Proposition~\ref{prop:population_bounds_binaryM} & \eqref{eq:if-binary-bounds} & Theorem~\ref{thm:estimator_bounds_bivariateM} \\
				\addlinespace
				\begin{tabular}[t]{@{}l@{}}$\E(Y(a_1,Z(a_2),M(a_4,Z(a_3))))$,\\$a_2\neq a_3$\end{tabular} & Arbitrary & Discrete & Proposition~\ref{prop:population_bounds_discreteM} & \eqref{eq:if-discrete-bounds} & Theorem~\ref{thm:estimator_bounds_discreteM} \\
				\addlinespace
				$\E(Y(n=a,o=a'))$, $a\neq a'$ & Arbitrary & Arbitrary & Propositions~\ref{prop:sep-partial} and~\ref{prop:sep-sens-bounds} & \eqref{eq:if-separable-bounds} & Theorems~\ref{thm:sep-sens-sharpness} and~\ref{thm:sep-sens-wald-validity} \\
				\bottomrule
			\end{tabular}
			\par\smallskip
			\begin{minipage}{\linewidth}
				\footnotesize
				$^\dagger$The cited formulas for the EIFs are for the uncentered versions. For partially identified estimands, the EIF column refers to the bounds: the sharp bounds for discrete recanting witnesses or binary mediators, the $\epsilon$-regularized bounds for discrete mediators and the sensitivity bounds for separable effects. Theorem~\ref{thm:sep-sens-wald-validity} establishes Wald validity under quantile misspecification, without requiring $\sqrt n$-CAN at the sharp bounds. 
			\end{minipage}
		\end{minipage}
	\end{center}
	\subsection{Point identification}
	We first establish that if $a_2 = a_3$, the functional $\psi_{\overline{a}}$ is point identified under the NPSEM-IE; otherwise it generally can only be partially identified. 
	
	\begin{proposition}\label{prop:point_identification}
		Under the NPSEM-IE, and assuming that (i) $a_1, a_2, a_4 \in \mathrm{supp}(A \mid W)$, (ii) $\mathbb{P}_{Z \mid W, A = a_2} \ll \mathbb{P}_{Z \mid W, A = a_4}$, and (iii) $\mathbb{P}_{Z \mid W, A = a_2}(dz)\mathbb{P}_{M \mid W, A = a_4, Z = z}(dm)\ll \mathbb{P}_{Z,M \mid W, A = a_1}(dz,dm)$, with probability 1,
		it holds that
		\begin{align*}
			\E(Y(a_1, Z(a_2), M(a_4, Z(a_2)))) =  \E\left(\E\left(\E\left(\mu_{a_1}(W, Z, M) \mid W, A = a_4, Z\right) \mid W, A = a_2\right)\right).
		\end{align*}
	\end{proposition}

	The identified functional in Proposition~\ref{prop:point_identification} was previously studied by~\citet{liu2025general} and  \citet{vo2026recanting}. Our primary focus is on the more challenging problem of identifying (and later estimating) bounds on the partially identified $\E(Y(a_1, Z(a_2), M(a_4, Z(a_3))))$ when $a_2 \neq a_3$, which we tackle in Section \ref{sec:partial_ID}.
	
	In Appendix \ref{app:point_ID_EIF}, we prove Proposition \ref{prop:point_identification} and provide the EIF of the identified functional $\psi_{\overline{a}}$ for $a_2 = a_3$ in a nonparametric model. One-step estimators based on the EIF yield error decompositions where the nuisance estimation error is second-order, which greatly facilitates inference~\citep{kennedy2024semiparametric}. We note that our estimation strategy for this functional differs slightly from existing approaches: \citet{vo2026recanting} require estimation of conditional densities for the post-treatment confounders and mediator, whereas~\citet{liu2025general} propose an estimator based on Riesz learning to circumvent this issue. By contrast, through a simple reparametrization, we obtain second-order nuisance error compatible with a straightforward one-step estimation strategy, and without the need to estimate conditional densities.
	
	\subsection{Partial identification}\label{sec:partial_ID}
	The focus of this section is partial identification and efficient estimation of bounds on $\psi_{\overline{a}}$ when $a_2 \neq a_3$.  The following proposition characterizes the population-level bounds.
	\begin{proposition}\label{prop:population_bounds}
		Let $\mathcal{J}_{w, a_2, a_3}$ denote the set of couplings with first marginal $\mathbb{P}_{Z \mid A = a_2, W = w}$ and second marginal $\mathbb{P}_{Z \mid A = a_3, W = w}$, where $a_2 \neq a_3$. Define the ``cost'' function
		\begin{align*}
			& c_{w, a_1, a_4}(z, z') = \E\left(\mu_{a_1}(w, z, M) \mid A = a_4, Z = z', W = w\right).
		\end{align*}
		Under the NPSEM-IE, suppose the following positivity conditions hold:
        \begin{enumerate}[(i)]
\item $a_1,a_2,a_3,a_4\in\mathrm{supp}(A\mid W=w)$;
\item $\mathbb P_{Z\mid W=w,A=a_3}\ll\mathbb P_{Z\mid W=w,A=a_4}$;
\item for every $\Gamma\in\mathcal J_{w,a_2,a_3}$,
\[
 \mathbb P_{Z\mid W=w,A=a_2}(dz)
 \left\{\int_{\mathcal Z}
   \mathbb P_{M\mid W=w,A=a_4,Z=z'}(dm)\,\Gamma(dz'\mid z)
 \right\}
 \ll \mathbb P_{Z,M\mid W=w,A=a_1}(dz,dm),
\]
where $\Gamma(dz'\mid z)$ is the conditional law of the second coordinate
given the first under $\Gamma$.
\end{enumerate}
		Then it holds that
		\begin{align*}
			\theta^{-}(w) \leq \E(Y(a_1, Z(a_2), M(a_4, Z(a_3))) \mid W = w) \leq  \theta^{+}(w),
		\end{align*}
		where
		\begin{align*}
			\theta^\pm(w) &= \mathop{\inf/\sup}\limits_{\Gamma \in \mathcal{J}_{w, a_2, a_3}} \int c_{w,a_1, a_4}(z, z')\,d\Gamma(z, z').
		\end{align*}
		These conditional bounds are sharp, and the marginal bounds $\mathbb{E}(\theta^{-}(W)) \leq \psi_{\overline{a}} \leq \mathbb{E}(\theta^{+}(W))$ are valid and sharp when the stated positivity assumptions hold almost surely in $W$.
	\end{proposition}
	The proof can be found in Appendix~\ref{app:proof-population-bounds}. Proposition \ref{prop:population_bounds} returns general bounds $\E(\theta^-(W))$ and $\E(\theta^+(W))$ on $\psi_{\overline{a}}$. Together with Proposition \ref{prop:point_identification}, we thus have obtained either point or partial identification for all path-specific effects that can be derived from the DAG in Figure~\ref{fig:DAG} under the NPSEM-IE. The bounds above are general. However, to obtain estimators of the bounds whose error decomposition has favorable properties in terms of nuisance estimation error, we focus on the cases where the treatment is binary (the continuous treatment case will be discussed in a separate paper) and either the recanting witness $Z$ or the mediator $M$ are discrete. 
	
	When $Z$ is discrete, we use the theory for debiased estimation of solutions to linear programs developed by \citet{ben2025partial} to analyze estimators of the bounds $\E\{\theta^\pm(W)\}$ on $\psi_{\overline a}$, building on the linear-programming bounds of \citet{miles2017natural}.
	
	\subsubsection{Sharp bounds with discrete recanting witness and arbitrary mediator}
	Suppose $Z$ is discrete and takes values in $0, \ldots, J-1$. Let $p_{w, a_2, a_3}(i, j) = \Pb(Z(a_2) = i, Z(a_3) = j \mid W = w)$. The bounds from Proposition \ref{prop:population_bounds} can be written as
	\begin{align*}
		\theta^{\pm}(w) & = \mathop{\min / \max}_{p_{w, a_2, a_3}(i, j)} \mathop{\sum\sum}_{0 \leq i, j \leq J-1} c_{w, a_1, a_4}(i, j) p_{w, a_2, a_3}(i, j) \\
		& \hphantom{ = } \text{ such that } \sum_{i = 0}^{J-1} p_{w, a_2, a_3}(i, j)= \Pb(Z = j \mid A = a_3, W = w) \\
		&  \hphantom{ =  \text{ such that } } \sum_{j = 0}^{J-1} p_{w, a_2, a_3}(i, j)= \Pb(Z = i \mid A = a_2, W = w) \\
		& \hphantom{=  \text{ such that } }  0 \leq p_{w, a_2, a_3}(i, j) \leq 1.
	\end{align*}
	This matches the formulation of Theorem 2 in \citet{miles2017natural} and falls into the class of programs analyzed by \citet{ben2025partial}. Define $\mathbf{p}(w) \in \R_+^{J^2}$ and $\mathbf{c}(w) \in \R^{J^2}$ by stacking rows: coordinate $iJ+j+1$ contains $p_{w, a_2, a_3}(i,j)$ and $c_{w, a_1, a_4}(i,j)$, respectively, for $i,j \in \{0,\ldots,J-1\}$. Further, let $\mathcal{P}(w) \equiv \{\mathbf{p} \in \R_+^{J^2} \mid \mathsf A\mathbf{p} = \mathbf{b}(w)\}$, where $\mathsf A\in\R^{(2J-1)\times J^2}$ and $\mathbf b(W)\in\R^{2J-1}$ have entries, for $k\in\{0,\ldots,J-2\}$,
	\begin{align*}
		\mathsf A_{k+1,iJ+j+1}&=\one(i=k),
		& b_{k+1}(W)&=\Pb(Z=k\mid A=a_2,W),\\
		\mathsf A_{J+k,iJ+j+1}&=\one(j=k),
		& b_{J+k}(W)&=\Pb(Z=k\mid A=a_3,W),\\
		\mathsf A_{2J-1,iJ+j+1}&=1,
		& b_{2J-1}(W)&=1.
	\end{align*}
	We have
	\begin{align*}
		\theta^{\pm}(w) = \mathop{\min / \max}_{\mathbf{p} \in \mathcal{P}(w)} \langle \mathbf{c}(w), \mathbf{p} \rangle.
	\end{align*}
	Define the debiasing vector $\varphi^{(b)}(O)\in\R^{2J-1}$ by its entries:
	\begin{align*}
		\varphi^{(b)}_{k+1}(O)
		&=\frac{\one(A=a_2)}{\lambda^\dagger_{a_2}(W)}
		\left\{\one(Z=k)-b_{k+1}(W)\right\},\\
		\varphi^{(b)}_{J+k}(O)
		&=\frac{\one(A=a_3)}{\lambda^\dagger_{a_3}(W)}
		\left\{\one(Z=k)-b_{J+k}(W)\right\},\\
		\varphi^{(b)}_{2J-1}(O)&=0.
	\end{align*}
	Similarly, define $\varphi^{(c)}(O) = \begin{bmatrix} \varphi_{00}^{(c)}(O) & \varphi_{01}^{(c)}(O) & \cdots & \varphi_{(J-1)(J-1)}^{(c)}(O) \end{bmatrix}^\top$ with
	\begin{align*}
		\varphi^{(c)}_{ij}(O) & = \frac{\one(A = a_1, Z = i)}{\Pb(A = a_4, Z = j \mid W)} \frac{\Pb(A = a_4, Z = j \mid M, W)}{\Pb(A = a_1, Z = i \mid M, W)}\left\{Y - \mu_{a_1}(W, i, M)\right\} \\
		& + \frac{\one(A = a_4, Z = j)}{\Pb(A = a_4, Z = j \mid W)} \left\{\mu_{a_1}(W, i, M) - c_{W, a_1, a_4}(i, j)\right\}.
	\end{align*}
	Let $\widehat{\mathcal P}(w)=\{\mathbf p\in\R_+^{J^2}:\mathsf A\mathbf p=\widehat{\mathbf b}(w)\}$, as well as
	\begin{align*}
		& \widehat{\mathbf p}^{-}(w)\in\argmin_{\mathbf p\in\widehat{\mathcal P}(w)}\langle\widehat{\mathbf c}(w),\mathbf p\rangle, \quad   \widehat{\mathbf p}^{+}(w) \in\argmax_{\mathbf p\in\widehat{\mathcal P}(w)}\langle\widehat{\mathbf c}(w),\mathbf p\rangle, \\
		& \widehat{\boldsymbol\nu}^{-}(w) \in
		\argmax_{\substack{\boldsymbol\nu\in\R^{2J-1}\\\mathsf A^\top\boldsymbol\nu\leq\widehat{\mathbf c}(w)}}
		\langle\boldsymbol\nu,\widehat{\mathbf b}(w)\rangle, \quad \text{ and } \quad 
		\widehat{\boldsymbol\nu}^{+}(w) \in
		\argmin_{\substack{\boldsymbol\nu\in\R^{2J-1}\\\mathsf A^\top\boldsymbol\nu\geq\widehat{\mathbf c}(w)}}
		\langle\boldsymbol\nu,\widehat{\mathbf b}(w)\rangle.
	\end{align*}
	Following  \citet{ben2025partial}, we propose estimating $\theta^{\pm} = \E\{\theta^{\pm}(W)\}$ as
	\begin{align*}
		\widehat\theta^{\pm} = \Pn \langle \widehat{\mathbf{c}} + \widehat\varphi^{(c)}, \widehat{\mathbf{p}}^{\pm}\rangle + \Pn \langle \widehat\varphi^{(b)}, \widehat{\boldsymbol\nu}^{\pm}\rangle.
	\end{align*}
	
	To state the convergence result below, let $\mathcal B$ contain the subsets of $2J-1$ columns of $\mathsf A$ that form an invertible matrix $\mathsf A_B$, and let $\mathbf c_B(w)$ denote the corresponding subvector of $\mathbf c(w)$. The dual-feasible bases for the lower bound are
	\[
	\mathcal D(w)=\left\{B\in\mathcal B:
	\mathsf A^\top\mathsf A_B^{-\top}\mathbf c_B(w)\leq\mathbf c(w)\right\}.
	\]
	The following assumptions are examples of so-called \textit{margin conditions}, which has been used, among other contexts, in classification~\citep{audibert2007} as well as in causal partial identification settings close to ours~\citep{luedtke2016optimal, kennedy2020sharp, bonvini2022sensitivity, levis2025covariate}.  Assumption \ref{ass:discreteZ_margins} is written for the lower bound; the upper-bound version replace $\mathbf c$ by $-\mathbf c$ and $\theta^-$ by $-\theta^+$.
	
	\begin{assumption}[Assumptions 3 and 4 in \citet{ben2025partial}]\label{ass:discreteZ_margins}
		For some $C<\infty$ and $\alpha>0$, both of the following conditions and their upper-bound versions hold for every $t>0$:
		\begin{gather*}
			\Pb\left(
			\min_{B\in\mathcal B\setminus\mathcal D(W)}
			\big\| \max\left\{\mathsf A^\top\mathsf A_B^{-\top}\mathbf c_B(W)-\mathbf c(W), 0\right\}\big\|_\infty
			\leq t\right)\leq Ct^\alpha,\\
			\Pb\left(
			\min_{\substack{B\in\mathcal D(W)\\
					\mathbf c_B(W)^\top\mathsf A_B^{-1}\mathbf b(W)<\theta^-(W)}}
			\big\|\max\left\{ - \mathsf A_B^{-1}\mathbf b(W), 0 \right\}\big\|_\infty
			\leq t\right)\leq Ct^\alpha.
		\end{gather*}
	\end{assumption}
	The following result specializes the sharp-bound conclusion of Theorem~1 and the asymptotic normality conclusion of Corollary~1 in \citet{ben2025partial}. We refer to their manuscript for more details and additional results when certain conditions are weakened. 
	
	\begin{theorem}\label{thm:estimator_bounds_discreteZ}
		Under the conditions of Proposition~\ref{prop:population_bounds} and Assumption~\ref{ass:discreteZ_margins}, suppose the nuisance functions are estimated on the independent training sample $D^n$, with
		\[
		\|\widehat{\mathbf b}-\mathbf b\|_\infty
		+\|\widehat{\mathbf c}-\mathbf c\|_\infty=o_\Pb(1),
		\qquad
		\|\widehat\varphi^{(b)}-\varphi^{(b)}\|_{2,P}
		+\|\widehat\varphi^{(c)}-\varphi^{(c)}\|_{2,P}=o_\Pb(1).
		\]
		Then, it holds that
		\begin{align}
			&\widehat\theta^\pm-\theta^\pm\nonumber\\
			&\quad=(\Pn-\Pb)\left\{
			\langle\mathbf c+\varphi^{(c)},\widehat{\mathbf p}^\pm\rangle
			+\langle\varphi^{(b)},\widehat{\boldsymbol\nu}^\pm\rangle
			\right\}\nonumber\\
			&\qquad+O_\Pb\Bigg(
			\|\widehat{\mathbf b}-\mathbf b\|_\infty^{1+\alpha}
			+\|\widehat{\mathbf c}-\mathbf c\|_\infty^{1+\alpha}\nonumber\\
			&\qquad\quad+\|\widehat{\mathbf b}-\mathbf b\|_{2,W}
			\left\{\|\widehat{\mathbf c}-\mathbf c\|_{2,W}
			+\sum_{r=2}^3\|\widehat\lambda^\dagger_{a_r}-\lambda^\dagger_{a_r}\|_{2,W}\right\}\nonumber\\
			&\qquad\quad+\|\widehat{\mathbf c}-\mathbf c\|_{2,W}
			\sum_{j=0}^{J-1}
			\big\|\widehat\Pb(A=a_4,Z=j\mid W)-\Pb(A=a_4,Z=j\mid W)\big\|_{2,W}\nonumber\\
			&\qquad\quad+\|\widehat\mu_{a_1}-\mu_{a_1}\|_{2,WZM}\nonumber\\
			&\qquad\qquad{}\times\sum_{i,j=0}^{J-1}\left\|
			\frac{\widehat\Pb(A=a_4,Z=j\mid M,W)}{\widehat\Pb(A=a_1,Z=i\mid M,W)}
			-\frac{\Pb(A=a_4,Z=j\mid M,W)}{\Pb(A=a_1,Z=i\mid M,W)}
			\right\|_{2,WM}
			\Bigg)\nonumber\\
			&\qquad+o_\Pb(n^{-1/2}).\label{eq:discreteZ_remainder}
		\end{align}
		If, in addition, each conditional program has a unique, nondegenerate optimal solution almost surely in $W$, and the quantity inside $O_\Pb(\cdot)$ in \eqref{eq:discreteZ_remainder} is $o_\Pb(n^{-1/2})$, then
		\begin{align*}
			\sqrt n\begin{bmatrix}
				\widehat\theta^- -\theta^-\\
				\widehat\theta^+ -\theta^+
			\end{bmatrix}
			&\indist N\left(0,\mathrm{vcov}\left\{
			\begin{bmatrix}\varphi^-_{\overline a}(O)\\\varphi^+_{\overline a}(O)\end{bmatrix}
			\right\}\right),
		\end{align*}
		where $\mathbf p^\pm,\boldsymbol\nu^\pm$ are the population primal and dual optimizers and
		\begin{equation}\label{eq:if-discreteZ-bounds}
			\varphi^\pm_{\overline a}(O)
			=\langle\mathbf c(W)+\varphi^{(c)}(O),\mathbf p^\pm(W)\rangle
			+\langle\varphi^{(b)}(O),\boldsymbol\nu^\pm(W)\rangle.
		\end{equation}
	\end{theorem}
	When $Z$ is arbitrary, the bounds from Proposition \ref{prop:population_bounds} may no longer be written as the solutions to a finite-dimensional linear program. To make progress in this setting, we assume that $M$ is discrete taking values $0, \ldots, K-1$. In this case, the cost function $c_{w, a_1, a_4}(z, z')$ can be rewritten as
	\begin{align*}
		c_{w, a_1, a_4}(z, z') & = \mu_{a_1}(w, z, 0) + \sum_{k = 1}^{K-1} \{\mu_{a_1}(w, z, k) - \mu_{a_1}(w, z, 0)\} \eta_{k\mid a_4}(w,z') \\
		& = \mu_{a_1}(w, z, 0) + U_{w, a_1}(z)^\intercal V_{w, a_4}(z').
	\end{align*}
	Here $U_{w, a_1}(z)$ collects the outcome contrasts $\mu_{a_1}(w, z, k) - \mu_{a_1}(w, z, 0)$ for $k=1,\ldots,K-1$, and $V_{w, a_4}(z')$ collects the probabilities $\eta_{k\mid a_4}(w, z')$ in the same order. Let $F_{U \mid W}$ and $F_{V \mid W}$ denote the pushforward distributions of $U_{W, a_1}(Z)$ and $V_{W, a_4}(Z)$ given $(W, A = a_2)$ and $(W, A = a_3)$, respectively. We first consider the binary-mediator case, for which the bounds from Proposition \ref{prop:population_bounds} have closed form.
	
	\subsubsection{Sharp bounds with arbitrary recanting witnesses and binary mediator}\label{sec:binary_mediator_estimators}
	
	Proposition \ref{prop:population_bounds_binaryM} derives the closed-form solution to the bounds when $M$ is binary. For notational simplicity, we suppress the dependence of $\theta^-$ and $\theta^+$ on $\overline a=(a_1,\ldots,a_4)$, which is implicit through the definitions of $U$, $V$, and their conditional distributions. 
	
	\begin{proposition}\label{prop:population_bounds_binaryM}
		Suppose that $M$ is binary, so that
		\begin{align*}
			U_{w,a_1}(Z) = \mu_{a_1}(w, Z, 1)-\mu_{a_1}(w, Z, 0) \quad \text{ and } \quad 
			V_{w,a_4}(Z') =  \eta_{1\mid a_4}(w,Z').
		\end{align*}
		Under the conditions of Proposition \ref{prop:population_bounds}, it holds that
		\begin{align*}
			\theta^-(W)
			& \leq
			\E(Y(a_1,Z(a_2),M(a_4,Z(a_3)))\mid W)
			\leq
			\theta^+(W), \quad \text{ where} \\
			\theta^-(W)
			& =
			\E(\mu_{a_1}(W, Z, 0)\mid A=a_2,W)
			+
			\int_0^1
			F^{-1}_{U\mid W}(t)
			F^{-1}_{V\mid W}(1-t)
			\,dt,
			\\
			\theta^+(W)
			&=
			\E(\mu_{a_1}(W, Z, 0)\mid A=a_2,W)
			+
			\int_0^1
			F^{-1}_{U\mid W}(t)
			F^{-1}_{V\mid W}(t)
			\,dt.
		\end{align*}
		In this light, we have that
		\begin{align*}
			\theta^- \coloneq \E(\theta^-(W)) \leq  \E(Y(a_1,Z(a_2),M(a_4,Z(a_3)))) \leq \E(\theta^+(W)) \eqcolon \theta^+.
		\end{align*}
	\end{proposition}
	Proposition~\ref{prop:population_bounds_binaryM} follows from the classical Fr\'echet--Hoeffding extremal couplings, which give sharp bounds on $\E(XY)$; see \citet{ruschendorf1983solution} for the rearrangement bounds and \citet[Section~2, equation~(1), and Lemma~2.2]{fan2010sharp}. The proof is given in Appendix~\ref{app:proof-binary-bounds}.
	
	We propose estimating $\theta^\pm$ using semiparametric efficiency theory and derive influence-function-based estimators. The uncentered influence function of $\theta^-$ can be written as:
	\begin{align}
		\varphi^-_{\overline a}(O)
		&=
		\E(\mu_{a_1}(W, Z, 0)\mid A=a_2,W)
		\notag \\
		&\quad
		+
		\frac{\one(A=a_1)}{\lambda_{a_2}^\dagger(W)}
		\frac{\lambda_{a_2}(W,Z)}{\lambda_{a_1}(W,Z)}
		\frac{\one(M=0)}{\eta_{0\mid a_1}(W, Z)}
		\{Y-\mu_{a_1}(W, Z, 0)\}
		\notag \\
		&\quad
		+
		\frac{\one(A=a_2)}{\lambda_{a_2}^\dagger(W)}
		\left[
		\mu_{a_1}(W, Z, 0)
		-
		\E(\mu_{a_1}(W, Z, 0)\mid A=a_2,W)
		\right]
		\notag \\
		&\quad
		+
		\int_0^1
		F_{U\mid W}^{-1}(t)
		F_{V\mid W}^{-1}(1-t)
		\,dt
		\notag \\
		&\quad
		+
		\frac{\one(A=a_1)}{\lambda_{a_2}^\dagger(W)}
		\frac{\lambda_{a_2}(W,Z)}{\lambda_{a_1}(W,Z)}
		F_{V\mid W}^{-1}(1-F_{U\mid W}(U))
		\notag \\
		&\qquad\quad
		\times
		\left\{
		\frac{M}{\eta_{1\mid a_1}(W, Z)}
		-
		\frac{1-M}{\eta_{0\mid a_1}(W, Z)}
		\right\}
		\{Y-\mu_{a_1}(W, Z, M)\}
		\notag \\
		&\quad
		-
		\frac{\one(A=a_2)}{\lambda_{a_2}^\dagger(W)}
		\int_{\mathcal U}
		F_{V\mid W}^{-1}(1-F_{U\mid W}(u))
		\left\{
		\one(U\leq u)-F_{U\mid W}(u)
		\right\}
		\,du
		\notag \\
		&\quad
		+
		\frac{\one(A=a_4)}{\lambda_{a_3}^\dagger(W)}
		\frac{\lambda_{a_3}(W,Z)}{\lambda_{a_4}(W,Z)}
		F_{U\mid W}^{-1}(1-F_{V\mid W}(V))
		\left\{
		\one(M=1)-\eta_{1\mid a_4}(W, Z)
		\right\}
		\notag \\
		&\quad
		-
		\frac{\one(A=a_3)}{\lambda_{a_3}^\dagger(W)}
		\int_{\mathcal V}
		F_{U\mid W}^{-1}(1-F_{V\mid W}(v))
		\left\{
		\one(V\leq v)-F_{V\mid W}(v)
		\right\}
		\,dv.
		\label{eq:if-binary-bounds}
	\end{align}
	The corresponding function $\varphi^+_{\overline a}$ for the upper bound is obtained analogously by replacing the countermonotone transport maps with their comonotone counterparts. The sum of the first three terms in $\varphi^-_{\overline a}$ and $\varphi^+_{\overline a}$ is the uncentered influence function of $\E(  \mu^\dagger_{a_1a_2}(W))$, where
	\[
	\mu^\dagger_{a_1a_2}(W)=
	\E(\mu_{a_1}(W, Z, 0)\mid A=a_2,W).
	\]
	The proposed estimators are $\widehat\theta^- =\Pn\widehat\varphi^-_{\overline a}$ and $\widehat\theta^+ =\Pn\widehat\varphi^+_{\overline a}$. 
	
	The rate conditions below, sufficient for the asymptotic normality of the proposed estimators, are stated directly in terms of the estimation
	error of $\mu^\dagger_{a_1a_2}$. A more refined analysis could instead construct
	a bias-corrected estimator of $\mu^\dagger_{a_1a_2}$ and decompose this error into
	the error for estimating a regression function over $(A=a_2,W)$ and
	products of nuisance estimation errors, in the spirit of sequential double robustness in longitudinal settings \citep{luedtke2017sequential, rotnitzky2017multiply}. We leave this refinement for future work. Finally, the sum of the last five terms in $\varphi^-_{\overline a}$ is the
	uncentered influence function of
	\[
	\E\left(
	\int_0^1
	F_{U\mid W}^{-1}(t)
	F_{V\mid W}^{-1}(1-t)
	\,dt
	\right),
	\]
	with the analogous statement holding for $\varphi^+_{\overline a}$.
	
	To state Theorem \ref{thm:estimator_bounds_bivariateM}, we need to introduce additional notation. Let us define the quantile functions $Q_U(w,t) = F_{U\mid W=w}^{-1}(t)$, $Q_V(w,t) =
	F_{V\mid W=w}^{-1}(t)$, with estimated counterparts $\widehat Q_U$ and $\widehat Q_V$. Also let
	\begin{align*}
		\overline F_U(w,u) =
		\Pb(\widehat U\leq u\mid A=a_2,W=w,D^n),
		\quad
		\overline F_V(w,v) =
		\Pb(\widehat V\leq v\mid A=a_3,W=w,D^n),
	\end{align*}
	and define the maps
	\begin{align*}
		& T_U^-(w,u) =
		Q_V(w,1-F_{U\mid W=w}(u)), \quad
		T_V^-(w,v) = Q_U(w,1-F_{V\mid W=w}(v)) ,
		\\
		& T_U^+(w,u)
		=
		Q_V(w,F_{U\mid W=w}(u)), \quad
		T_V^+(w,v) =
		Q_U(w,F_{V\mid W=w}(v)),
	\end{align*}
	with estimated versions obtained by replacing the nuisance functions by
	their estimators.
	
	For functions indexed by $t\in[0,1]$, $u\in\mathcal U$,
	or $v\in\mathcal V$, define
	\begin{align*}
		& \|q\|_{2,Wt}^2
		=
		\Pb\left(
		\int_0^1 q(W,t)^2\,dt
		\right), \quad
		\|h\|_{2,Wu}^2
		=
		\Pb\left(
		\int_{\mathcal U}h(W,u)^2\,du
		\right), \\
		& \|h\|_{2,Wv}^2 =
		\Pb\left(
		\int_{\mathcal V}h(W,v)^2\,dv
		\right).
	\end{align*}
	Let $\widetilde P_a$ denote the distribution of $(W,Z)$ obtained by
	drawing $W$ from its marginal distribution and then drawing
	$Z\mid A=a,W$, i.e., $d\widetilde P_a(w,z) = dP_W(w)\,dP(z\mid A=a,W=w)$, and let $\|\cdot\|_{2,\widetilde P_a}$ denote the corresponding $L_2$
	norm. Define the nuisance rates
	\begin{align*}
		& r_{\mu,1}
		=
		\max_{k\in\{0,1\}}
		\|(\widehat\mu_{a_1}-\mu_{a_1})(\cdot,\cdot,k)\|_{2,WZ}, \quad 
		r_{\eta, j} =
		\|\widehat\eta_{1\mid a_j}-\eta_{1\mid a_j}\|_{2,WZ}, \\
		& r_{\lambda, ij} =
		\max_{a\in\{a_i,a_j\}}
		\|\widehat\lambda_a-\lambda_a\|_{2,WZ},\quad 
		r_{\lambda,j}^\dagger =
		\|\widehat\lambda_{a_j}^\dagger
		-\lambda_{a_j}^\dagger\|_{2,W}, \quad r_{\mu^\dagger} = \|\widehat\mu^\dagger_{a_1a_2} 
		- \mu^\dagger_{a_1a_2}\|_{2,W}.
	\end{align*}
	For the conditional quantile and distribution functions, define $r_{Q,U} =
	\|\widehat Q_U-Q_U\|_{2,Wt}$,
	\begin{align*}
		&  r_{Q,V} =
		\|\widehat Q_V-Q_V\|_{2,Wt}, \quad r_{F,U} =
		\|\overline F_U-\widehat F_{U\mid W}\|_{2,Wu}, \quad r_{F,V} =
		\|\overline F_V-\widehat F_{V\mid W}\|_{2,Wv}. 
	\end{align*}
	Finally, for $b\in\{-,+\}$, define $r_{T,U,b}^{\rm int} =
	\|\widehat T_U^b-T_U^b\|_{2,Wu}$, $r_{T,V,b}^{\rm int} =
	\|\widehat T_V^b-T_V^b\|_{2,Wv}$,
	\begin{align*}
		r_{T,U,b}^{\rm eval} =
		\|
		(\widehat T_U^b-T_U^b)(W,\widehat U)
		\|_{2,\widetilde P_{a_2}},  \quad r_{T,V,b}^{\rm eval} =
		\|
		(\widehat T_V^b-T_V^b)(W,\widehat V)
		\|_{2,\widetilde P_{a_3}}.
	\end{align*}
	
	The following theorem gives sufficient conditions under which
	$(\widehat\theta^-,\widehat\theta^+)$ is asymptotically bivariate
	Gaussian.
	
	\begin{theorem}\label{thm:estimator_bounds_bivariateM}
		Suppose the following conditions hold
		\begin{enumerate}
			\item For almost every $W$ and every $t\in(0,1)$, $F_{U\mid W}(Q_U(W,t)) = t$ and  $F_{V\mid W}(Q_V(W,t))
			= t$,
			\item For each $b\in\{-,+\}$, the maps
			$u\mapsto T_U^b(W,u)$ and $v\mapsto T_V^b(W,v)$ are Lipschitz on their
			respective supports, with Lipschitz constants uniformly bounded in $W$,
			\item The following rate conditions hold:
			\begin{align*}
				& r_{\mu,1}
				\left(
				r_{\eta,1}
				+
				r_{\lambda,12}
				+
				r_{\mu,1}
				\right)
				=
				o_\Pb(n^{-1/2}), \quad 
				r_{\eta,4}
				\left(
				r_{\lambda,34}
				+
				r_{\eta,4}
				\right)
				+
				r_{\mu^\dagger}r_{\lambda,2}^\dagger
				=
				o_\Pb(n^{-1/2}),
				\\
				& r_{Q,U}
				\left(
				r_{Q,U}
				+
				r_{\lambda,2}^\dagger
				\right)
				+
				r_{Q,V}
				\left(
				r_{Q,V}
				+
				r_{\lambda,3}^\dagger
				\right)
				=
				o_\Pb(n^{-1/2}),
			\end{align*}
			and, for each $b\in\{-,+\}$,
			\begin{align*}
				& r_{T,U,b}^{\rm int}\cdot r_{F,U}
				+ r_{T,U,b}^{\rm eval} \cdot r_{\mu, 1} =
				o_\Pb(n^{-1/2}), \quad 
				r_{T,V,b}^{\rm int} \cdot r_{F,V}
				+
				r_{T,V,b}^{\rm eval} \cdot r_{\eta, 4} =
				o_\Pb(n^{-1/2}),
			\end{align*}
			\item For each $b\in\{-,+\}$, $\|\widehat\varphi^b_{\overline a}
			-
			\varphi^b_{\overline a}\|_{2,P}
			=
			o_\Pb(1)$. 
		\end{enumerate}
		Then, it holds that
		\begin{align*}
			\sqrt{n}
			\begin{bmatrix}
				\Pn\widehat\varphi^-_{\overline a}-\theta^- \\
				\Pn\widehat\varphi^+_{\overline a}-\theta^+
			\end{bmatrix}
			\indist
			N\left(
			0,
			\mathrm{vcov}
			\left\{
			\begin{bmatrix}
				\varphi^-_{\overline a}(O) \\
				\varphi^+_{\overline a}(O)
			\end{bmatrix}
			\right\}
			\right).
		\end{align*}
	\end{theorem}
	Theorem~\ref{thm:estimator_bounds_bivariateM}, together with consistent variance estimates, yields the following confidence interval:
	\begin{align}\label{eq:binary_CI}
		\mathrm{CI}_{\alpha}
		= \left[\widehat\theta^- - c_{n,\alpha}\frac{\widehat\sigma^-}{\sqrt n},\;
		\widehat\theta^+ + c_{n,\alpha}\frac{\widehat\sigma^+}{\sqrt n}\right],
		\qquad (\widehat\sigma^\pm)^2
		= \Pn(\widehat\varphi^\pm-\widehat\theta^\pm)^2.
	\end{align}
	Throughout, $c_{n,\alpha}$ denotes the data-dependent critical value calibrated for coverage of the partially identified parameter following \citet{imbens2004confidence}; see also \citet{stoye2009more} for a refinement of the procedure.
	\subsubsection{Entropy-regularized bounds with arbitrary recanting witnesses and discrete mediator}\label{sec:multilevel_mediator}
	
	In this section, we consider estimating the bounds from Proposition \ref{prop:population_bounds} when $M$ takes values in $0, \ldots, K-1$. In this case, there are generally no closed-form solutions for the bounds. Our proposed approach is to derive bias-corrected estimators of the values of regularized versions of the programs from Proposition \ref{prop:population_bounds}. Regularization allows us to construct estimators with favorable dependence on the nuisance errors, but the resulting bounds are anti-conservative. We then propose enlarging the corresponding confidence intervals by a deterministic, worst-case bound on the difference between the values of the regularized and non-regularized optimization programs, thus restoring the validity of the procedure.
	
	Proposition~\ref{prop:population_bounds_discreteM} gives valid bounds by enlarging the regularized transport values. As in the binary case, the bounds include the baseline term $\mu^\dagger_{a_1a_2}(W)$. We write $\mathrm{KL}(P\parallel Q)=\int\log(dP/dQ)\,dP$ for the Kullback--Leibler divergence and suppress the dependence of the bounds on $\overline a$.
	
	\begin{proposition}\label{prop:population_bounds_discreteM}
		Suppose $M \in 0,\ldots,K-1$, and that the conditional laws $F_{U\mid W}$ and $F_{V\mid W}$ are supported on compact sets $\mathcal U,\mathcal V\subset\mathbb R^{K-1}$ almost surely. For $j=1,\ldots,K-1$, let
		\begin{align*}
			d_{U,j} &= \max_{u\in\mathcal U}u_j-\min_{u\in\mathcal U}u_j, \qquad
			d_{V,j} = \max_{v\in\mathcal V}v_j-\min_{v\in\mathcal V}v_j,
		\end{align*}
		and, for $\epsilon>0$, define
		\begin{align*}
			\Delta_\epsilon
			&=\sum_{j=1}^{K-1}\min\left\{\frac{d_{U,j}d_{V,j}}{4},\;
			\epsilon\log\left(1+\sqrt{\frac{d_{U,j}d_{V,j}}{2\epsilon}}\right)+\frac{\epsilon}{2}\right\}.
		\end{align*}
		Under the conditions of Proposition~\ref{prop:population_bounds}, it holds almost surely that
		\begin{align*}
			\theta^-_\epsilon(W)-\Delta_\epsilon
			&\leq \E(Y(a_1,Z(a_2),M(a_4,Z(a_3)))\mid W)
			\leq \theta^+_\epsilon(W)+\Delta_\epsilon, \quad\text{where} \\
			\theta^-_\epsilon(W)
			&=\mu^\dagger_{a_1a_2}(W)
			+\inf_{\Gamma\in\mathcal J(F_{U\mid W},F_{V\mid W})}
			\left\{\int u^\intercal v\,d\Gamma(u,v)
			+\epsilon\mathrm{KL}(\Gamma\parallel F_{U\mid W}\otimes F_{V\mid W})\right\}, \\
			\theta^+_\epsilon(W)
			&=\mu^\dagger_{a_1a_2}(W)
			+\sup_{\Gamma\in\mathcal J(F_{U\mid W},F_{V\mid W})}
			\left\{\int u^\intercal v\,d\Gamma(u,v)
			-\epsilon\mathrm{KL}(\Gamma\parallel F_{U\mid W}\otimes F_{V\mid W})\right\}.
		\end{align*}
		Consequently, with $\theta^\pm_\epsilon=\E(\theta^\pm_\epsilon(W))$, the marginal bounds satisfy
		\begin{align*}
			\theta^-_\epsilon-\Delta_\epsilon
			\leq \E(Y(a_1,Z(a_2),M(a_4,Z(a_3))))
			\leq \theta^+_\epsilon+\Delta_\epsilon.
		\end{align*}
		These enlarged bounds are valid but need not be sharp for fixed $\epsilon>0$.
	\end{proposition}
	The proof can be found in Appendix~\ref{app:proof-discrete-bounds}, using the deterministic approximation bound in Proposition~\ref{prop:deterministic_gap_discreteM}. To describe the proposed estimators, we focus first on the lower bound. By duality, there exist two functions, the EOT potentials $\kappa^{-}_{\epsilon}(u,w)$ and $\phi^{-}_{\epsilon}(v,w)$, such that
	\begin{align*}
		\theta^{-}_{\epsilon}(W)
		=
		\mu^\dagger_{a_1a_2}(W)
		+
		\E(\kappa^{-}_{\epsilon}(U,W) \mid A=a_2,W)
		+
		\E(\phi^{-}_{\epsilon}(V,W) \mid A=a_3,W),
	\end{align*}
	and these functions can be chosen to satisfy
	\begin{align*}
		& \E(\kappa^{-}_{\epsilon}(U,W) \mid A=a_2,W)
		=
		\E(\phi^{-}_{\epsilon}(V,W) \mid A=a_3,W),
		\\
		& \kappa^{-}_{\epsilon}(u,W)
		=
		-\epsilon
		\log
		\E\left(
		\left.
		\exp\left(
		\frac{\phi^{-}_{\epsilon}(V,W)-u^\intercal V}{\epsilon}
		\right)
		\right|
		A=a_3,W
		\right),
		\\
		& \phi^{-}_{\epsilon}(v,W)
		=
		-\epsilon
		\log
		\E\left(
		\left.
		\exp\left(
		\frac{\kappa^{-}_{\epsilon}(U,W)-U^\intercal v}{\epsilon}
		\right)
		\right|
		A=a_2,W
		\right).
	\end{align*}
	We define the uncentered influence function of $\theta_\epsilon^-$:
	\begin{align}
		& \varphi^-_{\overline{a},\epsilon}(O)
		\notag \\
		& = \mu^\dagger_{a_1a_2}(W)
		+\frac{\one(A=a_1)}{\lambda^\dagger_{a_2}(W)}
		\frac{\lambda_{a_2}(W,Z)}{\lambda_{a_1}(W,Z)}
		\frac{\one(M=0)}{\eta_{0\mid a_1}(W,Z)}\{Y-\mu_{a_1}(W,Z,0)\}
		\notag \\
		&\quad+\frac{\one(A=a_2)}{\lambda^\dagger_{a_2}(W)}
		\{\mu_{a_1}(W,Z,0)-\mu^\dagger_{a_1a_2}(W)\}
		\notag \\
		&\quad+
		\E\left(\kappa^-_{\epsilon}(U,W) \mid A=a_2,W\right)
		+
		\E\left(\phi^-_{\epsilon}(V,W) \mid A=a_3,W\right)
		\notag \\
		& \quad
		+
		\frac{\one(A=a_2)}{\lambda_{a_2}^\dagger(W)}
		\left[
		\kappa^-_{\epsilon}(U,W)
		-
		\E\left(\kappa^-_{\epsilon}(U,W) \mid A=a_2,W\right)
		\right]
		\notag \\
		& \quad
		+
		\frac{\one(A=a_3)}{\lambda_{a_3}^\dagger(W)}
		\left[
		\phi^-_{\epsilon}(V,W)
		-
		\E\left(\phi^-_{\epsilon}(V,W) \mid A=a_3,W\right)
		\right]
		\notag \\
		& \quad
		+
		\frac{\one(A=a_1)}{\lambda_{a_2}^\dagger(W)}
		\cdot
		\frac{\lambda_{a_2}(W,Z)}{\lambda_{a_1}(W,Z)}
		\notag \\
		& \qquad \quad
		\cdot
		\sum_{k=1}^{K-1}
		\left\{
		\frac{\one(M=k)}{\eta_{k\mid a_1}(W, Z)}
		-
		\frac{\one(M=0)}{\eta_{0\mid a_1}(W, Z)}
		\right\}
		\frac{\partial}{\partial U_k}
		\kappa^-_{\epsilon}(U,W)
		\left\{
		Y-\mu_{a_1}(W, Z, M)
		\right\}
		\notag \\
		& \quad
		+
		\frac{\one(A=a_4)}{\lambda_{a_3}^\dagger(W)}
		\cdot
		\frac{\lambda_{a_3}(W,Z)}{\lambda_{a_4}(W,Z)}
		\cdot
		\sum_{k=1}^{K-1}
		\left\{
		\one(M=k)-\eta_{k\mid a_4}(W, Z)
		\right\}
		\frac{\partial}{\partial V_k}
		\phi^-_{\epsilon}(V,W).
		\label{eq:if-discrete-bounds}
	\end{align}
	The corresponding function $\varphi^+_{\bar a,\epsilon}$ for the upper bound is defined analogously by replacing the lower EOT potentials by their upper counterparts. The estimators considered are
	\[
	\widehat\theta^-_{\epsilon}
	:=
	\Pn \widehat\varphi^-_{\overline{a},\epsilon},
	\qquad
	\widehat\theta^+_{\epsilon}
	:=
	\Pn \widehat\varphi^+_{\overline{a},\epsilon}.
	\]
	To state Theorem~\ref{thm:estimator_bounds_discreteM}, we first define the Sobolev norms used below. Suppose $\mathcal U$ and $\mathcal V$ are compact convex sets in $\R^{K-1}$, with nonempty interiors, containing the supports of the corresponding true and estimated conditional laws. For $\mathcal X\in\{\mathcal U,\mathcal V\}$ and a positive integer $s$, the Sobolev space and its norm are
	\begin{align*}
		H^s(\mathcal X)
		&:= \left\{f\in L_2(\mathcal X):D^\alpha f\in L_2(\mathcal X)
		\text{ for all }|\alpha|\leq s\right\}, \\
		\|f\|_{H^s(\mathcal X)}^2
		&:= \sum_{|\alpha|\leq s}\int_{\mathcal X}|D^\alpha f(x)|^2\,dx,
	\end{align*}
	where $\alpha$ is a multi-index. For an integer $s>(K-1)/2$, the negative Sobolev norm is
	\begin{equation}\label{eq:negative-sobolev-norm}
		\|\nu\|_{H^{-s}(\mathcal X)}
		:= \sup_{\substack{f\in H^s(\mathcal X)\\\|f\|_{H^s(\mathcal X)}\leq1}}
		\left|\int_{\mathcal X}f\,d\nu\right|.
	\end{equation}
	Let $R_U := \sup_{u \in \mathcal U}\|u\|_2$ and $R_V := \sup_{v \in \mathcal V}\|v\|_2$ and let us retain $r_{\mu^\dagger}$ from the binary case. We define the remaining nuisance rates
	\begin{align*}
		& r_{\mu,1}
		=
		\max_{0 \leq k \leq K-1}
		\|(\widehat\mu_{a_1}-\mu_{a_1})(\cdot,\cdot,k)\|_{2,WZ},
		\quad
		r_{\eta,j}
		=
		\max_{0 \leq k \leq K-1}
		\|\widehat\eta_{k\mid a_j}-\eta_{k\mid a_j}\|_{2,WZ},
		\quad j\in\{1,4\},
		\\
		& r_{\lambda,ij}
		=
		\max_{a\in\{a_i,a_j\}}
		\|\widehat\lambda_a-\lambda_a\|_{2,WZ},
		\quad
		r_{\lambda,j}^\dagger
		=
		\|\widehat\lambda_{a_j}^\dagger-\lambda_{a_j}^\dagger\|_{2,W},
		\quad j\in\{2,3\}.
	\end{align*}
	For $b\in\{-,+\}$, let $\overline\kappa^\dagger_{b,\epsilon}$ and $\overline\phi^\dagger_{b,\epsilon}$ denote the true conditional means of the fitted EOT potentials evaluated at the plug-in versions of $U$ and $V$, given $W$ and $D^n$ in treatment strata $a_2$ and $a_3$, respectively. Their hatted counterparts denote estimates of these conditional means; explicit formulas appear in Appendix~\ref{proof:thm:estimator_bounds_discreteM}. Define
	\begin{align*}
		r_{\kappa,b,\epsilon}^\dagger
		&=
		\left\|
		\widehat\kappa^\dagger_{b,\epsilon}(a_2,\cdot)
		-
		\overline\kappa^\dagger_{b,\epsilon}(a_2,\cdot)
		\right\|_{2,W},
		\quad
		r_{\phi,b,\epsilon}^\dagger
		=
		\left\|
		\widehat\phi^\dagger_{b,\epsilon}(a_3,\cdot)
		-
		\overline\phi^\dagger_{b,\epsilon}(a_3,\cdot)
		\right\|_{2,W},
	\end{align*}
	and, for an integer $s>(K-1)/2$, define
	\begin{align*}
		r_{F_U,-s}
		&=
		\left[
		\E\left(
		\|F_{U\mid W}-\widehat F_{U\mid W}\|_{H^{-s}(\mathcal U)}^2
		\right)
		\right]^{1/2},
		\quad
		r_{F_V,-s}
		=
		\left[
		\E\left(
		\|F_{V\mid W}-\widehat F_{V\mid W}\|_{H^{-s}(\mathcal V)}^2
		\right)
		\right]^{1/2}.
	\end{align*}
	Here $F_{U\mid W}$ and $F_{V\mid W}$ and their estimates are viewed as probability measures: each negative Sobolev norm is evaluated at fixed $W$, and the outer expectation averages over $W$, conditional on the training sample $D^n$.
	The next theorem gives sufficient conditions for the estimators of the $\epsilon$-regularized bounds to be asymptotically Gaussian.
	
	\begin{theorem}\label{thm:estimator_bounds_discreteM}
		For a fixed $\epsilon>0$, suppose the following conditions hold:
		\begin{enumerate}
			\item The true and estimated conditional laws are supported on the compact convex sets $\mathcal U$ and $\mathcal V$ so that $R_U,R_V<\infty$.
			\item For some integer $s>(K-1)/2$ and each $b\in\{-,+\}$, the following rate condition holds:
			\begin{align*}
				&r_{\lambda,2}^\dagger
				\left(
				r_{\kappa,b,\epsilon}^\dagger+r_{\mu,1}+r_{\mu^\dagger}
				\right)
				+
				r_{\lambda,3}^\dagger
				\left(
				r_{\phi,b,\epsilon}^\dagger+r_{\eta,4}
				\right)
				\\
				&\qquad
				+
				(r_{\lambda,12}+r_{\eta,1})r_{\mu,1}
				+
				r_{\lambda,34}r_{\eta,4}
				+
				\frac{r_{\mu,1}^2+r_{\eta,4}^2}{\epsilon}
				\\
				&\qquad
				+
				e^{C R_U R_V/\epsilon}
				\left\{
				\epsilon^{-(2s-1)}
				(r_{F_U,-s}+r_{F_V,-s})^2
				+
				\epsilon^{-2s}
				r_{F_U,-s}r_{F_V,-s}
				\right\}
				=
				o_\Pb(n^{-1/2}),
			\end{align*}
			for some constant $C<\infty$.
			\item For each $b\in\{-,+\}$,
			\[
			\|\widehat\varphi^b_{\overline a,\epsilon}
			-
			\varphi^b_{\overline a,\epsilon}\|_{2,P}
			=
			o_\Pb(1).
			\]
		\end{enumerate}
		Then
		\begin{align*}
			\sqrt{n}
			\begin{bmatrix}
				\Pn \widehat\varphi^-_{\overline{a},\epsilon}
				- \theta^-_{\epsilon}
				\\
				\Pn \widehat\varphi^+_{\overline{a},\epsilon}
				- \theta^+_{\epsilon}
			\end{bmatrix}
			\indist
			N\left(
			0,
			\mathrm{vcov}\left\{
			\begin{bmatrix}
				\varphi^-_{\overline{a},\epsilon}(O)
				\\
				\varphi^+_{\overline{a},\epsilon}(O)
			\end{bmatrix}
			\right\}
			\right).
		\end{align*}
	\end{theorem}
	
	Proposition~\ref{prop:population_bounds_discreteM} supplies the deterministic enlargement $\Delta_\epsilon$ needed to obtain valid bounds. When $\mathcal U=[-1,1]^{K-1}$ and $\mathcal V=[0,1]^{K-1}$, it reduces to
	\begin{align*}
		\Delta_\epsilon=(K-1)\min\left\{\frac12,\;
		\epsilon\log\left(1+\frac{1}{\sqrt\epsilon}\right)+\frac\epsilon2\right\}.
	\end{align*}
	We propose the following asymptotically valid (albeit potentially conservative) interval for $\E\{Y(a_1,Z(a_2),M(a_4,Z(a_3)))\}$:
	\begin{align*}
		\mathrm{CI}_{\alpha,\epsilon}
		= \left[\widehat\theta^-_\epsilon-\Delta_\epsilon
		-c_{n,\alpha}\frac{\widehat\sigma^-_\epsilon}{\sqrt n},\;
		\widehat\theta^+_\epsilon+\Delta_\epsilon
		+c_{n,\alpha}\frac{\widehat\sigma^+_\epsilon}{\sqrt n}\right],
		\qquad (\widehat\sigma^\pm_\epsilon)^2
		=\Pn(\widehat\varphi^\pm_{\overline a,\epsilon}-\widehat\theta^\pm_\epsilon)^2.
	\end{align*}
	
	\section{Separable Effects}\label{sec:separable}
	
	We consider here partial identification of $\psi_{aa'} = \mathbb{E}(Y(n = a, o = a'))$ for $a, a'$ in the discrete set $\mathcal{A}$ and $a \neq a'$, i.e., the separable effect estimands introduced in Section~\ref{sec:sep-intro}. In this framework, we assume that the treatment can be decomposed into two components, $N$ and $O$, and that in the present data setting, $N = O = A$ holds for all individuals, e.g., in a binary setting, all subjects receive either both active components, or both control components. Moreover, we consider the FFRCISTG model under the DAG in Figure~\ref{fig:separable-effects-dag}, in which both $N$ and $O$ may affect the post-treatment confounders $Z$. Our first result gives general tight bounds on $\psi_{aa'}$ in this model. We use ``tight'' (rather than ``sharp'') to indicate that these bounds are unimprovable, but not necessarily exactly attained by a compatible complete-data distribution under our model and assumptions.
	
	\begin{proposition}\label{prop:sep-partial}
		Under the FFRCISTG corresponding to the expanded graph in Figure~\ref{fig:separable-effects-dag}, and assuming that (i) $a,a' \in \mathrm{supp}(A \mid W)$ with $a \neq a'$, (ii) $\mathbb{P}_{Z(n = a, o = a')  \mid W} \ll \mathbb{P}_{Z \mid W}$ and $\mathbb{P}_{Z \mid W} \ll \mathbb{P}_{Z \mid W,A=c}$ for each $c\in\{a,a'\}$, and (iii) for $\mathbb{P}_{Z \mid W}$-almost all $z$, $\mathbb{P}_{M \mid W, A = a, Z = z} \ll \mathbb{P}_{M \mid W, A = a', Z = z}$,
		\[\mathbb{E}\bigg(\operatorname*{ess\,inf}_{Z \sim \mathbb{P}_{Z \mid W}} g_{a,a'}(W, Z) \, \bigg| \, W\bigg)\leq \mathbb{E}(Y(n = a, o = a') \mid W)\leq \mathbb{E}\bigg(\operatorname*{ess\,sup}_{Z \sim \mathbb{P}_{Z \mid W}} g_{a,a'}(W, Z) \, \bigg| \, W\bigg),\]
		where
		\[g_{a,a'}(W, z) = \int \mu_{a'}(W,z,m) \, d\mathbb{P}_{M \mid W, A = a, Z = z}(m).\]
		These conditional bounds are tight, and consequently, the marginal lower and upper bounds on $\psi_{aa'}$, given by $\mathbb{E}\big(\operatorname*{ess\,inf}_{Z \sim \mathbb{P}_{Z \mid W}} g_{a,a'}(W, Z)\big)$ and  $\mathbb{E}\big(\operatorname*{ess\,sup}_{Z \sim \mathbb{P}_{Z \mid W}} g_{a,a'}(W, Z)\big)$, are valid and tight when the stated positivity and support assumptions hold almost surely in $W$.
	\end{proposition}
	
	The proof of this last result is straightforward; we simply argue that under the FFRCISTG and the stated assumptions,
	\[\mathbb{E}(Y(n = a, o = a') \mid W) = \int g_{a,a'}(W, z) \, d\mathbb{P}_{Z(n = a, o = a') \mid W}(z).\]
	One conclusion we might reach upon inspection of Proposition~\ref{prop:sep-partial} is that the prospect of non-trivial partial identification of $\psi_{aa'}$ is fairly bleak, without further structure. Given that $\mathbb{P}_{Z(n = a, o = a') \mid W}$ is entirely unidentified without further structure, the bounds depend on the most extreme values that the nested regression function $g_{a,a'}(W, z)$ can take over all possible $z$ values. Notice that we have also assumed that the support of $Z(n = a, o = a')$ is contained in the observed support of $Z$; if this failed, the bounds could be even less favorable.
	
	In light of the above observations, we proceed by placing additional structure in the form of two complementary, interpretable sensitivity models. Each model is anchored at a setting in which point identification of $\psi_{aa'}$ is attainable: the absence of either $O\to Z$ or $N \to Z$ in the DAG of Figure~\ref{fig:separable-effects-dag}. In particular, consider the following two models: for $\Gamma \geq 1$,
	\begin{equation}\label{eq:sens-no-O}
		\frac{1}{\Gamma} \leq \frac{d\mathbb{P}_{Z(n = a, o = a') \mid W}}{d\mathbb{P}_{Z(n = a, o = a) \mid W}}(z) \leq \Gamma,
	\end{equation}
	\begin{equation}\label{eq:sens-no-N}
		\frac{1}{\Gamma} \leq \frac{d\mathbb{P}_{Z(n = a, o = a')\mid W}}{d\mathbb{P}_{Z(n = a', o = a')\mid W}}(z) \leq \Gamma.
	\end{equation}
	Both models are interpreted as holding for almost all $z$ relative to the denominator distribution, and almost surely in $W$. We emphasize that we consider only one model at a time, and do not assume  both simultaneously. Notice that each model bounds how far the unidentified off-diagonal $Z(n = a,o = a')$ distribution is from an identified diagonal distribution: that of $Z(n = a, o = a) \equiv Z(a)$ in \eqref{eq:sens-no-O} or $Z(n = a', o = a') \equiv Z(a')$ in \eqref{eq:sens-no-N}. These denominator distributions are identified under mild positivity conditions, e.g., so long as $\mathbb{P}(A = a \mid W) > 0$, we have $\mathbb{P}_{Z(n = a, o = a) \mid W} \equiv \mathbb{P}_{Z \mid W, A = a}$. When $\Gamma = 1$, sensitivity model~\eqref{eq:sens-no-O} corresponds to the assumption that $\mathbb{P}_{Z(n = a, o = a')\mid W} \equiv \mathbb{P}_{Z(n = a, o = a) \mid W}$, which would be implied by the absence of an effect of $O$ on $Z$. Likewise, sensitivity model~\eqref{eq:sens-no-N} corresponds to the assumption that $\mathbb{P}_{Z(n = a, o = a')\mid W} \equiv \mathbb{P}_{Z(n = a', o = a') \mid W}$, which would be implied by the absence of an effect of $N$ on $Z$. Therefore, we can think of each of these models as relaxing one of these assumptions, and we recommend adopting the sensitivity model corresponding to whichever arrow the researcher thinks is more plausibly ``weak'', e.g., to use model~\eqref{eq:sens-no-N} if the $N \to Z$ may be present but its effect not too strong.
	
	Models~\eqref{eq:sens-no-O} and~\eqref{eq:sens-no-N} are similar to sensitivity models developed for unmeasured confounding in observational studies due to~\citet{rosenbaum2002observational} and~\citet{tan2006distributional}. Notably, when $\Gamma > 1$, sharp bounds can be obtained in a similar manner as in~\citet{dorn2023sharp} for the marginal sensitivity model of~\citet{tan2006distributional}. Letting $\ell_b(z; W) = \frac{d\mathbb{P}_{Z(n = a, o = a') \mid W}}{d\mathbb{P}_{Z(n = b, o = b) \mid W}}(z)$, for $b = a$ (in model~\eqref{eq:sens-no-O}) or $b = a'$ (in model~\eqref{eq:sens-no-N}), sharp bounds on $\mathbb{E}(Y(n = a, o = a') \mid W)$ can be obtained by minimizing and maximizing $\mathbb{E}(\ell_b(Z; W)g_{a,a'}(W, Z) \mid W, A = b)$ subject to $\ell_b( \,\cdot \,; W) \in [\frac{1}{\Gamma}, \Gamma]$ and $\mathbb{E}(\ell_b( Z ; W)\mid W, A = b) = 1$.
	This formulation is particularly convenient as it is isomorphic to a fractional knapsack problem, which has known solutions (see, e.g., \citet{luedtke2016optimal}). The sharp bounds on $\psi_{aa'}$ under~\eqref{eq:sens-no-O} and~\eqref{eq:sens-no-N} are given in the following result. Again, we emphasize that the bounds are for each model separately, i.e., we either assume~\eqref{eq:sens-no-O} or~\eqref{eq:sens-no-N}, not both simultaneously.
	
	Before stating the result, we introduce some additional notation. First, for simplicity, we write $g(W,Z)=g_{a,a'}(W,Z)$ and suppress dependence on the evaluation points $a,a',b$ and on $\Gamma$ throughout. Second, we define the quantile functions
	\begin{align*}
		Q^-(W)
		&=
		\inf\left\{
		q:
		\mathbb{P}(g(W,Z)\leq q \mid W,A=b)
		\geq \frac{1}{1+\Gamma}
		\right\}, \\
		Q^+(W)
		&=
		\inf\left\{
		q:
		\mathbb{P}(g(W,Z)\leq q \mid W,A=b)
		\geq \frac{\Gamma}{1+\Gamma}
		\right\},
	\end{align*}
	and the optimizing likelihood ratios yielding the lower and upper bounds
	\[
	\ell^\pm(W,Z)
	=
	\Gamma^{\pm\sgn(g(W,Z)-Q^\pm(W))}
	\one(g(W,Z)\neq Q^\pm(W))
	+
	c^\pm(W)\one(g(W,Z)=Q^\pm(W)),
	\]
	where
	\[
	c^\pm(W)
	=
	\frac{
		1 -
		\E\left(
		\Gamma^{\pm\sgn(g(W,Z)-Q^\pm(W))}
		\one(g(W,Z)\neq Q^\pm(W))
		\mid W,A=b
		\right)
	}{
		\mathbb{P}(g(W,Z)=Q^\pm(W) \mid W,A=b)
	}
	\]
	whenever the denominator is positive, and $c^\pm(W)=1$
	otherwise. As argued in the proof of Proposition \ref{prop:sep-sens-bounds}, these weights satisfy
	$\Gamma^{-1}\leq\ell^\pm(W,Z)\leq\Gamma$ and
	$
	\E(\ell^\pm(W,Z)\mid W,A=b)=1$. Below, we assume that $\widehat\ell^{\pm}(W, Z) \in [\Gamma^{-1}, \Gamma]$ as well.
	Therefore, letting
	\[
	H^\pm(W,Z)
	=
	Q^\pm(W)
	+
	\{g(W,Z)-Q^\pm(W)\}\ell^\pm(W,Z),
	\]
	we define
	\[
	\rho^\pm(W)
	:= \E(g(W, Z) \ell^\pm(W, Z) \mid A = b, W) = 
	\E(H^\pm(W,Z)\mid W,A=b).
	\]
	The following proposition provides sharp bounds on $\E(Y(n = a, o = a'))$ as a function of the sensitivity parameter $\Gamma$.
	\begin{proposition}\label{prop:sep-sens-bounds}
		Consider the FFRCISTG corresponding to the expanded graph in
		Figure~\ref{fig:separable-effects-dag}, and assume either sensitivity
		model~\eqref{eq:sens-no-O} with $b = a$, or
		model~\eqref{eq:sens-no-N} with $b = a'$, for some fixed
		$\Gamma \in (1,\infty)$.
		Suppose that, almost surely,
		(i) $a,a' \in \mathrm{supp}(A \mid W)$ with $a \neq a'$,
		(ii) $\mathbb{P}_{Z \mid W,A=b}
		\ll \mathbb{P}_{Z \mid W,A=a}$, and
		(iii)
		$\mathbb{P}_{Z \mid W,A=b}(dz)
		\mathbb{P}_{M \mid W,A=a,Z=z}(dm)
		\ll \mathbb{P}_{Z,M \mid W,A=a'}(dz,dm)$.
		Then
		\[
		\rho^-(W)
		\leq
		\E(Y(n=a,o=a') \mid W)
		\leq
		\rho^+(W).
		\]
		Moreover, these bounds are sharp, and integrating over the
		marginal distribution of $W$ yields the sharp bounds
		\[
		\psi^- \leq \psi_{aa'} \leq \psi^+,
		\]
		where $\psi^\pm=\E(\rho^\pm(W))$.
	\end{proposition}
	To estimate the bounds derived in Proposition \ref{prop:sep-sens-bounds}, we propose the estimators $\widehat\psi^\pm = \Pn \widehat\varphi^\pm$, where
	\begin{align}
		\varphi^\pm(O) & = \left[\frac{\one(A = a')}{\lambda_{b}^\dagger(W)} {\frac{\lambda_{b}(W, Z)}{\lambda_{a}(W, Z)}}\frac{\lambda_{a}(W, Z, M)}{\lambda_{a'}(W, Z, M)}\left\{Y - \mu_{a'}(W, Z, M)\right\} \right]\ell^\pm(W, Z) \notag \\
		& \hphantom{=} + \left[\frac{\one(A = a)}{\lambda_{b}^\dagger(W)} \frac{\lambda_b(W, Z)}{\lambda_{a}(W, Z)}\left\{\mu_{a'}(W, Z, M) - g_{a, a'}(W, Z)\right\} \right]\ell^\pm(W, Z) \notag \\
		& \hphantom{=} + \frac{\one(A = b)}{\lambda_b^\dagger(W)}\left\{H^\pm(W, Z) - \rho^\pm(W)\right\} + \rho^\pm(W).
		\label{eq:if-separable-bounds}
	\end{align}
	The proposed interval is
	\begin{align}\label{eq:sens_CI}
		\mathrm{CI}_{\alpha,\Gamma}
		= \left[\widehat\psi^- - c_{n,\alpha}\frac{\widehat\sigma^-_\Gamma}{\sqrt n},\;
		\widehat\psi^+ + c_{n,\alpha}\frac{\widehat\sigma^+_\Gamma}{\sqrt n}\right],
		\qquad (\widehat\sigma^\pm_\Gamma)^2
		=\Pn(\widehat\varphi^\pm-\widehat\psi^\pm)^2.
	\end{align}
	In the same spirit as~\citet{dorn2025doubly}, we report two results pertaining to the sharpness and the validity of the estimators. In particular, we find that, even if the quantile function is misspecified, the estimators $\Pn \widehat\varphi^\pm$ may still converge to valid, albeit conservative, bounds. As such, accurate estimation of the quantile function is not necessary for valid inference, but it is needed to ensure that the estimators converge to the sharp bounds.
	
	The next two results on the sharpness and validity of the estimated bounds are derived under a \textit{margin condition}, in a similar spirit as Assumption \ref{ass:discreteZ_margins}.
	
	\begin{assumption}\label{ass:margin_condition}
		For constants $C<\infty$ and $\gamma>0$, and $t > 0$
		\begin{align*}
			\mathbb{P}\left(
			0<|g(W,Z)-Q^\pm(W)|\leq t
			\mid W,A=b
			\right)
			\leq Ct^\gamma \quad a.e.
		\end{align*}
	\end{assumption}
	To state the following theorem, define
	\begin{align*}
		\widehat H^\pm(w,z)
		&=\widehat Q^\pm(w)
		+\{\widehat g(w,z)-\widehat Q^\pm(w)\}\widehat\ell^\pm(w,z), \\
		\overline\rho^\pm(w)
		&=\E(\widehat H^\pm(W,Z)\mid W=w,A=b,D^n).
	\end{align*}
	Thus $\overline\rho^\pm$ is the true conditional mean of the fitted function $\widehat H^\pm$, given the training sample $D^n$, and $\widehat\rho^\pm$ estimates this mean. We also define
	\begin{align*}
		R_n^\pm &= \|\widehat\mu_{a'}-\mu_{a'}\|_{2,WZM} \left\| \frac{\widehat\lambda_a} {\widehat\lambda_{a'}} - \frac{\lambda_a} {\lambda_{a'}} \right\|_{2,WZM} \\
		&\quad+ \|\widehat g-g\|_{2,WZ} \left\| \frac{\widehat\lambda_b} {\widehat\lambda_b^\dagger \widehat\lambda_a} - \frac{\lambda_b} {\lambda_b^\dagger\lambda_a} \right\|_{2,WZ} + \|\widehat\lambda_b^\dagger-\lambda_b^\dagger\|_{2,W} \left\| \widehat\rho^\pm - \overline\rho^\pm \right\|_{2,W} \\
		&\quad+ \|\widehat Q^\pm-Q^\pm\|_{2,W} \left\| 1- \E(\widehat\ell^\pm(W,Z)\mid W,A=b,D^n) \right\|_{2,W} \\
		&\quad+ \E\left(\left\{\sup_{z\in\operatorname{supp}(Z\mid W,A=b)} |\widehat g(W,z)-g(W,z)| + |\widehat Q^\pm(W)-Q^\pm(W)|\right\}^{1+\gamma}\right).
	\end{align*}
	The normalization error in $R_n^\pm$ combines second-stage regression error and residual calibration error. Specifically, let $\widehat{\E}(\widehat\ell^\pm(W,Z)\mid W,A=b,D^n)$ denote a fitted regression of the estimated optimizing likelihood ratio on $W$ among observations with $A=b$. By the triangle inequality,
	\begin{align*}
		&\left\|1-\E(\widehat\ell^\pm(W,Z)\mid W,A=b,D^n)\right\|_{2,W} \\
		&\leq \left\|\widehat{\E}(\widehat\ell^\pm(W,Z)\mid W,A=b,D^n)-\E(\widehat\ell^\pm(W,Z)\mid W,A=b,D^n)\right\|_{2,W} \\
		&\quad+\left\|1-\widehat{\E}(\widehat\ell^\pm(W,Z)\mid W,A=b,D^n)\right\|_{2,W}.
	\end{align*}
	The first term is the error in estimating the conditional mean of the fitted optimizing likelihood ratio; the second measures any remaining failure to calibrate that fitted mean to one. Exact calibration removes the second term, but leaves the regression-estimation error. This is a conditional analogue of the empirical probability constraints imposed on quantile-based treatment rules by \citet{luedtke2016optimal} and on quantile indicators by \citet{bonvini2022sensitivity}; here calibration is conditional on $W$ within the treatment stratum $A=b$. Finally, the exponent $\gamma$ in the last term of $R_n^\pm$ is meant to be the same as that entering Assumption \ref{ass:margin_condition}.
	\begin{theorem}[Convergence to the sharp bounds]
		\label{thm:sep-sens-sharpness}
		Suppose the conditions of
		Proposition~\ref{prop:sep-sens-bounds} and Assumption \ref{ass:margin_condition} hold, and the following conditions also hold:
		\begin{enumerate}
			\item The nuisance functions $\mu_{a'}$, $\lambda$, $\lambda^\dagger$, $g$, $Q^\pm$ and $\rho^\pm$ are consistently estimated in the corresponding norms $\|\cdot\|_{2,W}$, $\|\cdot\|_{2,WZ}$, or $\|\cdot\|_{2,WZM}$, according to their arguments.
			\item For each sign, $R_n^\pm = o_\Pb(n^{-1/2})$ and, for a conditional variance term $v(Z,W)$ defined in the proof:
			\begin{align*}
				\Pb\left(
				v(Z,W)
				\{\widehat\ell^\pm(W,Z)-c^\pm(W)\}^2
				\one(g(W,Z)=Q^\pm(W))
				\right) = o_\Pb(1).
			\end{align*}
		\end{enumerate}
		Then, it holds that
		\begin{align*}
			\sqrt{n}
			\begin{bmatrix}
				\Pn \widehat\varphi^-
				- \psi^-
				\\
				\Pn \widehat\varphi^+
				- \psi^+
			\end{bmatrix}
			\indist
			N\left(
			0,
			\mathrm{vcov}\left\{
			\begin{bmatrix}
				\varphi^-(O)
				\\
				\varphi^+(O)
			\end{bmatrix}
			\right\}
			\right).
		\end{align*}
	\end{theorem}
	The preceding result gives conditions under which, for a fixed $\Gamma > 1$, our proposed estimators are $\sqrt{n}$-consistent for the sharp bounds under sensitivity model~\eqref{eq:sens-no-O} or~\eqref{eq:sens-no-N}. Condition 1 in Theorem~\ref{thm:sep-sens-sharpness} means that the nuisance estimates must be consistent (at arbitrary rate) for their targets, whereas condition 2 combines a standard second-order bias term converging sufficiently fast to zero, with a consistency assumption on $\widehat{\ell}^\pm$ on the corresponding quantile tie events. In particular, these conditions can plausibly hold even when employing flexible machine-learning based estimators of the nuisance functions. We note that, when $Z$ includes components with a continuous distribution, the second part of condition 2 is expected to hold in many cases.
	
	Finally, we conclude this section with a result establishing one-sided coverage even in settings where the quantile functions $\widehat{Q}^\pm(w)$ are misspecified or converge too slowly to the truth for Theorem \ref{thm:sep-sens-sharpness} to hold. The next result, which is akin to Theorem 4 in \cite{dorn2025doubly}, gives valid, potentially conservative one-sided Wald limits. Our setting is slightly more involved because the function $g(W, Z)$ needs to be estimated, whereas, in their model, the ``role of $g(W, Z)$'' is played by the observed outcome $Y$.
	
	To introduce the result, let us first replace Assumption \ref{ass:margin_condition} with the same assumption defined in terms of $\widehat{Q}^+(w)$.
	\begin{assumption}\label{ass:margin_condition_qhat}
		For constants $C<\infty$ and $\gamma>0$, and $t > 0$
		\begin{align*}
			\mathbb{P}\left(
			0<|g(W,Z)-\widehat{Q}^\pm(W)|\leq t
			\mid W,A=b, D^n
			\right)
			\leq Ct^\gamma \quad a.e.
		\end{align*}
	\end{assumption}
	Let us also define
	\begin{align*}
		\widetilde R_n^\pm &= \|\widehat\mu_{a'}-\mu_{a'}\|_{2,WZM} \left\| \frac{\widehat\lambda_a} {\widehat\lambda_{a'}} - \frac{\lambda_a} {\lambda_{a'}} \right\|_{2,WZM} \\
		&\quad+ \|\widehat g-g\|_{2,WZ} \left\| \frac{\widehat\lambda_b} {\widehat\lambda_b^\dagger \widehat\lambda_a} - \frac{\lambda_b} {\lambda_b^\dagger\lambda_a} \right\|_{2,WZ} \\
		&\quad+ \|\widehat\lambda_b^\dagger-\lambda_b^\dagger\|_{2,W} \left\| \widehat\rho^\pm - \overline\rho^\pm \right\|_{2,W} + \E\left( \left\{\sup_{z\in\operatorname{supp}(Z\mid W,A=b)} |\widehat g(W,z)-g(W,z)|\right\}^{1+\gamma} \right).
	\end{align*}
	The exponent $\gamma$ in the last term of $\widetilde{R}_n^\pm$ is the same as that entering Assumption \ref{ass:margin_condition_qhat}.
	\begin{theorem}[Wald validity under quantile misspecification]
		\label{thm:sep-sens-wald-validity}
		Suppose the conditions of
		Proposition~\ref{prop:sep-sens-bounds} and Assumption \ref{ass:margin_condition_qhat} hold, as well as
		\begin{enumerate}
			\item The remainder term satisfies $ \widetilde R_n^\pm=o_{\mathbb{P}}(n^{-1/2})$ and there exist deterministic functions
			$\overline\varphi^\pm\in L_2(\mathbb{P})$ such that $ \|\widehat\varphi^\pm-\overline\varphi^\pm\|_{2,P} = o_{\mathbb{P}}(1)$ and $\operatorname{Var}\{\overline\varphi^\pm(O)\}>0$.
		\end{enumerate}
		Then, it holds that
		\begin{align*}
			\liminf_{n\to\infty}
			\mathbb{P}\left(
			\psi^+
			\leq
			\widehat\psi^+
			+
			z_{1-\alpha}
			\sqrt{
				\frac{
					\Pn(\widehat\varphi^+
					-\widehat\psi^+)^2
				}{n}
			}
			\right)
			&\geq1-\alpha,
			\\
			\liminf_{n\to\infty}
			\mathbb{P}\left(
			\widehat\psi^-
			-
			z_{1-\alpha}
			\sqrt{
				\frac{
					\Pn(\widehat\varphi^-
					-\widehat\psi^-)^2
				}{n}
			}
			\leq\psi^-
			\right)
			&\geq1-\alpha,
		\end{align*}
		where $z_{1-\alpha}$ is the $(1-\alpha)$-quantile
		of the standard normal distribution.
	\end{theorem}
	\section{Simulation Study}\label{sec:simulation}
	In this section, we evaluate the finite-sample performance of the path-specific effect estimators we propose when either the mediator is binary or it is discrete with five categories. For each setting, we set the sample size $n = 4000$ and run 500 simulations.
	\subsection{Data generating processes}
	The covariates $W_1,\ldots,W_{10}$ are independent $\operatorname{Uniform}(-1,1)$ variables, with only the first five entering the data-generating process. We let $A\mid W=w\sim\operatorname{Bernoulli}\{\pi(w)\}$ and $Z\mid A=a,W=w\sim\operatorname{Beta}\{8r_a(w),8[1-r_a(w)]\}$, where
	\begin{align*}
		\operatorname{logit}\pi(w)&=0.3w_1-0.3w_2+0.2w_3+0.2w_4-0.2w_5,\\
		\operatorname{logit}r_a(w)&=-0.3+0.6a+0.3w_1-0.2w_2+0.2w_3+0.2w_4-0.1w_5+0.2aw_1.
	\end{align*}
	For the binary mediator setting, we set $M\mid A=a,W,Z\sim\operatorname{Bernoulli}\{q_a(W,Z)\}$, where
	\begin{align*}
		\operatorname{logit}q_a(w,z)
		&=0.1+0.5a+6(z-0.5)+0.6az\\
		&\quad+0.3w_1-0.2w_2+0.2w_3+0.2zw_4-0.2aw_5.
	\end{align*}
	We then sample $Y \mid A = a, W = w, Z = z, M = m \sim \operatorname{Bernoulli}\{\mu_{am}(w,z)\}$, where
	\begin{align*}
		\operatorname{logit}\mu_{0m}(w,z)&=g_0(w,z)+m\{1.1+6(z-0.5)-0.2w_5\},\\
		\operatorname{logit}\mu_{1m}(w,z)&=g_1(w,z)+m\,d(w,z),\\
		g_0(w,z)&=-2+0.6z+0.25w_1-0.25w_2+0.2w_3+0.2zw_4,\\
		g_1(w,z)&=-1.6+z+0.25w_1-0.25w_2+0.2w_3+0.2zw_4, \\
		d(w,z)&=0.66+2.65(z-0.5)+0.02w_1-0.01w_2+0.02w_3 +0.03(z-0.5)w_4-0.02w_5.
	\end{align*}
	For the categorical mediator, $M\in\{0,1,2,3,4\}$, letting $t(z)=0.20(2z-1)$ and
	\[
	\ell_a(w,z)=\operatorname{logit}q_a(w,z)-2(z-0.5)-0.2az,
	\]
	we sample $M \mid A = a, W = w, Z = z$ with probabilities proportional to
	\[
	\left(\tfrac12 e^{-t(z)},\ \tfrac12 e^{t(z)},\
	\tfrac13 e^{\ell_a(w,z)-t(z)},\ \tfrac13 e^{\ell_a(w,z)},\
	\tfrac13 e^{\ell_a(w,z)+t(z)}\right).
	\]
	Finally, letting $b_m=\one(m\geq2)$ and $(\xi_0,\xi_1,\xi_2,\xi_3,\xi_4)=(-1,1,-1,0,1)$, we sample $Y \mid A = a, W, Z, M = m \sim \operatorname{Bernoulli}\{\mu_{am}(W,Z)\}$, where
	\begin{align*}
		\operatorname{logit}\mu_{0m}(w,z)
		&=g_0(w,z)+b_m\{1.1+6(z-0.5)-0.2w_5\}\\
		&\quad+0.2\xi_m+(z-0.5)\one(m=4),\\
		\operatorname{logit}\mu_{1m}(w,z)
		&=g_1(w,z)+b_m\{0.66+4(z-0.5)\}\\
		&\quad+0.2\xi_m+(z-0.5)\one(m=4).
	\end{align*}
	In both settings, the dependence between $Z(0) \mid W$ and $Z(1) \mid W$ is specified by $Z(a)=Q_a\{\Phi(G_a)\mid W\}$, where $Q_a$ is the Beta quantile function and $(G_0,G_1)$ is jointly Gaussian with standard normal margins and correlation $\rho\in\{-1,0,1\}$, independently of $W$.
	
	Here and in Section~\ref{sec:application}, we use $\chi_{P_j}$ for the paths defined in Section~\ref{sec:path-intro}, with the alternative treatment reference levels specified below.

	For the means $\psi_{(a_1,a_2,a_3,a_4)}=\E\{Y(a_1,Z(a_2),M(a_4,Z(a_3)))\}$ from Section~\ref{sec:path}, we consider
	\begin{align*}
		& \mathrm{TE}=\psi_{(1,1,1,1)}-\psi_{(0,0,0,0)}, \quad  \chi_{P_1} =\psi_{(1,0,0,0)}-\psi_{(0,0,0,0)},\quad
		\chi_{P_2} =\psi_{(1,1,0,0)}-\psi_{(1,0,0,0)}, \\
		& \chi_{P_3}=\psi_{(1,1,1,0)}-\psi_{(1,1,0,0)},\quad \text{and} \quad \chi_{P_4}=\psi_{(1,1,1,1)}-\psi_{(1,1,1,0)}.
	\end{align*}
	The total effect satisfies $\mathrm{TE}=\sum_{j=1}^4\chi_{P_j}$. Only $\chi_{P_2}$ and $\chi_{P_3}$ are partially identified. Table \ref{tab:sim-truth} summarizes the true values of the targets derived from the two data-generating processes considered.
	
	\begin{table}[!htbp]
		\centering\small
		\caption{Population reference values across the two data-generating processes.}
		\label{tab:sim-truth}
		\setlength{\tabcolsep}{3pt}
		\renewcommand{\arraystretch}{1.05}
		\begin{tabular}{llcccc}
			\toprule
			& & & \multicolumn{3}{c}{Scalar target} \\
			\cmidrule(lr){4-6}
			Effect & Value or sharp bounds & Regularized bounds ($\epsilon=0.01$) & $\rho=-1$ & $\rho=0$ & $\rho=1$ \\
			\midrule
			\multicolumn{6}{l}{\textit{Binary mediator}} \\
			$\chi_{P_1}$ & $0.049$ & --- & --- & --- & --- \\
			$\chi_{P_4}$ & $0.022$ & --- & --- & --- & --- \\
			$\mathrm{TE}$ & $0.17$ & --- & --- & --- & --- \\
			$\chi_{P_2}$ & $[0.029, 0.068]$ & --- & $0.029$ & $0.048$ & $0.068$ \\
			$\chi_{P_3}$ & $[0.034, 0.073]$ & --- & $0.073$ & $0.053$ & $0.034$ \\
			\addlinespace
			\multicolumn{6}{l}{\textit{Five-category mediator}} \\
			$\chi_{P_1}$ & $0.054$ & --- & --- & --- & --- \\
			$\chi_{P_4}$ & $0.027$ & --- & --- & --- & --- \\
			$\mathrm{TE}$ & $0.20$ & --- & --- & --- & --- \\
			$\chi_{P_2}$ & $[0.046, 0.089]$ & $[0.055, 0.080]$ & $0.046$ & $0.067$ & $0.089$ \\
			$\chi_{P_3}$ & $[0.031, 0.073]$ & $[0.040, 0.064]$ & $0.073$ & $0.052$ & $0.031$ \\
			\bottomrule
		\end{tabular}
		\par\smallskip\begin{minipage}{\linewidth}\footnotesize
		\end{minipage}
	\end{table}
	
	\subsection{Estimation and evaluation}\label{sec:sim-estimation}
	All methods to estimate the nuisance functions retain the ten baseline covariates. The method \emph{RF} refers to the case where random forests are used for all regression nuisances and quantile forests are used for the conditional distributions of $Z$ entering the bounds. \emph{GAM+RF} uses generalized additive models (GAMs) for all scalar regression nuisances, retaining quantile forests for the conditional distributions entering the bounds; for categorical $M$, it additionally uses random forests to estimate mediator probabilities directly. In the categorical setting, both RF and GAM+RF use the full mediator categories without DGP-specific grouping or slope features. The method \emph{Parametric} uses the correctly specified models for all nuisances and estimates the nested regressions by integration. \emph{Parametric+RF} refers to the same procedure as \emph{Parametric} except that the conditional distributions entering the estimation of the bounds are constructed via quantile forests; its point-effect estimates are therefore identical to those obtained by \emph{Parametric}. Finally, \emph{Oracle} relies on the true nuisance functions to construct all estimators. To estimate the bounds when $M$ is binary, we implemented the estimators from Theorem \ref{thm:estimator_bounds_bivariateM}, whereas when $M$ is categorical, we implemented those from Theorem \ref{thm:estimator_bounds_discreteM}. In the latter case, the bounds come from the EOT problem with $\epsilon = 0.01$ regularization and are thus deterministically enlarged by $ \Delta_{0.01}=4\{0.01\log(11)+0.005\}\simeq0.115916$. All code is available at \url{https://github.com/matteobonvini/replication-sharpmed}.
	
	\subsection{Results}\label{sec:sim-results}
	Table~\ref{tab:sim-point} reports bias, root mean squared error (RMSE), coverage, and mean interval length for the point-identified effects. When the nuisance functions are known or estimated by correctly specified models the coverage is close to nominal. The \textit{GAM+RF} method also results in close to nominal coverage. However, we observe some undercoverage for \textit{RF} when the direct effect is considered in either setting, and for the mediator effect in the categorical setting. The coverage for the total effect is close to the nominal value for all methods.
	
	\begin{table}[!htbp]
		\centering\small
		\caption{Point-identified effects in 500 replications at $n=4000$.}
		\label{tab:sim-point}
		\setlength{\tabcolsep}{3pt}
		\renewcommand{\arraystretch}{1.05}
		\begin{tabular}{llrrrrrrrr}
			\toprule
			&  & \multicolumn{4}{c}{Binary mediator} & \multicolumn{4}{c}{Five-category mediator} \\
			\cmidrule(lr){3-6}\cmidrule(lr){7-10}
			Effect & Method & Bias & RMSE & Cov. & Length & Bias & RMSE & Cov. & Length \\
			\midrule
			$\chi_{P_1}$ & RF & 0.0097 & 0.0204 & 91.8 & 0.070 & 0.0116 & 0.0206 & 89.4 & 0.063 \\
			$\chi_{P_1}$ & GAM+RF & 0.0004 & 0.0172 & 93.2 & 0.065 & 0.0006 & 0.0168 & 94.2 & 0.063 \\
			$\chi_{P_1}$ & Parametric & 0.0009 & 0.0197 & 95.0 & 0.076 & 0.0005 & 0.0210 & 94.4 & 0.079 \\
			$\chi_{P_1}$ & Parametric+RF & 0.0009 & 0.0197 & 95.0 & 0.076 & 0.0005 & 0.0210 & 94.4 & 0.079 \\
			$\chi_{P_1}$ & Oracle & 0.0008 & 0.0180 & 94.0 & 0.069 & 0.0006 & 0.0183 & 95.6 & 0.067 \\
			\addlinespace
			$\chi_{P_4}$ & RF & 0.0019 & 0.0075 & 95.4 & 0.031 & 0.0015 & 0.0075 & 90.6 & 0.025 \\
			$\chi_{P_4}$ & GAM+RF & -0.0005 & 0.0059 & 96.2 & 0.025 & 0.0007 & 0.0075 & 96.2 & 0.031 \\
			$\chi_{P_4}$ & Parametric & -0.0002 & 0.0061 & 95.8 & 0.025 & 0.0005 & 0.0091 & 95.4 & 0.036 \\
			$\chi_{P_4}$ & Parametric+RF & -0.0002 & 0.0061 & 95.8 & 0.025 & 0.0005 & 0.0091 & 95.4 & 0.036 \\
			$\chi_{P_4}$ & Oracle & -0.0001 & 0.0053 & 94.6 & 0.021 & 0.0007 & 0.0073 & 95.0 & 0.027 \\
			\addlinespace
			$\mathrm{TE}$ & RF & 0.0027 & 0.0149 & 95.0 & 0.060 & 0.0028 & 0.0152 & 95.0 & 0.060 \\
			$\mathrm{TE}$ & GAM+RF & 0.0008 & 0.0143 & 95.0 & 0.058 & 0.0008 & 0.0146 & 94.8 & 0.057 \\
			$\mathrm{TE}$ & Parametric & 0.0006 & 0.0143 & 94.6 & 0.058 & 0.0006 & 0.0146 & 95.4 & 0.058 \\
			$\mathrm{TE}$ & Parametric+RF & 0.0006 & 0.0143 & 94.6 & 0.058 & 0.0006 & 0.0146 & 95.4 & 0.058 \\
			$\mathrm{TE}$ & Oracle & 0.0006 & 0.0143 & 94.2 & 0.057 & 0.0005 & 0.0145 & 95.0 & 0.057 \\
			\bottomrule
		\end{tabular}
	\end{table}
	
	Table~\ref{tab:sim-binary-partial} reports similar findings for the partially identified effects in the binary setting. ``IM'' refers to the approach by \cite{imbens2004confidence} to construct confidence intervals calibrated for coverage of the true scalar target. Notice that varying the correlation $\rho$ between $Z(1)$ and $Z(0)$ given $W$ only changes the scalar targets but not the observed data distribution nor the partially identified region. Finally, Table~\ref{tab:sim-multilevel-partial} reports the results for the setting where $M$ is categorical. It separates regularized-region coverage from coverage after deterministic enlargement. In particular, ``Reg.'' and ``Sharp'' assess containment of the entire regularized and sharp regions, respectively. IM$_\rho$ considers the scalar truth at the indicated correlation $\rho$. Sharp and IM include the deterministic enlargement by $\Delta_{0.01}$. For the regularized region, Oracle and both parametric variants have coverage close to the nominal value. \textit{GAM+RF} improves coverage over \textit{RF}, from 82.2\% to 92.4\% for $\chi_{P_2}$ and from 74.2\% to 91.0\% for $\chi_{P_3}$, but remains below the nominal 95\% level. For the coverage of the sharp region or scalar truth after the deterministic enlargement, all methods show 100\% empirical coverage. This, however, comes at the price of a substantial increase in mean interval length, thus showing that the enlargement is quite conservative in this setting. It motivates the study of alternative methods to carry out direct inference on the sharp bounds without regularization.
	
	\begin{table}[!htbp]
		\centering\small
		\caption{Coverage and mean CI length for partially identified effects when $M$ is binary.}
		\label{tab:sim-binary-partial}
		\setlength{\tabcolsep}{3pt}
		\renewcommand{\arraystretch}{1.05}
		\begin{tabular}{llcccccc}
			\toprule
			&  & \multicolumn{3}{c}{IM coverage} & Region coverage & \multicolumn{2}{c}{Mean length} \\
			\cmidrule(lr){3-5}\cmidrule(lr){7-8}
			Effect & Method & $\rho=-1$ & $\rho=0$ & $\rho=1$ &  & IM & Region \\
			\midrule
			$\chi_{P_2}$ & RF & 93.6 & 98.2 & 86.0 & 85.8 & 0.088 & 0.096 \\
			$\chi_{P_2}$ & GAM+RF & 95.4 & 99.0 & 96.8 & 94.8 & 0.103 & 0.114 \\
			$\chi_{P_2}$ & Parametric & 95.2 & 99.2 & 97.0 & 94.8 & 0.109 & 0.120 \\
			$\chi_{P_2}$ & Parametric+RF & 96.2 & 99.2 & 97.6 & 96.0 & 0.112 & 0.123 \\
			$\chi_{P_2}$ & Oracle & 96.2 & 99.4 & 96.2 & 96.6 & 0.098 & 0.109 \\
			\addlinespace
			$\chi_{P_3}$ & RF & 80.2 & 96.8 & 95.6 & 82.8 & 0.071 & 0.078 \\
			$\chi_{P_3}$ & GAM+RF & 96.4 & 99.2 & 97.4 & 96.2 & 0.087 & 0.095 \\
			$\chi_{P_3}$ & Parametric & 95.4 & 99.2 & 95.4 & 94.4 & 0.085 & 0.092 \\
			$\chi_{P_3}$ & Parametric+RF & 96.2 & 99.2 & 97.6 & 95.0 & 0.088 & 0.097 \\
			$\chi_{P_3}$ & Oracle & 96.4 & 99.6 & 96.2 & 95.8 & 0.079 & 0.086 \\
			\bottomrule
		\end{tabular}
	\end{table}
	\begin{table}[!htbp]
		\centering\small
		\caption{Coverage and mean CI length for partially identified effects  when $M$ is categorical.}
		\label{tab:sim-multilevel-partial}
		\setlength{\tabcolsep}{3pt}
		\renewcommand{\arraystretch}{1.05}
		\begin{tabular}{llrrrrrrrr}
			\toprule
			&  & \multicolumn{5}{c}{Coverage (\%)} & \multicolumn{3}{c}{Mean length} \\
			\cmidrule(lr){3-7}\cmidrule(lr){8-10}
			Effect & Method & Reg. & Sharp & IM$_{-1}$ & IM$_0$ & IM$_1$ & Reg. & Sharp & IM \\
			\midrule
			$\chi_{P_2}$ & RF & 82.2 & 100.0 & 100.0 & 100.0 & 100.0 & 0.062 & 0.294 & 0.286 \\
			$\chi_{P_2}$ & GAM+RF & 92.4 & 100.0 & 100.0 & 100.0 & 100.0 & 0.073 & 0.305 & 0.297 \\
			$\chi_{P_2}$ & Parametric & 95.8 & 100.0 & 100.0 & 100.0 & 100.0 & 0.094 & 0.326 & 0.315 \\
			$\chi_{P_2}$ & Parametric+RF & 96.4 & 100.0 & 100.0 & 100.0 & 100.0 & 0.096 & 0.328 & 0.317 \\
			$\chi_{P_2}$ & Oracle & 95.0 & 100.0 & 100.0 & 100.0 & 100.0 & 0.081 & 0.313 & 0.304 \\
			\addlinespace
			$\chi_{P_3}$ & RF & 74.2 & 100.0 & 100.0 & 100.0 & 100.0 & 0.046 & 0.278 & 0.273 \\
			$\chi_{P_3}$ & GAM+RF & 91.0 & 100.0 & 100.0 & 100.0 & 100.0 & 0.059 & 0.291 & 0.285 \\
			$\chi_{P_3}$ & Parametric & 95.6 & 100.0 & 100.0 & 100.0 & 100.0 & 0.065 & 0.297 & 0.290 \\
			$\chi_{P_3}$ & Parametric+RF & 96.4 & 100.0 & 100.0 & 100.0 & 100.0 & 0.067 & 0.299 & 0.292 \\
			$\chi_{P_3}$ & Oracle & 95.4 & 100.0 & 100.0 & 100.0 & 100.0 & 0.058 & 0.290 & 0.285 \\
			\bottomrule
		\end{tabular}
	\end{table}

	\section{Data Application}\label{sec:application}
	
	In this section, we apply the sharp-bound and EOT methods from Sections~\ref{sec:binary_mediator_estimators} and~\ref{sec:multilevel_mediator} to the National Job Corps Study
	\citep{schochet2008jobcorps}, using the public replication data
	\citep{schochet2019jobcorpsdata}\footnote{\url{https://www.openicpsr.org/openicpsr/project/113269/version/V1/view}}. Treatment $A$ denotes randomized assignment
	to the program group. The outcome
	$Y$ is the average weekly earnings in the third year after assignment
	(\texttt{EARNY3}), measured in 1995 dollars and averaged over all 52 weeks,
	including weeks with zero earnings. The mediator is any employment in the
	second year, $M=\one\{\texttt{PWORKY2}>0\}$. We consider five first-year measures as a joint vector of potential recanting witnesses $Z$: any arrest or charge
	involving a delinquency or criminal complaint; participation in education or training;
	the fraction of weeks employed; average weekly earnings; and receipt of
	drug or alcohol treatment. The first, second, and fifth components are
	binary, while employment fraction and earnings are continuous. We consider 27 pre-treatment covariates $W$ describing demographics,
	education and vocational credentials, arrest and employment histories,
	earnings, family circumstances, and benefit receipt. Appendix~\ref{app:job-corps-eot} reports the analysis with a three-category mediator: no employment, some employment, and employment in all 52 weeks. The results are largely in agreement with those based on the dichotomized mediator.
	
	Among 11,313 respondents to the 48-month follow-up, the analysis
	includes 10,512 with observed $A$, $Z$, $M$, and $Y$: 6,366
	in the treated-group and 4,146 in the control-group. There are
	2,658 units with no employment and 7,854 with any employment in year 2.
	
	Letting $\psi_{(a_1,a_2,a_3,a_4)}
	=\E\{Y(a_1,Z(a_2),M(a_4,Z(a_3)))\},$ we use the same path notation and treatment reference levels as in Section~\ref{sec:simulation} and consider the following contrasts:
	\begin{align*}
		& \mathrm{TE}=\psi_{(1,1,1,1)}-\psi_{(0,0,0,0)}, \quad \chi_{P_1}=\psi_{(1,0,0,0)}-\psi_{(0,0,0,0)},\quad
		\chi_{P_2}=\psi_{(1,1,0,0)}-\psi_{(1,0,0,0)}, \\
		& \chi_{P_3}=\psi_{(1,1,1,0)}-\psi_{(1,1,0,0)},\quad \chi_{P_4}=\psi_{(1,1,1,1)}-\psi_{(1,1,1,0)}, \\
		& \mathrm{NDE}=\chi_{P_1}+\chi_{P_2}=\psi_{(1,1,0,0)}-\psi_{(0,0,0,0)}, \\
		& \mathrm{NIE}=\chi_{P_3}+\chi_{P_4}=\psi_{(1,1,1,1)}-\psi_{(1,1,0,0)}.
	\end{align*}
	Here NDE and NIE denote the pure/natural direct effect and (total) natural indirect effect, respectively, and $\mathrm{NDE}+\mathrm{NIE}=\mathrm{TE}$.
	The total effect and the path-specific effects $\chi_{P_1}$ and $\chi_{P_4}$ are point identified under
	Proposition~\ref{prop:point_identification}. The effects $\chi_{P_2}$, $\chi_{P_3}$, NDE, and NIE share
	the partially identified mean $\psi_{(1,1,0,0)}$, whose sharp population
	bounds follow from Proposition~\ref{prop:population_bounds_binaryM}.
	
	To estimate the nuisance functions we employ stacking with cross-fitting, where the learner library consists of a training-mean predictor, generalized linear and additive models, lasso with pairwise interactions, random forests, and gradient-boosted trees. We use quantile forests to estimate the conditional distribution of $Z$ given $W$. The code is available at \url{https://github.com/matteobonvini/replication-sharpmed}. We estimate the sharp bounds by rearrangement and compare them with the EOT-based ones ($\epsilon = 1$) using the same fitted nuisances, cross-fitting folds. We note that, strictly speaking, not all the assumptions of Theorem 2 are met in this application since the distribution of $Z \mid W, A$ has atoms; we nevertheless include the corresponding inferential results for illustration.
	
	For deterministic enlargement, we use the working support assumption $|U(w,z)|\leq B=1500$, where $U(w,z)=\mu_1(w,z,1)-\mu_1(w,z,0)$. This appears a plausible condition given that we observe the largest fitted absolute contrast to be \$748.86 in our analysis. Proposition~\ref{prop:population_bounds_discreteM} then yields a deterministic enlargement of \$4.18 per endpoint.
	
	For NDE and NIE, we combine the component influence functions before estimating standard errors and calibrate Imbens--Manski intervals using the resulting endpoint estimates.
	
        	\begin{table}[!htbp]
		\centering
		\small
		\caption{Job Corps: effects on year-3 average weekly earnings with binary year-2 employment as mediator, in 1995 dollars.}
		\label{tab:job-corps-effects}
		\setlength{\tabcolsep}{4pt}
		\renewcommand{\arraystretch}{1.12}
		\begin{tabular}{@{}llcc@{}}
			\toprule
			Effect & Method & Estimate or region & Nominal 95\% interval \\
			\midrule
			Total effect & Point estimate & $13.76$ & $[7.45,\ 20.08]$ \\
			$\chi_{P_1}$: $A\to Y$ & Point estimate & $7.32$ & $[0.42,\ 14.21]$ \\
			\addlinespace
			$\chi_{P_2}$: $A\to Z\to Y$ & Sharp & $[2.75,\ 8.91]$ & $[-0.84,\ 12.51]$ \\
			& EOT & $[3.79,\ 7.64]$ & $[0.22,\ 11.18]$ \\
			& EOT + enlargement & $[-0.39,\ 11.82]$ & $[-3.95,\ 15.36]$ \\
			\addlinespace
			$\chi_{P_3}$: $A\to Z\to M\to Y$ & Sharp & $[-6.04,\ 0.12]$ & $[-7.95,\ 2.12]$ \\
			& EOT & $[-4.77,\ -0.92]$ & $[-6.56,\ 1.00]$ \\
			& EOT + enlargement & $[-8.95,\ 3.26]$ & $[-10.74,\ 5.19]$ \\
			\addlinespace
			$\chi_{P_4}$: $A\to M\to Y$ & Point estimate & $3.58$ & $[1.12,\ 6.03]$ \\
			\addlinespace
			NDE & Sharp & $[10.07,\ 16.22]$ & $[4.95,\ 21.42]$ \\
			& EOT & $[11.10,\ 14.96]$ & $[5.96,\ 20.16]$ \\
			& EOT + enlargement & $[6.92,\ 19.14]$ & $[1.83,\ 24.28]$ \\
			\addlinespace
			NIE & Sharp & $[-2.46,\ 3.70]$ & $[-4.48,\ 5.94]$ \\
			& EOT & $[-1.19,\ 2.66]$ & $[-3.11,\ 4.82]$ \\
			& EOT + enlargement & $[-5.38,\ 6.84]$ & $[-7.29,\ 9.00]$ \\
			\bottomrule
		\end{tabular}
	\end{table}	
	As shown in Table~\ref{tab:job-corps-effects}, the estimated total effect is an increase of \$13.76 per week, with 95\% confidence interval $[7.45,20.08]$. The direct effect and the $A\to M\to Y$ effect also have positive confidence intervals. The EOT regions are narrower than the estimated sharp regions before enlargement, while the enlarged regions are wider. The unenlarged EOT interval for $\chi_{P_2}$ is positive, $[0.22,11.18]$, whereas its sharp and enlarged EOT intervals include zero. The intervals for $\chi_{P_3}$ and NIE include zero under all three procedures. The NDE interval remains positive after enlargement, while the NIE interval includes zero under all three procedures. Our analysis thus provides evidence of a positive effect of program assignment on year-3 weekly earnings, with two statistically significant causal pathways: the direct path and an indirect path mediated by year-2 employment that does not pass through the year-1 recanting witness variables considered.
	
	\section{Discussion}\label{sec:discussion}
    The mechanistic understanding promised by causal mediation analysis is widely sought after across virtually every scientific domain. As intermediate mediating variables are generally not under direct experimental control, one must acknowledge the potentially quite complex treatment-induced confounding of the mediator-outcome relationship. However, existing strategies for defining, identifying and estimating meaningful mechanistic causal effects in the presence of such post-treatment confounding have distinct, well-established drawbacks. Our approach is therefore to target `true' mechanistic quantities---natural path-specific effects, and separable effects---while characterizing and acknowledging fundamental limits of their identification.
    
	In this vein, we have developed several identification and estimation strategies for mediation analysis with measured recanting witnesses. Under the NPSEM-IE, an optimal transport formulation characterizes the uncertainty about the joint distribution of the recanting witness under different treatment levels and yields sharp bounds on natural path-specific effects. The proposed estimation procedures accommodate discrete recanting witnesses with arbitrary mediators, as well as, alternatively, binary or multilevel mediators with arbitrary recanting witnesses. For multilevel mediators, we have employed entropic regularization to target a smooth estimand, and provided an explicit approximation bound for inference on the original causal quantity. All the estimators considered are based on semiparametric efficiency theory and rely on influence function-based corrections to allow flexible nuisance estimation under certain rate conditions. For separable effects under the FFRCISTG, the unrestricted distribution of post-treatment confounders under unobserved combinations of treatment components induces substantial uncertainty, while assuming away the existence of such confounders can be too strong in practice. We have therefore proposed a pair of likelihood ratio-based  sensitivity models to assess the robustness of the estimates to departures from the assumption of no recanting witnesses.
	
	Finally, in parallel work, we are extending these results to the case when the treatment is continuous. In future work, it would be important to propose and study debiased estimators for the bounds on partially-identified causal pathways when both the recanting witnesses and the mediators are arbitrary random variables. Furthermore, even when the mediator is categorical (and the recanting witness arbitrary), a natural question is whether interpretable margin conditions can be leveraged to derive debiased estimators without entropic regularization.

	\section*{Acknowledgements}
	Dr. Levis was supported by the National Library of Medicine, \#1R01LM014800-01A1. Dr. Bonvini was supported by the National Science Foundation, DMS \#2413891. The authors used ChatGPT to assist with proofreading the manuscript and in writing the code for the simulations and data analysis. All AI-assisted outputs were reviewed and verified by the authors, who take full responsibility for the content of the manuscript.

	\clearpage
	
	\section*{References}
	\vspace{-1cm}
	\bibliographystyle{asa}
	\bibliography{bibliography.bib}
	
	\clearpage
	
	\begin{appendices}
		
		\section{Approximation error of entropic optimal transport}\label{app:distance}
		
		Before presenting the following result, we recall some basic definitions. Suppose $X \in \mathcal{X}$ and $Y \in \mathcal{Y}$ are random vectors with joint distribution $\gamma$ (i.e., $(X, Y) \sim \gamma$), and marginals $P$ and $Q$ (i.e., $X \sim P$, $Y \sim Q$)---the set of all joint distributions with these marginals is denoted $\mathcal{J}(P, Q)$. If $P$ and $Q$ are defined on the same measurable space, we write $\mathrm{KL}(P \parallel Q) \coloneqq \int \log{\left(\frac{dP}{dQ}\right)} \, dP$ if $P \ll Q$, and otherwise $\mathrm{KL}(P \parallel Q) \coloneqq \infty$; it holds that $\mathrm{KL}(P \parallel Q) \geq 0$ and $\mathrm{KL}(P \parallel Q) = 0 \iff P = Q$. We write $I_{\gamma}(X; Y) = I_{\gamma}(Y; X) = \mathrm{KL}(\gamma \parallel P \otimes Q)$ for the mutual information between $X$ and $Y$, which is well-defined regardless of whether $X$ and $Y$ share the same measurable space. Suppose that $Y$ can be decomposed as $Y = (Y_1, Y_2)$. The conditional mutual information of $Y_1$ and $Y_2$ given $X$ is $I_{\gamma}(Y_1; Y_2 \mid X) = \mathbb{E}_{X \sim P}(\mathrm{KL}(\gamma_{Y_1, Y_2 \mid X} \parallel \gamma_{Y_1 \mid X} \otimes \gamma_{Y_2 \mid X}))$, where $\gamma_{W \mid X=x}$ is the conditional distribution of $W$ given $X = x$ under $\gamma$. We have $I_{\gamma}(Y_1; Y_2 \mid X) = 0 \iff Y_1 \ind Y_2 \mid X$, and $I_{\gamma}(Y_1; (X, Y_2)) = I_{\gamma}(Y_1; X) + I_{\gamma}(Y_1; Y_2 \mid X)$. Finally, if $Y$ takes values in a finite set $\mathcal{Y}$, we define the entropy $H_{\gamma}(Y) = - \sum_{y \in \mathcal{Y}} Q(\{y\}) \log{(Q(\{y\}))}$, and the conditional entropy $H_{\gamma}(Y \mid X) = - \mathbb{E}_{X \sim P}\left(\sum_{y \in \mathcal{Y}} \mathbb{P}_{\gamma}(Y = y \mid X) \log{(\mathbb{P}_{\gamma}(Y = y \mid X))}\right)$, using the convention $0\log 0 = 0$. It holds that (a) $I_{\gamma}(X; Y) = H_{\gamma}(Y) - H_{\gamma}(Y \mid X)$; and (b) $H_{\gamma}(Y) \leq \log{|\mathcal{Y}|}$. Throughout, we let $\mathbb{N} = \{1,2,\ldots\}$.
		
		\begin{proposition}\label{prop:deterministic_gap_discreteM}
			Let $\mu$, $\nu$ be probability measures on $(\mathbb{R}^d, \mathcal{B}(\mathbb{R}^d))$, and let
			\[
			K_0 = \inf_{\pi \in \mathcal{J}(\mu, \nu)}
			\int u^T v \, d\pi(u, v)
			\]
			denote the minimum of the $(\mu, \nu)$-Kantorovich optimal transport problem with bilinear cost. Let
			\[
			K_{\epsilon}
			= \inf_{\pi \in \mathcal{J}(\mu, \nu)}
			\left\{
			\int u^T v \, d\pi(u, v)
			+ \epsilon \,\mathrm{KL}(\pi \parallel \mu \otimes \nu)
			\right\}
			\]
			denote the minimum of the corresponding $\epsilon$-entropic problem for $\epsilon > 0$. Suppose $\mu$ is supported on $\mathcal{U}$ and $\nu$ is supported on $\mathcal{V}$, with $\mathcal{U}$ and $\mathcal{V}$ compact sets. For $j = 1,\ldots,d$, define
			\begin{align*}
				a_j &\coloneqq
				\max_{u \in \mathcal{U}} u_j - \min_{u \in \mathcal{U}} u_j,
				&
				b_j &\coloneqq
				\max_{v \in \mathcal{V}} v_j - \min_{v \in \mathcal{V}} v_j,
			\end{align*}
			and $L_j(t_j) \coloneqq b_j + t_j a_j$ for $t_j > 0$. Then, it holds that
			\begin{align*}
				0 \leq K_\epsilon - K_0
				&\leq
				\inf_{\substack{t_1,\ldots,t_d>0\\
						m_1,\ldots,m_d\in\mathbb{N}}}
				\left\{
				\sum_{j=1}^d \frac{L_j^2(t_j)}{16t_jm_j^2}
				+ \epsilon \sum_{j=1}^d \log m_j
				\right\} \\
				&= \sum_{j=1}^d
				\inf_{m_j\in\mathbb{N}}
				\left(
				\frac{a_jb_j}{4m_j^2} + \epsilon \log m_j
				\right).
			\end{align*}
		\end{proposition}
		
		\begin{proof}
			The first inequality is immediate by non-negativity of the Kullback--Leibler divergence. For the second inequality, we adapt the quantization approach developed in~\citet{eckstein2024convergence}. Let $\pi_0$ be an optimal coupling such that $K_0 = \int u^T v \, d\pi_0(u,v)$, which exists by compactness of the supports of $\mu$ and $\nu$, and continuity of the bilinear cost~\citep{santambrogio2015optimal}. Let $(U, V) \sim \pi_0$. Fix $t = (t_1,\ldots,t_d) \in (0,\infty)^d$ and $m = (m_1,\ldots,m_d) \in \mathbb{N}^d$, and define
			\[
			Z_t \coloneqq (V_j - t_j U_j)_{j=1}^d
			\in \mathcal{R}_t
			\coloneqq \prod_{j=1}^d
			[\underline{z}_j(t_j), \overline{z}_j(t_j)].
			\]
			Here, $\underline{z}_j(t_j) = \min_{v \in \mathcal{V}} v_j - t_j \max_{u \in \mathcal{U}} u_j$ and $\overline{z}_j(t_j) = \max_{v \in \mathcal{V}} v_j - t_j \min_{u \in \mathcal{U}} u_j$. Recall that
			\[
			L_j(t_j)
			= \overline{z}_j(t_j) - \underline{z}_j(t_j)
			= b_j + t_j a_j.
			\]
			For each $j$, we partition $[\underline{z}_j(t_j), \overline{z}_j(t_j)]$ into at most $m_j$ disjoint Borel intervals, each of diameter at most $L_j(t_j)/m_j$. If $L_j(t_j) > 0$, we use $m_j$ equal-length intervals; if $L_j(t_j) = 0$, we use the singleton interval itself. This yields a rectangular partition of $\mathcal{R}_t$ into at most $M \coloneqq \prod_{j=1}^d m_j$ cells. Let $B_t$ be a categorical variable denoting which cell $Z_t$ belongs to, define $p_b \coloneqq \pi_0[B_t = b]$ for all $b$, and let $\mathcal{B}_t \coloneqq \{b : p_b > 0\}$ be the support of $B_t$ under $\pi_0$, such that $|\mathcal{B}_t| \leq M$. Finally, for each $b \in \mathcal{B}_t$, define $\mu_b$ and $\nu_b$ to be the conditional distributions of $U$ and $V$ given $B_t = b$, respectively, under $(U, V) \sim \pi_0$, and define the probability measure $\pi_m \coloneqq \sum_{b \in \mathcal{B}_t} p_b (\mu_b \otimes \nu_b)$, suppressing its dependence on $t$.
			
			\vspace{3mm} \noindent
			Observe that $\pi_m \in \mathcal{J}(\mu, \nu)$, since for any $C \in \mathcal{B}(\mathbb{R}^d)$,
			\begin{align*}
				\pi_m[U \in C]
				&= \sum_{b \in \mathcal{B}_t} p_b
				\int \one(u \in C)
				\, d(\mu_b \otimes \nu_b)(u,v) \\
				&= \sum_{b \in \mathcal{B}_t} p_b \mu_b(C)
				= \sum_{b \in \mathcal{B}_t} \pi_0[U \in C, B_t = b]
				= \pi_0[U \in C]
				= \mu(C),
			\end{align*}
			and symmetrically $\pi_m[V \in D] = \nu(D)$ for any $D \in \mathcal{B}(\mathbb{R}^d)$. We next show $\mathrm{KL}(\pi_m \parallel \mu \otimes \nu) \leq \log M$. To see this, we augment $\pi_m$ with a compatible categorical variable $\widetilde{B}_t$: let $\Pi_m$ be the law on $\mathcal{B}_t \times \mathcal{U} \times \mathcal{V}$ such that $\Pi_m[\widetilde{B}_t = b, U \in C, V \in D] = p_b \mu_b(C) \nu_b(D)$ (by construction this induces $\pi_m$ for the distribution of the second and third components). Recall that $\mathrm{KL}(\pi_m \parallel \mu \otimes \nu) = I_{\Pi_m}(U; V)$. Since $U \ind V \mid \widetilde{B}_t$ under $\Pi_m$,
			\[
			I_{\Pi_m}(U; (V, \widetilde{B}_t))
			= I_{\Pi_m}(U; \widetilde{B}_t)
			+ I_{\Pi_m}(U; V \mid \widetilde{B}_t)
			= I_{\Pi_m}(U; \widetilde{B}_t),
			\]
			as $I_{\Pi_m}(U; V \mid \widetilde{B}_t) = 0$. Moreover,
			\[
			I_{\Pi_m}(U; (V, \widetilde{B}_t))
			= I_{\Pi_m}(U; V)
			+ I_{\Pi_m}(U; \widetilde{B}_t \mid V)
			\geq I_{\Pi_m}(U; V),
			\]
			so we have $I_{\Pi_m}(U; V) \leq I_{\Pi_m}(U; \widetilde{B}_t)$. By discreteness of $\widetilde{B}_t$,
			\begin{align*}
				I_{\Pi_m}(U; \widetilde{B}_t)
				&= H_{\Pi_m}(\widetilde{B}_t)
				- H_{\Pi_m}(\widetilde{B}_t \mid U) \\
				&\leq H_{\Pi_m}(\widetilde{B}_t)
				\leq \log(|\mathcal{B}_t|)
				\leq \log M.
			\end{align*}
			Hence, we have shown that $\mathrm{KL}(\pi_m \parallel \mu \otimes \nu) \leq \log M = \sum_{j=1}^d \log m_j$.
			
			\vspace{3mm} \noindent
			Lastly, we establish that
			\[
			\int u^T v \, d\pi_m(u,v)
			\leq K_0 + \sum_{j=1}^d \frac{L_j^2(t_j)}{16t_jm_j^2}.
			\]
			To begin, write $\pi_{0b}$ for the distribution of $(U, V) \mid B_t = b$ under $\pi_0$, and let $(U_b, V_b)$ and $(U_b', V_b')$ be independent random draws from $\pi_{0b}$ for each $b$. It follows that $\pi_0 = \sum_{b \in \mathcal{B}_t} p_b \pi_{0b}$, $K_0 = \sum_{b \in \mathcal{B}_t} p_b \mathbb{E}(U_b^T V_b)$, and $\int u^T v \, d\pi_m(u,v) = \sum_{b \in \mathcal{B}_t} p_b \mathbb{E}(U_b^T V_b')$. Thus, it suffices to bound each discrepancy $D_b \coloneqq \mathbb{E}(U_b^T V_b') - \mathbb{E}(U_b^T V_b)$, and indeed we will show that $D_b \leq \sum_{j=1}^d L_j^2(t_j)/(16t_jm_j^2)$.
			
			By independence and identical distribution, we have $D_b = -\frac{1}{2}\mathbb{E}((U_b - U_b')^T(V_b - V_b'))$. Moreover, for each $j$,
			\begin{align*}
				-(U_{bj} - U_{bj}')(V_{bj} - V_{bj}')
				= \frac{1}{4t_j}\Big[
				&\big\{(V_{bj} - V_{bj}')
				- t_j(U_{bj} - U_{bj}')\big\}^2 \\
				&-\big\{(V_{bj} - V_{bj}')
				+ t_j(U_{bj} - U_{bj}')\big\}^2
				\Big].
			\end{align*}
			Let $Z_{tb} \coloneqq (V_{bj} - t_j U_{bj})_{j=1}^d$ and $Z_{tb}' \coloneqq (V_{bj}' - t_j U_{bj}')_{j=1}^d$. Then, we have
			\begin{align*}
				D_b
				&\leq \sum_{j=1}^d \frac{1}{8t_j}
				\mathbb{E}\big((Z_{tbj} - Z_{tbj}')^2\big) =  \sum_{j=1}^d \frac{1}{4t_j}
				\mathrm{Var}(Z_{tbj}).
			\end{align*}
			But recall that, by definition of the event $B_t = b$, $Z_{tb}$ lies in a single cell whose $j$th coordinate interval has diameter at most $L_j(t_j)/m_j$, so that
			\[
			\mathrm{Var}(Z_{tbj})
			\leq \frac{1}{4}
			\left\{\frac{L_j(t_j)}{m_j}\right\}^2.
			\]
			Combining these results, $D_b \leq \sum_{j=1}^d L_j^2(t_j)/(16t_jm_j^2)$. Since $\pi_m$ is feasible for the entropic problem, we have
			\begin{align*}
				K_{\epsilon} - K_0
				&\leq \int u^T v \, d\pi_m(u,v) - K_0
				+ \epsilon\,\mathrm{KL}(\pi_m \parallel \mu \otimes \nu) \\
				&\leq \sum_{b \in \mathcal{B}_t} p_b D_b
				+ \epsilon \log M \\
				&\leq \sum_{j=1}^d \frac{L_j^2(t_j)}{16t_jm_j^2}
				+ \epsilon \sum_{j=1}^d \log m_j.
			\end{align*}
			Finally, for each $j$,
			\[
			\inf_{t_j>0}\frac{L_j^2(t_j)}{16t_j}
			= \inf_{t_j>0}\frac{(b_j+t_ja_j)^2}{16t_j}
			= \frac{a_jb_j}{4}.
			\]
			When $a_j,b_j>0$, the infimum is attained at $t_j=b_j/a_j$. If $a_j=0<b_j$, it follows by taking $t_j\to\infty$; if $b_j=0<a_j$, it follows by taking $t_j\to0$; and if $a_j=b_j=0$, the expression is identically zero. Since the optimization separates across coordinates, we obtain
			\begin{align*}
				&\inf_{\substack{t_1,\ldots,t_d>0\\
						m_1,\ldots,m_d\in\mathbb{N}}}
				\left\{
				\sum_{j=1}^d \frac{L_j^2(t_j)}{16t_jm_j^2}
				+ \epsilon \sum_{j=1}^d \log m_j
				\right\} \\
				&\qquad =
				\inf_{m_1,\ldots,m_d\in\mathbb{N}}
				\left(
				\sum_{j=1}^d \frac{a_jb_j}{4m_j^2}
				+ \epsilon \sum_{j=1}^d \log m_j
				\right) \\
				&\qquad =
				\sum_{j=1}^d \inf_{m_j\in\mathbb{N}}
				\left(
				\frac{a_jb_j}{4m_j^2} + \epsilon \log m_j
				\right).
			\end{align*}
		\end{proof}
		\begin{corollary}\label{cor:deterministic_gap_discreteM}
			Under the same conditions as
			Proposition~\ref{prop:deterministic_gap_discreteM},
			for all $\epsilon > 0$:
			\begin{align*}
				K_\epsilon - K_0
				\leq \sum_{j=1}^d
				\min\left\{
				\frac{a_jb_j}{4},
				\;
				\epsilon\log\left(
				1+\sqrt{\frac{a_jb_j}{2\epsilon}}
				\right)
				+ \frac{\epsilon}{2}
				\right\}.
			\end{align*}
			In particular, when $\mathcal{U} = [-1, 1]^d$ and $\mathcal{V} = [0, 1]^d$, we have
			\begin{align*}
				K_\epsilon - K_0
				\leq d
				\min\left\{
				\frac{1}{2},
				\;
				\epsilon\log\left(
				1+\sqrt{\frac{1}{\epsilon}}
				\right)
				+ \frac{\epsilon}{2}
				\right\}.
			\end{align*}
		\end{corollary}
		
		\begin{proof}
			Notice that the function
			$\epsilon\log x + a_jb_j/(4x^2)$, over $x \geq 1$,
			is minimized at
			$x_{\epsilon,j}^*
			= \max\{1,\sqrt{a_jb_j/(2\epsilon)}\}$.
			Therefore, for any $\epsilon > 0$, letting $m^*_j = \lceil x_{\epsilon,j}^* \rceil$, we have
			\[
			m^*_j \leq 1+\sqrt{\frac{a_jb_j}{2\epsilon}},
			\qquad
			\frac{a_jb_j}{4(m^*_j)^2} \leq \frac{\epsilon}{2}.
			\]
			Using either $m_j=1$ or $m_j=m^*_j$ yields
			\begin{align*}
				\inf_{m_j\in\mathbb{N}}
				\left(
				\epsilon\log m_j + \frac{a_jb_j}{4m_j^2}
				\right)
				&\leq
				\min\left\{
				\frac{a_jb_j}{4},
				\;
				\epsilon\log m^*_j + \frac{a_jb_j}{4(m^*_j)^2}
				\right\} \\
				&\leq
				\min\left\{
				\frac{a_jb_j}{4},
				\;
				\epsilon\log\left(
				1+\sqrt{\frac{a_jb_j}{2\epsilon}}
				\right)
				+ \frac{\epsilon}{2}
				\right\}.
			\end{align*}
		\end{proof}
		
		\section{Results for point identified parameters}\label{app:point_ID_EIF}
		We prove Proposition \ref{prop:point_identification} and provide the unique influence function of the identified functionals in a nonparametric model. 
		\subsection{Proof of Proposition \ref{prop:point_identification}}
		Under the NPSEM-IE, we have that $\epsilon_Y \ind (A, Z, M) \mid W$ so that by consistency, and since $a_1 \in \mathrm{supp}(A \mid W)$, 
		\begin{align*}
			\E(f_Y(W, a_1, z, m, \epsilon_Y) \mid W) &= 
			\E(f_Y(W, a_1, z, m, \epsilon_Y) \mid W, A = a_1, Z = z, M = m) \\
			&= \mu_{a_1}(W, z, m),
		\end{align*}
		with probability 1, for $\mathbb{P}_{Z,M\mid W,A=a_1}$-almost every $(z,m)$, almost surely in $W$. In a similar light, we have
		\begin{align*}
			\E(f_Y(W, a_1, z, M, \epsilon_Y) \mid W, A = a_4, Z = z)
			= \E_{\epsilon_Y, \epsilon_M}(f_Y(W, a_1, z, M(a_4, z), \epsilon_Y) \mid W)
		\end{align*}
		since $M(a_4, z) = f_M(W, a_4, z,  \epsilon_M)$ and $(\epsilon_M, \epsilon_Y) \ind (A, Z) \mid W$. Next, we have
		\begin{align*}
			& \E(f_Y(W, a_1, Z, M(a_4, Z), \epsilon_Y) \mid W, A = a_2) \\
			& = \E_{\epsilon_Y, \epsilon_M, \epsilon_Z}(f_Y(W, a_1, Z(a_2), M(a_4, Z(a_2)), \epsilon_Y) \mid W)
		\end{align*}
		since $Z(a_2) = f_Z(W, a_2, \epsilon_Z)$ and $(\epsilon_Z, \epsilon_M, \epsilon_Y) \ind A \mid W$. Thus, we have arrived that 
		\begin{align*}
			& \E(\E(\mu_{a_1}(W, Z, M) \mid W, A = a_4, Z) \mid W, A = a_2) \\
			& = \int \mathbb{E}(Y \mid W, A = a_1, Z = z, M = m)\, d\mathbb{P}_{M \mid W, A = a_4, Z = z}(m)\, d\mathbb{P}_{Z\mid W, A = a_2}(z) \\
			& = \int \mathbb{E}\{f_Y(W, a_1, z, m, \epsilon_Y) \mid W\} d\mathbb{P}_{M \mid W, A = a_4, Z = z}(m)\, d\mathbb{P}_{Z\mid W, A = a_2}(z) \\
			& = \int \mathbb{E}\{f_Y(W, a_1, z, M(a_4, z), \epsilon_Y) \mid W\} d\mathbb{P}_{Z\mid W, A = a_2}(z) \\
			& = \E(f_Y(W, a_1, Z(a_2), M(a_4, Z(a_2)), \epsilon_Y) \mid W ) \\
			& \equiv \E(Y(a_1, Z(a_2), M(a_4, Z(a_2))) \mid W )
		\end{align*}
		as desired.
		
		\subsection{Efficient influence function and estimation}
		For the following results, let $\overline a=(a_1,a_2,a_2,a_3)$ so that the point-identified target is $\psi_{\overline a}=\E\{Y(a_1,Z(a_2),M(a_3,Z(a_2)))\}$. Using the nested regression $g$ from Section~\ref{sec:separable}, let
		\begin{align*}
			g_{a_3,a_1}(W,Z)&=\E(\mu_{a_1}(W,Z,M)\mid A=a_3,W,Z), \quad  \rho_{\overline a}(W)&=\E(g_{a_3,a_1}(W,Z)\mid A=a_2,W).
		\end{align*}
		The following proposition derives the influence function for the estimand as identified in Proposition \ref{prop:point_identification}.
		\begin{proposition}\label{app:prop_EIF_point_ID}
			Suppose that the treatment $A$ is discrete and the conditions of Proposition~\ref{prop:point_identification} hold for $\overline a=(a_1,a_2,a_2,a_3)$. In a nonparametric model, the uncentered efficient influence function of $\psi_{\overline a}=\E(\rho_{\overline a}(W))$ is
			\begin{align}
				\varphi_{\overline a}(O)
				&=\frac{\one(A=a_1)}{\lambda^\dagger_{a_2}(W)}
				\frac{\lambda_{a_2}(W,Z)}{\lambda_{a_3}(W,Z)}
				\frac{\lambda_{a_3}(W,Z,M)}{\lambda_{a_1}(W,Z,M)}
				\{Y-\mu_{a_1}(W,Z,M)\}\notag\\
				&\quad+\frac{\one(A=a_3)}{\lambda^\dagger_{a_2}(W)}
				\frac{\lambda_{a_2}(W,Z)}{\lambda_{a_3}(W,Z)}
				\{\mu_{a_1}(W,Z,M)-g_{a_3,a_1}(W,Z)\}\notag\\
				&\quad+\frac{\one(A=a_2)}{\lambda^\dagger_{a_2}(W)}
				\{g_{a_3,a_1}(W,Z)-\rho_{\overline a}(W)\}
				+\rho_{\overline a}(W).
				\label{eq:if-point-identified}
			\end{align}
		\end{proposition}
		The proof of Proposition~\ref{app:prop_EIF_point_ID} follows by standard arguments; see, e.g., \citet{kennedy2024semiparametric}.
		
		Let $\widehat\varphi_{\overline a}$ denote \eqref{eq:if-point-identified} with the nuisance functions replaced by estimates fitted on $D^n$, and set $\widehat\psi_{\overline a}=\Pn\widehat\varphi_{\overline a}$. Define
		\begin{align*}
			R_n
			&=\|\widehat\mu_{a_1}-\mu_{a_1}\|_{2,WZM}
			\left\|\frac{\widehat\lambda_{a_3}}{\widehat\lambda_{a_1}}-
			\frac{\lambda_{a_3}}{\lambda_{a_1}}\right\|_{2,WZM} \\
			&\quad+\|\widehat g_{a_3,a_1}-g_{a_3,a_1}\|_{2,WZ}
			\left\|\frac{\widehat\lambda_{a_2}}{\widehat\lambda_{a_3}}-
			\frac{\lambda_{a_2}}{\lambda_{a_3}}\right\|_{2,WZ}
			+\|\widehat\rho_{\overline a}-\rho_{\overline a}\|_{2,W}
			\|\widehat\lambda^\dagger_{a_2}-\lambda^\dagger_{a_2}\|_{2,W}.
		\end{align*}
		\begin{theorem}\label{thm:estimator_point_identified}
			Under the conditions of Proposition~\ref{app:prop_EIF_point_ID}, suppose the following conditions hold:
			\begin{enumerate}
				\item The nuisance-error bound satisfies $R_n=o_\Pb(n^{-1/2})$.
				\item $\|\widehat\varphi_{\overline a}-\varphi_{\overline a}\|_{2,P}=o_\Pb(1)$ and
				$0<\operatorname{Var}\{\varphi_{\overline a}(O)\}<\infty$.
			\end{enumerate}
			Then, it holds that
			\begin{align*}
				\widehat\psi_{\overline a}-\psi_{\overline a}
				=(\Pn-\Pb)\varphi_{\overline a}+o_\Pb(n^{-1/2}) \quad \text{ and } \quad
				\sqrt n(\widehat\psi_{\overline a}-\psi_{\overline a})
				\indist N\left(0,\operatorname{Var}\{\varphi_{\overline a}(O)\}\right).
			\end{align*}
		\end{theorem}
		\begin{proof}
			As in the proofs of Theorems~\ref{thm:estimator_bounds_bivariateM} and~\ref{thm:estimator_bounds_discreteM}, sample splitting gives the decomposition
			\begin{align*}
				\widehat\psi_{\overline a}-\psi_{\overline a}
				&=(\Pn-\Pb)\varphi_{\overline a}
				+(\Pn-\Pb)(\widehat\varphi_{\overline a}-\varphi_{\overline a})
				+\Pb(\widehat\varphi_{\overline a}-\varphi_{\overline a}).
			\end{align*}
			Conditional on $D^n$, the second term has mean zero and variance at most
			$n^{-1}\|\widehat\varphi_{\overline a}-\varphi_{\overline a}\|_{2,P}^2$ (by, e.g., Lemma 2 in \cite{kennedy2020sharp}), so it is $o_\Pb(n^{-1/2})$ by condition 2. Using condition 1 and Cauchy-Schwarz, a direct calculation yields $|\Pb(\widehat\varphi_{\overline{a}} - \varphi_{\overline{a}})| \lesssim R_n = o_\Pb(n^{-1/2})$.
		\end{proof}
		
		\section{Proofs for partially identified parameters}
		\subsection{Partial identification}
		\subsubsection{Proof of Proposition~\ref{prop:population_bounds}}\label{app:proof-population-bounds}
		\begin{proof}
			It is sufficient to note that
			\begin{align*}
				c_{w, a_1, a_4}(z, z') = \E_{\epsilon_Y, \epsilon_M} \left\{f_Y(w, a_1, z, M(a_4, z'), \epsilon_Y) \mid W = w\right\}
			\end{align*}
			and that $\mathbb{P}_{Z \mid A = a, W} = \mathbb{P}_{Z(a) \mid W}$. Therefore, letting $\Gamma^\star(dz, dz'\mid W = w)$ denote the true joint distribution over $(Z(a_2), Z(a_3))$, we have that $\Gamma^\star(\,\cdot\,, \cdot \mid W = w) \in \mathcal{J}_{w, a_2, a_3}$ and
			\begin{align*}
				\int c_{w,a_1, a_4}(z, z') d\Gamma^\star(z, z' \mid W = w) & = \E(f_Y(w, a_1, Z(a_2), M(a_4, Z(a_3)), \epsilon_Y) \mid W = w) \\
				& = \E(Y(a_1, Z(a_2), M(a_4, Z(a_3))) \mid W = w).
			\end{align*}
		\end{proof}
		
		\subsubsection{Proof of Proposition~\ref{prop:population_bounds_binaryM}}\label{app:proof-binary-bounds}
		\begin{proof}
			Fix $w$ for which the conditions of Proposition~\ref{prop:population_bounds} hold. For binary $M$, the cost is $\mu_{a_1}(w,Z,0)+UV$, where $U=U_{w,a_1}(Z)$ and $V=V_{w,a_4}(Z')$. The expectation of its first term is $\mu^\dagger_{a_1a_2}(w)$, which is fixed by the marginal law of $Z$ given $A=a_2,W=w$. The transport extrema in Proposition~\ref{prop:population_bounds} satisfy
			\begin{align*}
				\theta^-(w)&=\mu^\dagger_{a_1a_2}(w)
				+\inf_{\Gamma\in\mathcal J(F_{U\mid W=w},F_{V\mid W=w})}\int uv\,d\Gamma(u,v), \\
				\theta^+(w)&=\mu^\dagger_{a_1a_2}(w)
				+\sup_{\Gamma\in\mathcal J(F_{U\mid W=w},F_{V\mid W=w})}\int uv\,d\Gamma(u,v).
			\end{align*}
			For any such coupling, the joint upper-tail probabilities obey
			\begin{align*}
				\max\{0,1-F_{U\mid W=w}(u)-F_{V\mid W=w}(v)\}
				&\leq \Gamma\{U>u,V>v\} \\
				&\leq\min\{1-F_{U\mid W=w}(u),1-F_{V\mid W=w}(v)\}.
			\end{align*}
			Let $T$ be uniform on $(0,1)$. The coupling
			$\{F^{-1}_{U\mid W=w}(T),F^{-1}_{V\mid W=w}(T)\}$ attains the upper inequality simultaneously for all $u,v$, whereas
			$\{F^{-1}_{U\mid W=w}(T),F^{-1}_{V\mid W=w}(1-T)\}$ attains the lower inequality. These are the comonotone and countermonotone Fr\'echet--Hoeffding couplings described in \citet[Section~2, equation~(1), and Lemma~2.2]{fan2010sharp}. In this light, we recover the rearrangement bounds of \citet{ruschendorf1983solution}:
			\begin{align*}
				\inf_{\Gamma\in\mathcal J(F_{U\mid W=w},F_{V\mid W=w})}\int uv\,d\Gamma(u,v)
				&=\int_0^1 F^{-1}_{U\mid W=w}(t)F^{-1}_{V\mid W=w}(1-t)\,dt, \\
				\sup_{\Gamma\in\mathcal J(F_{U\mid W=w},F_{V\mid W=w})}\int uv\,d\Gamma(u,v)
				&=\int_0^1 F^{-1}_{U\mid W=w}(t)F^{-1}_{V\mid W=w}(t)\,dt.
			\end{align*}
			Adding the baseline term yields the claimed conditional bounds. The two quantile couplings attain these extrema, so sharpness follows from Proposition~\ref{prop:population_bounds}. Finally, integrating over $W$ gives the marginal bounds.
		\end{proof}
		
		\subsubsection{Proof of Proposition~\ref{prop:population_bounds_discreteM}}\label{app:proof-discrete-bounds}
		\begin{proof}
			The cost decomposition preceding Proposition~\ref{prop:population_bounds_binaryM} expresses the sharp bounds as the sum of $\mu^\dagger_{a_1a_2}(W)$ and the unregularized transport extrema. Proposition~\ref{prop:deterministic_gap_discreteM} and Corollary~\ref{cor:deterministic_gap_discreteM}  bound the deterministic error of entropic regularization. Applying these results conditionally on $W$, with dimension $K-1$ and coordinate widths $d_{U,j},d_{V,j}$, and replacing $U$ by $-U$ for the upper bound, gives
			\begin{align*}
				0\leq\theta^-_\epsilon(W)-\theta^-(W)\leq\Delta_\epsilon,
				\qquad 0\leq\theta^+(W)-\theta^+_\epsilon(W)\leq\Delta_\epsilon.
			\end{align*}
			Combining these inequalities with Proposition~\ref{prop:population_bounds} and integrating over $W$ proves the result.
		\end{proof}
		
		\subsection{Convergence in distribution}
		\subsubsection{Proof of Theorem \ref{thm:estimator_bounds_discreteZ}}
		The result follows from the proofs of Theorem~1 and Corollary~1 in \citet{ben2025partial}, after substituting the following conditional nuisance bias identities. For $k=0,\ldots,J-2$,
		\begin{align*}
			&\E\left\{\widehat b_{k+1}(W)+\widehat\varphi^{(b)}_{k+1}(O)-b_{k+1}(W)\mid W,D^n\right\}\\
			&\qquad=\left\{1-\frac{\lambda^\dagger_{a_2}(W)}{\widehat\lambda^\dagger_{a_2}(W)}\right\}
			\{\widehat b_{k+1}(W)-b_{k+1}(W)\}.
		\end{align*}
		The identity for coordinate $J+k$ replaces $a_2$ by $a_3$, and the last coordinate has zero bias. Finally, for each $i,j$,
		\begin{align*}
			&\E\left\{\widehat c_{W,a_1,a_4}(i,j)+\widehat\varphi^{(c)}_{ij}(O)-c_{W,a_1,a_4}(i,j)\mid W,D^n\right\}\\
			&\quad=\left\{1-\frac{\Pb(A=a_4,Z=j\mid W)}{\widehat\Pb(A=a_4,Z=j\mid W)}\right\}
			\{\widehat c_{W,a_1,a_4}(i,j)-c_{W,a_1,a_4}(i,j)\}\\
			&\qquad-\frac{1}{\widehat\Pb(A=a_4,Z=j\mid W)}
			\E\Bigg[\one(A=a_1,Z=i)
			\{\widehat\mu_{a_1}(W,i,M)-\mu_{a_1}(W,i,M)\}\\
			&\qquad\qquad{}\times\left\{
			\frac{\widehat\Pb(A=a_4,Z=j\mid M,W)}{\widehat\Pb(A=a_1,Z=i\mid M,W)}
			-\frac{\Pb(A=a_4,Z=j\mid M,W)}{\Pb(A=a_1,Z=i\mid M,W)}
			\right\}\,\Bigm|\,W,D^n\Bigg].
		\end{align*}
		\subsubsection{Proof of Theorem \ref{thm:estimator_bounds_bivariateM}}
		We prove the result for the lower bound, as analogous calculations yield the result for the upper bound.  We prove the statement under sample splitting, but the same arguments apply to the cross-fitted estimator. By the standard decomposition,
		\begin{align*}
			\widehat\theta^- - \theta^-
			&=
			(\Pn-\Pb)(\widehat\varphi^-_{\overline a}-\varphi^-_{\overline a})
			+
			(\Pn-\Pb)\varphi^-_{\overline a}
			+
			\Pb(\widehat\varphi^-_{\overline a}-\varphi^-_{\overline a}).
		\end{align*}
		By sample splitting and, for instance, Lemma 2 in \cite{kennedy2020sharp}, asymptotic normality follows if
		\begin{align*}
			\|\widehat\varphi^-_{\overline a}-\varphi^-_{\overline a}\|_{2,P}
			=o_\Pb(1) \quad \text{ and } \quad \Pb(\widehat\varphi^-_{\overline a}-\varphi^-_{\overline a})
			=
			o_\Pb(n^{-1/2}). 
		\end{align*}
		The first statement (a consistency requirement) holds by assumption, so we are left with deriving sufficient conditions so that the second statement (rate requirements) also holds.
		
		Recalling 
		\begin{align*}
			\mu_{a_1, a_2}^\dagger(W) = \E\left\{\E(Y \mid A = a_1, W, Z, 0) \mid A = a_2, W\right\} = \E\{\mu_{a_1}(W, Z, 0) \mid A = a_2, W\},
		\end{align*}
		we have
		\begin{align*}
			\Pb(\widehat\varphi^-_{\overline a})-\theta^-
			&=
			\Pb(\widehat\varphi^-_{\overline a,1})
			-
			\E(\mu^\dagger_{a_1a_2}(W))
			\\
			&\quad
			+
			\E\left(
			\int_0^1
			\{\widehat Q_U(W,t)-Q_U(W,t)\}
			Q_V(W,1-t)\,dt
			\right)
			+
			\Pb(\widehat\varphi^-_{\overline a,2})
			\\
			&\quad
			+
			\E\left(
			\int_0^1
			\{\widehat Q_V(W,1-t)-Q_V(W,1-t)\}
			Q_U(W,t)\,dt
			\right)
			+
			\Pb(\widehat\varphi^-_{\overline a,3})
			\\
			&\quad
			+
			\E\left(
			\int_0^1
			\{\widehat Q_U(W,t)-Q_U(W,t)\}
			\{\widehat Q_V(W,1-t)-Q_V(W,1-t)\}
			\,dt
			\right),
		\end{align*}
		where
		\begin{align*}
			\varphi^-_{\overline a,1}(O)
			&=
			\mu^\dagger_{a_1a_2}(W)
			\\
			&\quad
			+
			\frac{\one(A=a_1)}{\lambda_{a_2}^\dagger(W)}
			\frac{\lambda_{a_2}(W,Z)}{\lambda_{a_1}(W,Z)}
			\frac{\one(M=0)}{\eta_{0\mid a_1}(W,Z)}
			\{Y-\mu_{a_1}(W, Z, 0)\}
			\\
			&\quad
			+
			\frac{\one(A=a_2)}{\lambda_{a_2}^\dagger(W)}
			\{\mu_{a_1}(W, Z, 0)-\mu^\dagger_{a_1a_2}(W)\},
			\\
			\varphi^-_{\overline a,2}(O)
			&=
			\frac{\one(A=a_1)}{\lambda_{a_2}^\dagger(W)}
			\frac{\lambda_{a_2}(W,Z)}{\lambda_{a_1}(W,Z)}
			T_U^-(W,U)
			\\
			&\qquad\quad
			\times
			\left\{
			\frac{M}{\eta_{1\mid a_1}(W,Z)}
			-
			\frac{1-M}{\eta_{0\mid a_1}(W,Z)}
			\right\}
			\{Y-\mu_{a_1}(W,Z,M)\}
			\\
			&\quad
			-
			\frac{\one(A=a_2)}{\lambda_{a_2}^\dagger(W)}
			\int_{\mathcal U}
			T_U^-(W,u)
			\{\one(U\leq u)-F_{U\mid W}(u)\}\,du,
			\\
			\varphi^-_{\overline a,3}(O)
			&=
			\frac{\one(A=a_4)}{\lambda_{a_3}^\dagger(W)}
			\frac{\lambda_{a_3}(W,Z)}{\lambda_{a_4}(W,Z)}
			T_V^-(W,V)
			\{\one(M=1)-\eta_{1\mid a_4}(W,Z)\}
			\\
			&\quad
			-
			\frac{\one(A=a_3)}{\lambda_{a_3}^\dagger(W)}
			\int_{\mathcal V}
			T_V^-(W,v)
			\{\one(V\leq v)-F_{V\mid W}(v)\}\,dv.
		\end{align*}
		The last term in the decomposition is already second-order. We show that
		the remaining terms are as well.
		
		By direct calculation,
		\begin{align*}
			&\Pb(\widehat\varphi^-_{\overline a,1})
			-
			\E(\mu^\dagger_{a_1a_2}(W))
			\\
			&=
			\E(\widehat\mu^\dagger_{a_1a_2}(W)-\mu^\dagger_{a_1a_2}(W))
			\\
			&\quad
			+
			\E\left(
			\frac{\lambda_{a_2}^\dagger(W)}
			{\widehat\lambda_{a_2}^\dagger(W)}
			\left[
			\E(\widehat\mu_{a_1}(W, Z, 0)\mid A=a_2,W)
			-
			\widehat\mu^\dagger_{a_1a_2}(W)
			\right]
			\right)
			\\
			&\quad
			+
			\E\left(
			\frac{\lambda_{a_1}(W,Z)}
			{\widehat\lambda_{a_1}(W,Z)}
			\frac{\widehat\lambda_{a_2}(W,Z)}
			{\widehat\lambda_{a_2}^\dagger(W)}
			\frac{\eta_{0\mid a_1}(W,Z)}
			{\widehat\eta_{0\mid a_1}(W,Z)}
			\{\mu_{a_1}(W, Z, 0)-\widehat\mu_{a_1}(W, Z, 0)\}
			\right).
		\end{align*}
		Therefore, by Cauchy--Schwarz,
		\begin{align*}
			\Pb(\widehat\varphi^-_{\overline a,1})
			-
			\E(\mu^\dagger_{a_1a_2}(W))
			=
			O_\Pb\left[
			r_{\mu,1}
			(r_{\lambda,12}+r_{\eta,1})
			+
			r^\dagger_{\mu}r_{\lambda,2}^\dagger
			\right].
		\end{align*}
		Next we consider the terms involving $U$; the corresponding terms involving
		$V$ can be analyzed analogously. Letting $T_U^-(W,u)
		=
		Q_V(W,1-F_{U\mid W}(u))$, we have
		\begin{align*}
			&-
			\int_0^1
			Q_V(W,1-t)
			\{\widehat Q_U(W,t)-Q_U(W,t)\}\,dt \\
            & =
			\int_0^1
			\left\{
			\int_{\widehat Q_U(W,t)}^{Q_U(W,t)}
			T_U^-(W,u)\,du
			\right\}dt
			-
			\int_0^1
			\int_{\widehat Q_U(W,t)}^{Q_U(W,t)}
			\left\{
			T_U^-(W,u)
			-
			T_U^-(W,Q_U(W,t))
			\right\}
			du\,dt.
		\end{align*}
		The second term on the right-hand side is
		$O_\Pb(r_{Q,U}^2)$ by the Lipschitz condition on
		$u\mapsto T_U^-(W,u)$. For the first term, we have
		\begin{align*}
			&\int_0^1
			\int_{\widehat Q_U(W,t)}^{Q_U(W,t)}
			T_U^-(W,u)\,dudt
			\\
			&=
			\E\left(
			\widehat T_U^-(W,\widehat U)
			(U-\widehat U)
			\mid A=a_2,W
			\right)
			\\
			&\quad
			-
			\int_{\mathcal U}
			\widehat T_U^-(W,u)
			\{\overline F_U(W,u)-\widehat F_{U\mid W}(u)\}\,du
			\\
			&\quad
			+
			\E\left(
			\{
			T_U^-(W,\widehat U)
			-
			\widehat T_U^-(W,\widehat U)
			\}
			(U-\widehat U)
			\mid A=a_2,W
			\right)
			\\
			&\quad
			-
			\int_{\mathcal U}
			\{
			T_U^-(W,u)-\widehat T_U^-(W,u)
			\}
			\{\overline F_U(W,u)-\widehat F_{U\mid W}(u)\}\,du
			\\
			&\quad
			-
			\E\left(
			\left.
			\int_{\widehat U}^{U}
			\{
			T_U^-(W,\widehat U)-T_U^-(W,u)
			\}
			du
			\right|
			A=a_2,W
			\right).
		\end{align*}
		The final term is $O_\Pb(r_{\mu,1}^2)$ by the Lipschitz condition and
		the fact that $\|\widehat U-U\|_{2,\widetilde P_{a_2}}
		\lesssim r_{\mu,1}.$
		Moreover, by Cauchy--Schwarz we also have
		\begin{align*}
			&\E\left(\left|
			\E\left[
			\{
			T_U^-(W,\widehat U)
			-
			\widehat T_U^-(W,\widehat U)
			\}
			(U-\widehat U)
			\mid A = a_2, W\right]
			\right|\right)
			\lesssim
			r_{T,U,-}^{\rm eval} \cdot r_{\mu,1},
			\\
			&\left|
			\E\left(
			\int_{\mathcal U}
			\{
			T_U^-(W,u)-\widehat T_U^-(W,u)
			\}
			\{\overline F_U(W,u)-\widehat F_{U\mid W}(u)\}\,du
			\right)
			\right|
			\lesssim
			r_{T,U,-}^{\rm int} \cdot r_{F,U}.
		\end{align*}
		Next, we have
		\begin{align*}
			\Pb(\widehat\varphi^-_{\overline a,2})
			&=
			\E\left(
			\frac{\lambda_{a_1}(W,Z)}
			{\widehat\lambda_{a_1}(W,Z)}
			\frac{\widehat\lambda_{a_2}(W,Z)}
			{\widehat\lambda_{a_2}^\dagger(W)}
			\frac{\eta_{1\mid a_1}(W,Z)}
			{\widehat\eta_{1\mid a_1}(W,Z)}
			\widehat T_U^-(W,\widehat U)
			\{\mu_{a_1}(W,Z,1)-\widehat\mu_{a_1}(W,Z,1)\}
			\right)
			\\
			&\quad
			-
			\E\left(
			\frac{\lambda_{a_1}(W,Z)}
			{\widehat\lambda_{a_1}(W,Z)}
			\frac{\widehat\lambda_{a_2}(W,Z)}
			{\widehat\lambda_{a_2}^\dagger(W)}
			\frac{\eta_{0\mid a_1}(W,Z)}
			{\widehat\eta_{0\mid a_1}(W,Z)}
			\widehat T_U^-(W,\widehat U)
			\{\mu_{a_1}(W,Z,0)-\widehat\mu_{a_1}(W,Z,0)\}
			\right)
			\\
			&\quad
			-
			\E\left(
			\frac{\lambda_{a_2}^\dagger(W)}
			{\widehat\lambda_{a_2}^\dagger(W)}
			\int_{\mathcal U}
			\widehat T_U^-(W,u)
			\{\overline F_U(W,u)-\widehat F_{U\mid W}(u)\}\,du
			\right).
		\end{align*}
		Expanding the inverse-probability weights around one yields
		\begin{align*}
			\Pb(\widehat\varphi^-_{\overline a,2})
			&=
			\E\left(
			\frac{\lambda_{a_2}^\dagger(W)}
			{\widehat\lambda_{a_2}^\dagger(W)}
			\left[\vphantom{\int_{\mathcal{U}}}
			\E(
			\widehat T_U^-(W,\widehat U)
			(U-\widehat U)
			\mid A=a_2,W
			)
			\right.\right.
			\\
			&\hspace{9em}\left.\left.
			-
			\int_{\mathcal U}
			\widehat T_U^-(W,u)
			\{\overline F_U(W,u)-\widehat F_{U\mid W}(u)\}\,du
			\right]
			\right)
			\\
			&\quad
			+
			O_\Pb\left[
			r_{\mu,1}(r_{\eta,1}+r_{\lambda,12})
			\right].
		\end{align*}
		Combining the preceding displays gives
		\begin{align*}
			&\E\left(
			\int_0^1
			\{\widehat Q_U(W,t)-Q_U(W,t)\}
			Q_V(W,1-t)\,dt
			\right)
			+
			\Pb(\widehat\varphi^-_{\overline a,2})
			\\
			&=
			O_\Pb\left[
			r_{Q,U}
			\left(
			r_{Q,U}+r_{\lambda,2}^\dagger
			\right)
			+
			r_{\mu,1}
			\left(
			r_{\eta,1}+r_{\lambda,12}+r_{\mu,1}
			\right)
			\right]
			\\
			&\quad
			+
			O_\Pb\left[
			r_{T,U,-}^{\rm int} \cdot r_{F,U}
			+
			r_{T,U,-}^{\rm eval} \cdot r_{\mu,1}
			\right].
		\end{align*}
		Analogous arguments for the terms involving $V$ yield
		\begin{align*}
			&\E\left(
			\int_0^1
			\{\widehat Q_V(W,1-t)-Q_V(W,1-t)\}
			Q_U(W,t)\,dt
			\right)
			+
			\Pb(\widehat\varphi^-_{\overline a,3})
			\\
			&=
			O_\Pb\left[
			r_{Q,V}
			\left(
			r_{Q,V}+r_{\lambda,3}^\dagger
			\right)
			+
			r_{\eta,4}
			\left(
			r_{\lambda,34}+r_{\eta,4}
			\right)
			\right]
			\\
			&\quad
			+
			O_\Pb\left[
			r_{T,V,-}^{\rm int} \cdot r_{F,V}
			+
			r_{T,V,-}^{\rm eval} \cdot r_{\eta,4}
			\right],
		\end{align*}
		where we used $ \|\widehat V-V\|_{2,\widetilde P_{a_3}}
		\lesssim r_{\eta,4}.$ Finally, by Cauchy--Schwarz,
		\begin{align*}
			&\left|
			\E\left(
			\int_0^1
			\{\widehat Q_U(W,t)-Q_U(W,t)\}
			\{\widehat Q_V(W,1-t)-Q_V(W,1-t)\}
			\,dt
			\right)
			\right| \lesssim r_{Q,U}^2+r_{Q,V}^2.
		\end{align*}
		Combining all the preceding bounds,
		\begin{align*}
			\Pb(\widehat\varphi^-_{\overline a}-\varphi^-_{\overline a})
			&=
			O_\Pb\left[
			r_{\mu,1}
			\left(
			r_{\eta,1}+r_{\lambda,12}+r_{\mu,1}
			\right)
			+
			r_{\mu^\dagger}r_{\lambda,2}^\dagger
			\right]
			\\
			&\quad
			+
			O_\Pb\left[
			r_{\eta,4}
			\left(
			r_{\lambda,34}+r_{\eta,4}
			\right)
			\right]
			\\
			&\quad
			+
			O_\Pb\left[
			r_{Q,U}
			\left(
			r_{Q,U}+r_{\lambda,2}^\dagger
			\right)
			+
			r_{Q,V}
			\left(
			r_{Q,V}+r_{\lambda,3}^\dagger
			\right)
			\right]
			\\
			&\quad
			+
			O_\Pb\left[
			r_{T,U,-}^{\rm int}\cdot r_{F,U}
			+
			r_{T,U,-}^{\rm eval}\cdot r_{\mu,1}
			+
			r_{T,V,-}^{\rm int} \cdot r_{F,V}
			+
			r_{T,V,-}^{\rm eval} \cdot r_{\eta,4}
			\right].
		\end{align*}
		The same argument applies to the upper bound after replacing
		$T_U^-,T_V^-$ by $T_U^+,T_V^+$.
		
		\subsubsection{Proof of Theorem \ref{thm:estimator_bounds_discreteM}}\label{proof:thm:estimator_bounds_discreteM}
		
		Similarly to the proof of Theorem \ref{thm:estimator_bounds_bivariateM}, by the standard decomposition, asymptotic normality follows under the conditions that
		\begin{align*}
			\Pb(\widehat\varphi^-_{\overline a,\epsilon}-\varphi^-_{\overline a,\epsilon})=o_\Pb(n^{-1/2})
			\quad \text{and} \quad
			\Pb(\widehat\varphi^+_{\overline a,\epsilon}-\varphi^+_{\overline a,\epsilon})=o_\Pb(n^{-1/2}).
		\end{align*}
		We consider bounding the nuisance bias for the lower bound, while analogous arguments apply to the upper bound. The first three terms of $\varphi^-_{\overline a,\epsilon}$ equal $\varphi^-_{\overline a,1}$ defined in the preceding proof. The same argument, which also applies to discrete $M$, bounds their nuisance bias by
		\[
		\left|\Pb(\widehat\varphi^-_{\overline a,1}-\varphi^-_{\overline a,1})\right|
		\lesssim (r_{\lambda,12}+r_{\eta,1})r_{\mu,1}
		+r_{\lambda,2}^\dagger r_{\mu^\dagger}.
		\]
		For the remaining transport terms, let
		\begin{align*}
			&\kappa^\dagger_{-,\epsilon}(a_2,W)
			=
			\E(\kappa^-_\epsilon(U,W)\mid A=a_2,W),
			\qquad
			\widehat\kappa^\dagger_{-,\epsilon}(a_2,W)
			=
			\widehat\E(\widehat\kappa^-_\epsilon(\widehat U,W)\mid A=a_2,W),\\
			&\overline\kappa^\dagger_{-,\epsilon}(a_2,W)
			=
			\E(\widehat\kappa^-_\epsilon(\widehat U,W)\mid A=a_2,W),
			\qquad
			\widetilde\kappa^\dagger_{-,\epsilon}(a_2,W)
			=
			\E(\widehat\kappa^-_\epsilon(U,W)\mid A=a_2,W).
		\end{align*}
		Define the corresponding functions for $\phi^-_\epsilon(V,W)$ analogously. By direct calculation,
		\begin{align*}
			&\Pb(\widehat\varphi^-_{\overline a,\epsilon}-\varphi^-_{\overline a,\epsilon})\\
			&=
			\Pb(\widehat\varphi^-_{\overline a,1}-\varphi^-_{\overline a,1})\\
			&\quad+
			\E\left(
			\widetilde\kappa^\dagger_{-,\epsilon}(a_2,W)-\kappa^\dagger_{-,\epsilon}(a_2,W)
			+
			\widetilde\phi^\dagger_{-,\epsilon}(a_3,W)-\phi^\dagger_{-,\epsilon}(a_3,W)
			\right)\\
			&\quad+
			\E\left(
			\overline\kappa^\dagger_{-,\epsilon}(a_2,W)-\widetilde\kappa^\dagger_{-,\epsilon}(a_2,W)
			+
			\overline\phi^\dagger_{-,\epsilon}(a_3,W)-\widetilde\phi^\dagger_{-,\epsilon}(a_3,W)
			\right)\\
			&\quad+
			\E\left(
			\left\{\frac{\lambda_{a_2}^\dagger(W)}{\widehat\lambda_{a_2}^\dagger(W)}-1\right\}
			\left\{
			\overline\kappa^\dagger_{-,\epsilon}(a_2,W)
			-
			\widehat\kappa^\dagger_{-,\epsilon}(a_2,W)
			\right\}
			\right)\\
			&\quad+
			\E\left(
			\left\{\frac{\lambda_{a_3}^\dagger(W)}{\widehat\lambda_{a_3}^\dagger(W)}-1\right\}
			\left\{
			\overline\phi^\dagger_{-,\epsilon}(a_3,W)
			-
			\widehat\phi^\dagger_{-,\epsilon}(a_3,W)
			\right\}
			\right)\\
			&\quad+
			\E\left(
			\frac{\lambda_{a_1}(W,Z)}{\widehat\lambda_{a_1}(W,Z)}
			\frac{\widehat\lambda_{a_2}(W,Z)}{\widehat\lambda_{a_2}^\dagger(W)}
			\sum_{k=1}^{K-1}
			\left\{
			\frac{\eta_{k\mid a_1}(W,Z)}{\widehat\eta_{k\mid a_1}(W,Z)}-1
			\right\}
			\frac{\partial}{\partial U_k}
			\widehat\kappa^-_\epsilon(\widehat U,W)
			(\mu_{a_1}-\widehat\mu_{a_1})(W,Z,k)
			\right)\\
			&\quad-
			\E\left(
			\frac{\lambda_{a_1}(W,Z)}{\widehat\lambda_{a_1}(W,Z)}
			\frac{\widehat\lambda_{a_2}(W,Z)}{\widehat\lambda_{a_2}^\dagger(W)}
			\sum_{k=1}^{K-1}
			\left\{
			\frac{\eta_{0\mid a_1}(W,Z)}{\widehat\eta_{0\mid a_1}(W,Z)}-1
			\right\}
			\frac{\partial}{\partial U_k}
			\widehat\kappa^-_\epsilon(\widehat U,W)
			(\mu_{a_1}-\widehat\mu_{a_1})(W,Z,0)
			\right)\\
			&\quad+
			\E\left(
			\frac{\lambda_{a_1}(W,Z)}{\widehat\lambda_{a_1}(W,Z)}
			\frac{\widehat\lambda_{a_2}(W,Z)}{\widehat\lambda_{a_2}^\dagger(W)}
			\sum_{k=1}^{K-1}
			\frac{\partial}{\partial U_k}
			\widehat\kappa^-_\epsilon(\widehat U,W)
			(U_k-\widehat U_k)
			\right)\\
			&\quad+
			\E\left(
			\frac{\lambda_{a_4}(W,Z)}{\widehat\lambda_{a_4}(W,Z)}
			\frac{\widehat\lambda_{a_3}(W,Z)}{\widehat\lambda_{a_3}^\dagger(W)}
			\sum_{k=1}^{K-1}
			\frac{\partial}{\partial V_k}
			\widehat\phi^-_\epsilon(\widehat V,W)
			(V_k-\widehat V_k)
			\right).
		\end{align*}
		
		Next, notice that
		\begin{align*}
			&\E\left(
			\frac{\lambda_{a_1}(W,Z)}{\widehat\lambda_{a_1}(W,Z)}
			\frac{\widehat\lambda_{a_2}(W,Z)}{\widehat\lambda_{a_2}^\dagger(W)}
			\sum_{k=1}^{K-1}
			\frac{\partial}{\partial U_k}
			\widehat\kappa^-_\epsilon(\widehat U,W)
			(U_k-\widehat U_k)
			\right)\\
			&=
			\E\left(
			\left\{
			\frac{\lambda_{a_1}(W,Z)}{\widehat\lambda_{a_1}(W,Z)}-1
			\right\}
			\frac{\widehat\lambda_{a_2}(W,Z)}{\widehat\lambda_{a_2}^\dagger(W)}
			\sum_{k=1}^{K-1}
			\frac{\partial}{\partial U_k}
			\widehat\kappa^-_\epsilon(\widehat U,W)
			(U_k-\widehat U_k)
			\right)\\
			&\quad+
			\E\left(
			\frac{\widehat\lambda_{a_2}(W,Z)-\lambda_{a_2}(W,Z)}
			{\widehat\lambda_{a_2}^\dagger(W)}
			\sum_{k=1}^{K-1}
			\frac{\partial}{\partial U_k}
			\widehat\kappa^-_\epsilon(\widehat U,W)
			(U_k-\widehat U_k)
			\right)\\
			&\quad+
			\E\left(
			\left\{
			\frac{\lambda_{a_2}^\dagger(W)}
			{\widehat\lambda_{a_2}^\dagger(W)}-1
			\right\}
			\E\left(
			\left.
			\sum_{k=1}^{K-1}
			\frac{\partial}{\partial U_k}
			\widehat\kappa^-_\epsilon(\widehat U,W)
			(U_k-\widehat U_k)
			\right|A=a_2,W
			\right)
			\right)\\
			&\quad+
			\E\left(
			\E\left(
			\left.
			\widehat\kappa^-_\epsilon(\widehat U,W)
			-
			\widehat\kappa^-_\epsilon(U,W)
			+
			\sum_{k=1}^{K-1}
			\frac{\partial}{\partial U_k}
			\widehat\kappa^-_\epsilon(\widehat U,W)
			(U_k-\widehat U_k)
			\right|A=a_2,W
			\right)
			\right)\\
			&\quad-
			\E\left(
			\overline\kappa^\dagger_{-,\epsilon}(a_2,W)
			-
			\widetilde\kappa^\dagger_{-,\epsilon}(a_2,W)
			\right).
		\end{align*}
		A similar decomposition holds for the corresponding terms involving $\widehat\phi^-_\epsilon(\widehat V,W)$. The solution to the population-level EOT problem
		\begin{align}\label{eq:eot_low_uv}
			\inf_{\Gamma\in\mathcal J(F_{U\mid W},F_{V\mid W})}
			\int u^\intercal v\,d\Gamma(u,v)
			+
			\epsilon\mathrm{KL}
			(\Gamma\parallel F_{U\mid W}\otimes F_{V\mid W})
		\end{align}
		can be written as $d\Gamma^\star_W(u,v)=r^-_{\epsilon,W}(u,v)dF_{U\mid W}(u)dF_{V\mid W}(v)$, where
		\[
		r^-_{\epsilon,W}(u,v)
		=
		\exp\left(
		\epsilon^{-1}
		\{\kappa^-_\epsilon(u,W)+\phi^-_\epsilon(v,W)-u^\intercal v\}
		\right).
		\]
		Because $\Gamma^\star_W\in\mathcal J(F_{U\mid W},F_{V\mid W})$, its marginals satisfy
		\begin{align*}
			\int r^-_{\epsilon,W}(u,v)\,dF_{U\mid W}(u)=1 \quad \text{ and } \quad
			\int r^-_{\epsilon,W}(u,v)\,dF_{V\mid W}(v)=1.
		\end{align*}
		Furthermore, recall that $\kappa^-_\epsilon$ and $\phi^-_\epsilon$ are chosen to satisfy
		\begin{align*}
			&\E(\kappa^-_\epsilon(U,W)\mid A=a_2,W)
			=
			\E(\phi^-_\epsilon(V,W)\mid A=a_3,W),\\
			&\kappa^-_\epsilon(u,W)
			=
			-\epsilon
			\log
			\E\left(
			\left.
			\exp\left(
			\frac{\phi^-_\epsilon(V,W)-u^\intercal V}{\epsilon}
			\right)
			\right|A=a_3,W
			\right),\\
			&\phi^-_\epsilon(v,W)
			=
			-\epsilon
			\log
			\E\left(
			\left.
			\exp\left(
			\frac{\kappa^-_\epsilon(U,W)-U^\intercal v}{\epsilon}
			\right)
			\right|A=a_2,W
			\right).
		\end{align*}
		By direct calculation,
		\begin{align*}
			\nabla_u\kappa^-_\epsilon(u,W)
			&=
			\E\left(
			\left.
			r^-_{\epsilon,W}(u,V)V
			\right|A=a_3,W
			\right)
			=
			\int r^-_{\epsilon,W}(u,v)v\,dF_{V\mid W}(v)
			=
			\E_{\Gamma^\star_W}(V\mid U=u),
		\end{align*}
		and similarly $\nabla_v\phi^-_\epsilon(v,W)=\E_{\Gamma^\star_W}(U\mid V=v)$. The Hessians are
		\begin{align*}
			\nabla_u^2\kappa^-_\epsilon(u,W)
			=
			-\epsilon^{-1}\var_{\Gamma^\star_W}(V\mid U=u),
			\qquad
			\nabla_v^2\phi^-_\epsilon(v,W)
			=
			-\epsilon^{-1}\var_{\Gamma^\star_W}(U\mid V=v).
		\end{align*}
		The same conclusions hold for $\widehat\Gamma^\star_W$ when $F_{U\mid W}$ and $F_{V\mid W}$ are replaced by their estimated counterparts. Thus $\|\nabla_u\widehat\kappa^-_\epsilon(u,W)\|_2 \leq R_V$,
		\begin{align*}
			\|\nabla_v\widehat\phi^-_\epsilon(v,W)\|_2
			\leq R_U, \quad
			\|\nabla_u^2\widehat\kappa^-_\epsilon(u,W)\|_{\rm op}
			\leq \frac{R_V^2}{\epsilon}, \quad
			\|\nabla_v^2\widehat\phi^-_\epsilon(v,W)\|_{\rm op}
			\leq \frac{R_U^2}{\epsilon}.
		\end{align*}
		Therefore,
		\begin{align*}
			&\left|
			\widehat\kappa^-_\epsilon(\widehat U,W)
			-
			\widehat\kappa^-_\epsilon(U,W)
			+
			\nabla_u\widehat\kappa^-_\epsilon(\widehat U,W)^\intercal
			(U-\widehat U)
			\right|
			\leq
			\frac{R_V^2}{\epsilon}\|U-\widehat U\|_2^2,\\
			&\left|
			\widehat\phi^-_\epsilon(\widehat V,W)
			-
			\widehat\phi^-_\epsilon(V,W)
			+
			\nabla_v\widehat\phi^-_\epsilon(\widehat V,W)^\intercal
			(V-\widehat V)
			\right|
			\leq
			\frac{R_U^2}{\epsilon}\|V-\widehat V\|_2^2.
		\end{align*}
		Because $K$ is fixed and
		\begin{align*}
			U_{w,a_1}(z)
			=
			\{\mu_{a_1}(w, z, k)-\mu_{a_1}(w, z, 0)\}_{k=1}^{K-1},
			\qquad
			V_{w,a_4}(z)
			=
			\{\eta_{k\mid a_4}(w,z)\}_{k=1}^{K-1},
		\end{align*}
		we have
		\begin{align*}
			\|\widehat U-U\|_{2,WZ}
			\leq
			2\sqrt{K-1}\,r_{\mu,1},
			\qquad
			\|\widehat V-V\|_{2,WZ}
			\leq
			\sqrt{K-1}\,r_{\eta,4}.
		\end{align*}
		Writing
		\begin{align*}
			\Delta^\dagger_{\mu,\widehat\kappa^-}(a_2,W)
			&=
			\E\left(
			\left.
			\nabla_u\widehat\kappa^-_\epsilon(\widehat U,W)^\intercal
			(U-\widehat U)
			\right|A=a_2,W
			\right),\\
			\Delta^\dagger_{\eta,\widehat\phi^-}(a_3,W)
			&=
			\E\left(
			\left.
			\nabla_v\widehat\phi^-_\epsilon(\widehat V,W)^\intercal
			(V-\widehat V)
			\right|A=a_3,W
			\right),
		\end{align*}
		we have
		\begin{align*}
			\|\Delta^\dagger_{\mu,\widehat\kappa^-}\|_{2,W}
			\lesssim
			\sqrt{K-1}R_V \cdot r_{\mu,1} \quad \text{ and } \quad \|\Delta^\dagger_{\eta,\widehat\phi^-}\|_{2,W}
			\lesssim
			\sqrt{K-1}R_U \cdot r_{\eta,4}.
		\end{align*}
		By Cauchy--Schwarz, combining these bounds with the preceding decomposition yields
		\begin{align*}
			\Pb(\widehat\varphi^-_{\overline a,\epsilon}-\varphi^-_{\overline a,\epsilon})
			&=
			\Pb(R_{{\rm EOT},\epsilon}^-) \\
			&\quad+
			O_\Pb\left(
			r_{\lambda,2}^\dagger
			\left(
			r_{\kappa,-,\epsilon}^\dagger+r_{\mu,1}+r_{\mu^\dagger}
			\right)
			+
			r_{\lambda,3}^\dagger
			\left(
			r_{\phi,-,\epsilon}^\dagger+r_{\eta,4}
			\right)
			\right)\\
			&\quad+
			O_\Pb\left(
			(r_{\lambda,12}+r_{\eta,1})r_{\mu,1}
			+
			r_{\lambda,34}r_{\eta,4}
			\right)
			+
			O_\Pb\left(
			\frac{r_{\mu,1}^2+r_{\eta,4}^2}{\epsilon}
			\right),
		\end{align*}
		where
		\[
		R_{{\rm EOT},\epsilon}^-(W)
		=
		\widetilde\kappa^\dagger_{-,\epsilon}(a_2,W)
		-
		\kappa^\dagger_{-,\epsilon}(a_2,W)
		+
		\widetilde\phi^\dagger_{-,\epsilon}(a_3,W)
		-
		\phi^\dagger_{-,\epsilon}(a_3,W).
		\]
		It therefore remains to control $R_{{\rm EOT},\epsilon}^-$. Let
		\begin{align*}
			\Psi_W(\kappa,\phi)
			&=
			\E(\kappa(U,W)\mid A=a_2,W)
			+
			\E(\phi(V,W)\mid A=a_3,W)\\
			&\quad-
			\epsilon\left(
			\int\int
			\exp\left(
			\epsilon^{-1}\{\kappa(u,W)+\phi(v,W)-u^\intercal v\}
			\right)
			dF_{U\mid W}(u)dF_{V\mid W}(v)
			-1
			\right).
		\end{align*}
		Then
		\begin{align*}
			R_{{\rm EOT},\epsilon}^-(W)
			=
			\Psi_W(\widehat\kappa^-_\epsilon,\widehat\phi^-_\epsilon)
			-
			\Psi_W(\kappa^-_\epsilon,\phi^-_\epsilon)
			+
			\epsilon\left\{
			\int\int
			\widehat r^-_{\epsilon,W}(u,v)
			dF_{U\mid W}(u)dF_{V\mid W}(v)
			-1
			\right\}.
		\end{align*}
		Moreover,
		\begin{align*}
			&\int\int
			\widehat r^-_{\epsilon,W}\,dF_{U\mid W}dF_{V\mid W}
			-1 =
			\int\int
			\widehat r^-_{\epsilon,W}
			(dF_{U\mid W}-d\widehat F_{U\mid W})
			\otimes
			(dF_{V\mid W}-d\widehat F_{V\mid W}).
		\end{align*}
		For a fixed $\epsilon>0$, and since $U$ and $V$ have compact support, the relevant EOT densities are arbitrarily smooth. In particular, $(u, v) \mapsto \widehat{r}^-_{\epsilon, W}(u, v)$ is arbitrarily smooth so that
		\begin{align*}
			&\left|
			\int\int
			\widehat r^-_{\epsilon,W}
			(dF_{U\mid W}-d\widehat F_{U\mid W})
			\otimes
			(dF_{V\mid W}-d\widehat F_{V\mid W})
			\right|\\
			&\qquad\leq
			C_s e^{\epsilon^{-1}CR_UR_V}\epsilon^{-2s}
			\|\widehat F_{U\mid W}-F_{U\mid W}\|_{H^{-s}(\mathcal U)}
			\|\widehat F_{V\mid W}-F_{V\mid W}\|_{H^{-s}(\mathcal V)}.
		\end{align*}
		Here we use the dual norm defined in \eqref{eq:negative-sobolev-norm}.
		Furthermore, using $1+x\leq e^x$,
		\begin{align*}
			&\epsilon\int\int
			\widehat r^-_{\epsilon,W}\,dF_{U\mid W}dF_{V\mid W}
			-\epsilon\\
			&=
			\epsilon\int\int
			(\widehat r^-_{\epsilon,W}-r^-_{\epsilon,W})
			\,dF_{U\mid W}dF_{V\mid W}\\
			&=
			\epsilon\int\int
			\widehat r^-_{\epsilon,W}
			\left[
			1-
			\exp\left(
			\epsilon^{-1}
			(
			\kappa^-_\epsilon-\widehat\kappa^-_\epsilon
			+
			\phi^-_\epsilon-\widehat\phi^-_\epsilon
			)
			\right)
			\right]
			dF_{U\mid W}dF_{V\mid W}\\
			&\leq
			\int\int
			\widehat r^-_{\epsilon,W}
			(
			\widehat\kappa^-_\epsilon-\kappa^-_\epsilon
			+
			\widehat\phi^-_\epsilon-\phi^-_\epsilon
			)
			dF_{U\mid W}dF_{V\mid W}.
		\end{align*}
		Thus, for some constant $C$,
		\begin{align*}
			0
			&\leq
			\Psi_W(\kappa^-_\epsilon,\phi^-_\epsilon)
			-
			\Psi_W(\widehat\kappa^-_\epsilon,\widehat\phi^-_\epsilon)\\
			& \leq 
			\int\int
			(\widehat r^-_{\epsilon,W}-r^-_{\epsilon,W})
			(
			\widehat\kappa^-_\epsilon-\kappa^-_\epsilon
			+
			\widehat\phi^-_\epsilon-\phi^-_\epsilon
			)
			dF_{U\mid W}dF_{V\mid W}\\
			&\lesssim
			\epsilon^{-1}e^{\epsilon^{-1}CR_UR_V}
			\left\{
			\|\widehat\kappa^-_\epsilon-\kappa^-_\epsilon\|_{L_2(F_{U\mid W})}^2
			+
			\|\widehat\phi^-_\epsilon-\phi^-_\epsilon\|_{L_2(F_{V\mid W})}^2
			\right\}.
		\end{align*}
		The last inequality relies on Lemma \ref{lemma:EOT_unif_bounds}, since $(\kappa,\phi)\mapsto e^{\epsilon^{-1}(\kappa+\phi-u^\intercal v)}$ is Lipschitz when $\|\kappa\|_\infty\lesssim1$ and $\|\phi\|_\infty\lesssim1$. To summarize,
		\begin{align*}
			&\left|
			\widetilde\kappa^\dagger_{-,\epsilon}(a_2,W)
			-
			\kappa^\dagger_{-,\epsilon}(a_2,W)
			+
			\widetilde\phi^\dagger_{-,\epsilon}(a_3,W)
			-
			\phi^\dagger_{-,\epsilon}(a_3,W)
			\right|\\
			&\lesssim
			\epsilon^{-1}e^{\epsilon^{-1}CR_UR_V}
			\left\{
			\|\widehat\kappa^-_\epsilon-\kappa^-_\epsilon\|_{L_2(F_{U\mid W})}^2
			+
			\|\widehat\phi^-_\epsilon-\phi^-_\epsilon\|_{L_2(F_{V\mid W})}^2
			\right\}\\
			&\qquad+
			\epsilon^{-2s}e^{\epsilon^{-1}CR_UR_V}
			\|F_{U\mid W}-\widehat F_{U\mid W}\|_{H^{-s}(\mathcal U)}
			\|F_{V\mid W}-\widehat F_{V\mid W}\|_{H^{-s}(\mathcal V)}.
		\end{align*}
		Proposition 2.5 in \cite{carlier2024displacement}, written for our setting, establishes that
		\begin{align*}
			&\|\widehat\kappa^-_\epsilon-\kappa^-_\epsilon\|_{L_2(F_{U\mid W})}
			+
			\|\widehat\phi^-_\epsilon-\phi^-_\epsilon\|_{L_2(F_{V\mid W})}\\
			&\qquad\lesssim
			\epsilon^{-(s-1)}e^{\epsilon^{-1}CR_UR_V}
			\left\{
			\|F_{U\mid W}-\widehat F_{U\mid W}\|_{H^{-s}(\mathcal U)}
			+
			\|F_{V\mid W}-\widehat F_{V\mid W}\|_{H^{-s}(\mathcal V)}
			\right\}.
		\end{align*}
		Therefore, by Cauchy--Schwarz,
		\begin{align*}
			|\Pb(R_{{\rm EOT},\epsilon}^-)|
			&\lesssim
			\epsilon^{-(2s-1)}
			e^{\epsilon^{-1}CR_UR_V}
			(r_{F_U,-s}+r_{F_V,-s})^2
			+
			\epsilon^{-2s}
			e^{\epsilon^{-1}CR_UR_V}
			r_{F_U,-s}r_{F_V,-s}.
		\end{align*}
		The rate conditions in Theorem \ref{thm:estimator_bounds_discreteM} therefore imply
		$\Pb(\widehat\varphi^-_{\overline a,\epsilon}-\varphi^-_{\overline a,\epsilon})=o_\Pb(n^{-1/2})$.
		The same argument applies to $\varphi^+_{\overline a,\epsilon}$ upon replacing the lower-bound EOT potentials by their upper-bound counterparts, and the joint asymptotic normality follows by the multivariate central limit theorem. In Lemma \ref{lemma:Prop2.5Carlier}, we report a sketch of the proof of Proposition 2.5 in \cite{carlier2024displacement}, tailored to our setting, for completeness and to track the dependence on $\epsilon$.
		
		\section{Results for separable effects}
		\subsection{Proof of Proposition \ref{prop:sep-sens-bounds}}
		The goal is to solve
		\begin{align*}
			\mathop{\min / \max}_{\ell_b \in [\Gamma^{-1}, \Gamma]} \quad \E(g_{a, a'}(W, Z) \ell_b(W, Z) \mid A = b, W) \quad \text{ subject to } \quad \E(\ell_b(W, Z) \mid A = b, W) = 1. 
		\end{align*}
		The result follows by noticing that, for any feasible $\ell_b(W, Z)$:
		\begin{align*}
			& \E\left(g_{a, a'}(W, Z)\left\{\ell^+_b(W, Z) -  \ell_b(W, Z)\right\} \mid A = b, W\right) \\
			& = \E\left(\left\{g_{a, a'}(W, Z) - Q^+(W)\right\}\left\{\ell^+_b(W, Z) -  \ell_b(W, Z)\right\} \mid A = b, W\right) \\
			& \geq 0.
		\end{align*}
		This is because, by construction, $\ell_b^+(W,Z)=\Gamma$ when $g_{a, a'}(W,Z)>Q^+(W)$ and $\ell_b^+(W,Z)=\Gamma^{-1}$ when $g_{a, a'}(W,Z)<Q^+(W)$. Furthermore, $\E(\ell^+_b(W, Z) \mid A = b, W) = 1$. It remains to show that $\ell^+_b(W, Z) \in [\Gamma^{-1}, \Gamma]$. By the definitions of $Q^\pm(W)$,
		\begin{align*}
			\mathbb{P}(g(W,Z)>Q^+(W)\mid W,A=b)
			&\leq \frac{1}{1+\Gamma}
			\leq
			\mathbb{P}(g(W,Z)\geq Q^+(W)\mid W,A=b),\\
			\mathbb{P}(g(W,Z)<Q^-(W)\mid W,A=b)
			&\leq \frac{1}{1+\Gamma}
			\leq
			\mathbb{P}(g(W,Z)\leq Q^-(W)\mid W,A=b).
		\end{align*}
		Whenever the corresponding equality event has positive conditional probability, the coefficients $c^\pm(W)$ can be written as
		\begin{align*}
			c^+(W)
			&=
			\Gamma^{-1}
			+
			(\Gamma-\Gamma^{-1})
			\frac{
				\frac{1}{1+\Gamma}
				-
				\mathbb{P}(g(W,Z)>Q^+(W)\mid W,A=b)
			}{
				\mathbb{P}(g(W,Z)=Q^+(W)\mid W,A=b)
			},\\
			c^-(W)
			&=
			\Gamma^{-1}
			+
			(\Gamma-\Gamma^{-1})
			\frac{
				\frac{1}{1+\Gamma}
				-
				\mathbb{P}(g(W,Z)<Q^-(W)\mid W,A=b)
			}{
				\mathbb{P}(g(W,Z)=Q^-(W)\mid W,A=b)
			}.
		\end{align*}
		The quantile inequalities imply $ c^\pm(W) \in [\Gamma^{-1}, \Gamma]$. When the equality event in the denominator has conditional probability zero, we can set $c^\pm(W)=1 \in [\Gamma^{-1},\Gamma]$. A symmetrical argument yields
		\begin{align*}
			\E\left(g_{a, a'}(W, Z)\left\{\ell^-_b(W, Z) -  \ell_b(W, Z)\right\} \mid A = b, W\right) \leq 0
		\end{align*}
		for any feasible $\ell_b(W, Z)$.
		\subsection{Proof of Theorem \ref{thm:sep-sens-sharpness}}
		We prove the result for the upper bound; the argument for the lower bound is analogous, using the corresponding minus-sign condition and the same conditional variance $v(Z,W)$. All nuisance functions are considered fixed since we condition on the training sample throughout. First, we bound the conditional bias. Let
		\begin{align*}
			B_\mu^+
			&=
			\Pb\left(
			\frac{\one(A=a')}{\widehat\lambda_b^\dagger(W)}
			\frac{\widehat\lambda_b(W,Z)}
			{\widehat\lambda_a(W,Z)}
			\left\{
			\frac{\widehat\lambda_a(W,Z,M)}
			{\widehat\lambda_{a'}(W,Z,M)}
			-
			\frac{\lambda_a(W,Z,M)}
			{\lambda_{a'}(W,Z,M)}
			\right\}
			\right.\\
			&\qquad\left.{}
			\times\{\mu_{a'}(W,Z,M)-\widehat\mu_{a'}(W,Z,M)\}
			\widehat\ell^+(W,Z)
			\right),
			\\
			B_g^+
			&=
			\Pb\left(
			\one(A=a)
			\left\{
			\frac{\widehat\lambda_b(W,Z)}
			{\widehat\lambda_b^\dagger(W)
				\widehat\lambda_a(W,Z)}
			-
			\frac{\lambda_b(W,Z)}
			{\lambda_b^\dagger(W)\lambda_a(W,Z)}
			\right\}
			\{g(W,Z)-\widehat g(W,Z)\}
			\widehat\ell^+(W,Z)
			\right),
			\\
			B_\rho^+
			&=
			\Pb\left(
			\left\{
			\frac{\lambda_b^\dagger(W)}
			{\widehat\lambda_b^\dagger(W)}
			-1
			\right\}
			\left[
			\E(\widehat H^+(W,Z)\mid W,A=b)
			-
			\widehat\rho^+(W)
			\right]
			\right).
		\end{align*}
		A direct calculation yields that
		\begin{align}
			\Pb\widehat\varphi^+
			&=
			B_\mu^+ + B_g^+ + B_\rho^+
			\nonumber\\
			&\quad+
			\Pb\left(
			\widehat Q^+(W)
			+
			\E\left(
			\{g(W,Z)-\widehat Q^+(W)\}
			\widehat\ell^+(W,Z)
			\mid W,A=b
			\right)
			\right).
			\label{eq:sep-sens-exact-bias}
		\end{align}
		Subtracting
		\[
		\psi^+
		=
		\Pb\left(
		Q^+(W)
		+
		\E(
		\{g(W,Z)-Q^+(W)\}\ell^+(W,Z)
		\mid W,A=b
		)
		\right)
		\]
		from \eqref{eq:sep-sens-exact-bias} gives the exact
		decomposition
		\begin{align*}
			\Pb(\widehat\varphi^+-\varphi^+)
			&=
			B_\mu^+ + B_g^+ + B_\rho^+
			\\
			&\quad+
			\Pb\left(
			\{\widehat Q^+(W)-Q^+(W)\}
			\left[
			1-
			\E(\widehat\ell^+(W,Z)\mid W,A=b)
			\right]
			\right)
			\\
			&\quad+
			\Pb\left(
			\E\left(
			\{g(W,Z)-Q^+(W)\}
			\{\widehat\ell^+(W,Z)-\ell^+(W,Z)\}
			\mid W,A=b
			\right)
			\right).
		\end{align*}
		By Cauchy--Schwarz, the absolute
		values of the first four terms are bounded, up to a constant, by the first four terms
		$R_n^+$. For the final term, let us use the shorthand
		$\delta^+(W)=\sup_{z\in\operatorname{supp}(Z\mid W,A=b)}|\widehat g(W,z)-g(W,z)|+|\widehat Q^+(W)-Q^+(W)|$.
		If
		$|g(W,Z)-Q^+(W)|>\delta^+(W)$, then
		$g(W,Z)-Q^+(W)$ and
		$\widehat g(W,Z)-\widehat Q^+(W)$ have the same
		sign, and therefore
		$\widehat\ell^+(W,Z)=\ell^+(W,Z)$.
		On the event $g(W,Z)=Q^+(W)$, the integrand is zero. In this light,
		\begin{align*}
			&\left|
			\E\left(
			\{g(W,Z)-Q^+(W)\}
			\{\widehat\ell^+(W,Z)-\ell^+(W,Z)\}
			\mid W,A=b
			\right)
			\right|
			\\
			&\quad\leq
			(\Gamma-\Gamma^{-1})
			\E\left(
			|g(W,Z)-Q^+(W)|
			\one\left(
			0<|g(W,Z)-Q^+(W)|
			\leq\delta^+(W)
			\right)
			\mid W,A=b
			\right)
			\\
			&\quad\leq
			(\Gamma-\Gamma^{-1})\delta^+(W)
			\mathbb{P}\left(
			0<|g(W,Z)-Q^+(W)|
			\leq\delta^+(W)
			\mid W,A=b
			\right)
			\\
			&\quad\leq
			C(\Gamma-\Gamma^{-1})\delta^+(W)^{1+\gamma}.
		\end{align*}
		Integrating over $W$ yields $\left| \Pb(\widehat\varphi^+-\varphi^+)
		\right|
		\lesssim R_n^+$. Next, we show that $\|\widehat\varphi^+ - \varphi^+\|_{2, \Pb} = o_\Pb(1)$. Define
		\begin{align*}
			R(O)
			&=
			\frac{\one(A=a')}{\lambda_b^\dagger(W)}
			\frac{\lambda_b(W,Z)}{\lambda_a(W,Z)}
			\frac{\lambda_a(W,Z,M)}{\lambda_{a'}(W,Z,M)}
			\{Y-\mu_{a'}(W,Z,M)\}
			\\
			&\quad+
			\frac{\one(A=a)}{\lambda_b^\dagger(W)}
			\frac{\lambda_b(W,Z)}{\lambda_a(W,Z)}
			\{\mu_{a'}(W,Z,M)-g(W,Z)\},
			\qquad
			C_b(O)=\frac{\one(A=b)}{\lambda_b^\dagger(W)}.
		\end{align*}
		Both residual terms in $R(O)$ have conditional mean zero given $(W,Z)$, so $\E(R(O)\mid W,Z)=0$. Define the conditional variance
		\[
		v(Z,W):=\operatorname{Var}(R(O)\mid W,Z)=\E(R^2(O)\mid W,Z).
		\]
		We have
		\begin{align*}
			\widehat\varphi^+ - \varphi^+
			& =\widehat\ell^+(\widehat R-R)
			+
			(\widehat\ell^+-\ell^+)R
			\\
			&\quad+
			\widehat C_b(\widehat H^+-H^+)
			+
			(1-\widehat C_b)(\widehat\rho^+-\rho^+)
			\\
			&\quad+
			(\widehat C_b-C_b)(H^+-\rho^+).
		\end{align*}
		We have that $H^+(W, Z)$ is Lipschitz in both $g$ and $Q^+$, suppressing $(W, Z)$:
		\begin{align*}
			Q^+  + \left\{g - Q^+\right\}\ell^+ = \begin{cases} Q^+ + \Gamma \left\{g - Q^+\right\} & \text{ if } g  \geq Q^+ \\
			Q^+  + \Gamma^{-1} \left\{g - Q^+\right\} & \text{ if } g < Q^+
			\end{cases},
		\end{align*}
		which is continuous at $g = Q^+$ and linear everywhere else. In this light, by consistency of the nuisance functions,
		\begin{align*}
			& \|\widehat\ell^+(\widehat{R} - R)\|_{2, \Pb} = o_\Pb(1), \quad \|(\widehat{C}_b - C_b)(H^+ - \rho^+)\|_{2, \Pb} = o_\Pb(1), \\
			& \|\widehat{C}_b(\widehat{H}^+ - H^+)\|_{2, \Pb} = o_\Pb(1), \quad \text{and} \quad \|(1-\widehat{C}_b)(\widehat{\rho}^+ - \rho^+)\|_{2, \Pb} = o_\Pb(1).
		\end{align*}
		It remains to control the term $(\widehat\ell^+ - \ell^+)R$. We have
		\begin{align*}
			\widehat\ell^+ - \ell^+ = (\widehat\ell^+ - \ell^+)\left\{\one(g \neq Q^+, \widehat{g} \neq \widehat{Q}^+) + \one(g \neq Q^+, \widehat{g} = \widehat{Q}^+) + \one(g = Q^+)\right\}.
		\end{align*}
		For the first term, we have
		\begin{align*}
			\left|(\widehat\ell^+ - \ell^+)\one(g \neq Q^+, \widehat{g} \neq \widehat{Q}^+)\right| & \leq \left|\Gamma^{\sgn(g - Q^+)} - \Gamma^{\sgn(\widehat{g} - \widehat{Q}^+)} \right| \\
			& \leq (\Gamma + \Gamma^{-1}) \one\left(|g - Q^+| \leq |\widehat{g} - g| + |\widehat{Q}^+ - Q^+|\right)
		\end{align*}
		Therefore, 
		\begin{align*}
			\|R\{(\widehat\ell^+ - \ell^+)\one(g \neq Q^+, \widehat{g} \neq \widehat{Q}^+)\}\|^2_{2, \Pb} \lesssim \Pb\left(0 < |g - Q^+| \leq |\widehat{g} - g| + |\widehat{Q}^+ - Q^+|\right) = o_\Pb(1).
		\end{align*}
		Similarly, notice that
		\begin{align*}
			\one(g \neq Q^+, \widehat{g} = \widehat{Q}^+) \leq \one(0 < |g - Q^+| \leq |g - Q^+ - \widehat{g} + \widehat{Q}^+|)
		\end{align*}
		since, when $\widehat{g} = \widehat{Q}^+$ and $g \neq Q^+$, the right-hand-side is always equal to 1. Therefore, we also have
		\begin{align*}
			\|R\{(\widehat\ell^+ - \ell^+)\one(g \neq Q^+, \widehat{g} = \widehat{Q}^+)\}\|^2_{2, \Pb} \lesssim \Pb\left(0 < |g - Q^+| \leq |\widehat{g} - g| + |\widehat{Q}^+ - Q^+|\right) = o_\Pb(1).
		\end{align*}
		Finally, we have
		\begin{align*}
			& \|R\{(\widehat\ell^+ - \ell^+)\one(g = Q^+)\}\|^2_{2, \Pb} \\
			& = \E\left[v(Z,W)\{\widehat\ell^+(W, Z) - c^+(W)\}^2\one(g(W, Z) = Q^+(W)) \mid D^n\right],
		\end{align*}
		which is $o_\Pb(1)$ by assumption. Putting everything together, we have reached $\|\widehat\varphi^+ - \varphi^+\|_{2, \Pb} = o_\Pb(1).$ Together with our bound on the bias, and because
		\begin{align*}
			\Pn \widehat\varphi^+ - \psi^+ = (\Pn - \Pb)(\widehat\varphi^+ - \varphi^+) + (\Pn - \Pb)\varphi^+ + \Pb(\widehat\varphi^+ - \varphi^+), 
		\end{align*}
        this ensures that $\sqrt{n}(\Pn \widehat\varphi^+ - \psi^+) \indist N(0, \var(\varphi^+))$. 
		\subsection{Proof of Theorem \ref{thm:sep-sens-wald-validity}}
		We prove the result for the upper bound; the lower-bound argument is analogous, with the one-sided inequalities reversed. To start, since $\E(\ell^+(W,Z)\mid W,A=b)=1$, we have
		\begin{align*}
			\psi^+
			&=
			\Pb\left(
			\widehat Q^+(W)
			+
			\E\left(
			\{g(W,Z)-\widehat Q^+(W)\}
			\ell^+(W,Z)
			\mid W,A=b
			\right)
			\right).
		\end{align*}
		Combining this identity with
		\eqref{eq:sep-sens-exact-bias} gives
		\begin{align*}
			\Pb\widehat\varphi^+-\psi^+
			&=
			B_\mu^+ + B_g^+ + B_\rho^+
			\\
			&\quad+
			\Pb\left(
			\E\left(
			\{g(W,Z)-\widehat Q^+(W)\}
			\{\widehat\ell^+(W,Z)-\ell^+(W,Z)\}
			\mid W,A=b
			\right)
			\right).
		\end{align*}
		Notice that we have
		\begin{align*}
			& |g(W,Z)-\widehat Q^+(W)|
			>
			|g(W,Z)-\widehat g(W,Z)| \\
			& \implies \sgn\left(g(W,Z)-\widehat Q^+(W)\right) = \sgn\left(\widehat{g}(W,Z)-\widehat Q^+(W)\right) \\
			& \implies \{g(W,Z)-\widehat Q^+(W)\}
			\{\widehat\ell^+(W,Z)-\ell^+(W,Z)\}
			\geq0
		\end{align*}
		since $\ell^+(W,Z)\in[\Gamma^{-1},\Gamma]$.
		In this light, we have
		\begin{align*}
			&\{g(W,Z)-\widehat Q^+(W)\}
			\{\widehat\ell^+(W,Z)-\ell^+(W,Z)\}
			\\
			&\qquad\geq
			-(\Gamma-\Gamma^{-1})
			|g(W,Z)-\widehat Q^+(W)|
			\one\left(
			0<|g(W,Z)-\widehat Q^+(W)|
			\leq
			|g(W,Z)-\widehat g(W,Z)|
			\right).
		\end{align*}
		Integrating this inequality and bounding
		$|B_\mu^+|$, $|B_g^+|$, and $|B_\rho^+|$ by
		Cauchy--Schwarz, as in the proof of
		Theorem~\ref{thm:sep-sens-sharpness}, yields
		\[
		\Pb\widehat\varphi^+-\psi^+
		\geq
		-C\widetilde R_n^+
		=
		-o_{\mathbb{P}}(n^{-1/2}),
		\]
		for a constant $C$. Under the assumption that $\|\widehat\varphi^+ - \overline\varphi^+\|_{2, \Pb} = o_\Pb(1)$, we have
		\[
		\sqrt n(\Pn-\Pb)\widehat\varphi^+
		=
		\sqrt n(\Pn-\Pb)\overline\varphi^+
		+
		o_{\mathbb{P}}(1)
		\rightsquigarrow
		N\left(
		0,
		\operatorname{Var}\{
		\overline\varphi^+(O)
		\}
		\right).
		\]
		Therefore, writing
		\[
		\widehat\psi^+-\psi^+
		=
		(\Pn-\Pb)\widehat\varphi^+
		+
		(\Pb\widehat\varphi^+-\psi^+),
		\]
		we have reached
		\begin{align*}
			&\frac{
				\sqrt n(\widehat\psi^+-\psi^+)
			}{
				\left\{
				\Pn(\widehat\varphi^+
				-\widehat\psi^+)^2
				\right\}^{1/2}
			}
			\geq 
			\frac{
				\sqrt n(\Pn-\Pb)\widehat\varphi^+
			}{
				\left\{
				\Pn(\widehat\varphi^+
				-\widehat\psi^+)^2
				\right\}^{1/2}
			}
			-
			o_{\mathbb{P}}(1).
		\end{align*}
		This means that
		\[
		\liminf_{n\to\infty}
		\mathbb{P}\left(
		\psi^+
		\leq
		\widehat\psi^+
		+
		z_{1-\alpha}
		\sqrt{
			\frac{
				\Pn(\widehat\varphi^+
				-\widehat\psi^+)^2
			}{n}
		}
		\right)
		\geq1-\alpha.
		\]
		For the lower bound, the same argument establishes
		\[
		\Pb\widehat\varphi^--\psi^-
		\leq
		C\widetilde R_n^-
		=
		o_{\mathbb{P}}(n^{-1/2}).
		\]
		\section{Supporting Lemmas}
		\begin{lemma}\label{lemma:EOT_unif_bounds}
			Let $\kappa^-_\epsilon(u,w)$ and $\phi^-_\epsilon(v,w)$ denote the two potentials of the following $\epsilon$-regularized EOT:
			\begin{align*}
				\theta^-_\epsilon(W)-\mu^\dagger_{a_1a_2}(W) = \inf_{\Gamma \in \mathcal{J}(F_{U \mid W}, F_{V \mid W})} \int u^\intercal v d\Gamma(u, v) + \epsilon \mathrm{KL}(\Gamma \parallel F_{U \mid W} \otimes F_{V \mid W}).
			\end{align*}
			Suppose the normalization is such that
			\begin{align*}
				\int \kappa^-_\epsilon(u, W) \, dF_{U \mid W}(u) = \int
				\phi^-_\epsilon(v, W)\, dF_{V \mid W}(v),
			\end{align*}
			and let $R_U = \sup_{u \in \mathcal{U}}\|u\|$ and $R_V = \sup_{v \in \mathcal{V}}\|v\|$. Then, it holds that
			\begin{align*}
				\max\left\{\|\phi^-_\epsilon\|_\infty, \ \|\kappa^-_\epsilon\|_\infty\right\} \leq \frac{5}{2} R_UR_V.
			\end{align*}
		\end{lemma}
		\begin{proof}
			We have
			\[\int \kappa^-_\epsilon(u, W) \, dF_{U \mid W}(u) = \int
			\phi^-_\epsilon(v, W)\, dF_{V \mid W}(v) =
			\frac{1}{2}\{\theta^-_\epsilon(W)-\mu^\dagger_{a_1a_2}(W)\}.\] From the primal EOT
			problem, \(\theta^-_\epsilon(W)-\mu^\dagger_{a_1a_2}(W) \in [-R_U R_V,R_UR_V]\), since $|u^T v| \leq R_U R_V$ and entropy is non-negative. Next, applying Jensen's
			inequality to the first Schrödinger equation,
			\begin{align*}
				\kappa^-_\epsilon(u, W)
				& \leq \int \left\{u^T v - \phi^-_\epsilon(v, W)\right\} \, dF_{V \mid W}(v)
				\leq R_UR_V - \frac{1}{2}\{\theta^-_\epsilon(W)-\mu^\dagger_{a_1a_2}(W)\}
				\leq \frac{3}{2} R_UR_V.
			\end{align*}
			Similarly, we have $\phi^-_\epsilon(v, W) \leq \frac{3}{2}R_UR_V$. Next, we have
			\begin{align*}
				\kappa^-_\epsilon(u, W) & = -\epsilon \log \E\left(\exp\left(\frac{\phi^-_\epsilon(V, W) - u^\intercal V}{\epsilon}\right)  \mid A = a_3, W\right) \\
				& \geq -\sup_{v \in \mathcal{V}} \left\{\phi^-_\epsilon(v, W) - u^\top v\right\} \\
				& \geq -\frac{5}{2}R_UR_V
			\end{align*}
			Similarly, we have $\phi^-_\epsilon(v, W) \geq -\frac{5}{2} R_UR_V$.
		\end{proof}
		
		\begin{lemma}\label{lemma:Prop2.5Carlier}
			Let the setup be as in Theorem \ref{thm:estimator_bounds_discreteM}, with an integer $s>(K-1)/2$. Then,
			\begin{align*}
				& \|\widehat\kappa^-_\epsilon - \kappa^-_\epsilon\|_{L_2(F_{U \mid W})} + \|\widehat\phi^-_\epsilon - \phi^-_\epsilon\|_{L_2(F_{V \mid W})} \\
				& \lesssim \epsilon^{-(s -1)} e^{\epsilon^{-1} C R_U R_V}\left\{ \|F_{U \mid W} - \widehat{F}_{U \mid W}\|_{H^{-s}(\mathcal{U})} + \|F_{V \mid W} - \widehat{F}_{V \mid W}\|_{H^{-s}(\mathcal{V})}\right\}.  
			\end{align*}
		\end{lemma}
		\begin{proof}
			For simplicity, we suppress the notation involving $W$. 
			
			For $t \in [0,1]$, define $\mu_t = F_U + t(\widehat{F}_U - F_U)$ and $\nu_t = F_V + t(\widehat{F}_V - F_V)$. Consider solving the lower bound $\epsilon$-EOT problem with marginals $\mu_t$ and $\nu_t$; let $\kappa^-_{\epsilon,t}(u)$ and $\phi^-_{\epsilon,t}(v)$ denote the corresponding potentials. When it does not create ambiguity, we abbreviate $\kappa_t(u) \equiv \kappa^-_{\epsilon,t}(u)$ and $\phi_t(v) \equiv \phi^-_{\epsilon,t}(v)$. We use the normalization $\int \kappa_t d\mu_t = \int \phi_t d\nu_t$ for every $t$. Let
			\begin{align*}
				r^-_{\epsilon,t}(u, v) = \exp\left(\epsilon^{-1} \left\{\kappa^-_{\epsilon,t}(u) + \phi^-_{\epsilon,t}(v) -u^\intercal v\right\}\right) \quad \text{ and }\quad dQ_t := r^-_{\epsilon,t} d\mu_t d\nu_t.
			\end{align*}
			Define $G = (G_1, G_2)$ and $\Phi_t = (\kappa_t, \phi_t)$, where
			\begin{align*}
				&  G_1(\Phi_t, t)(u) = \epsilon \log \int r^-_{\epsilon,t}(u, v) d \nu_t(v) \ \ \text{and} \ \ G_2(\Phi_t, t)(v) = \epsilon \log \int r^-_{\epsilon,t}(u, v) d\mu_t(u),
			\end{align*}
			so that the Schr\"{o}dinger system is $G(\Phi_t, t) = 0$. Let $C^0$ denote the space of continuous functions, equipped with the supremum norm, and define the quotient space $\widetilde{C}^0 := (C^0(\mathcal{U}) \times C^0(\mathcal{V})) / \sim$ through the equivalence relationship
			\begin{align*}
				(\kappa_1, \phi_1) \sim (\kappa_2, \phi_2) \iff \exists a \in \R \text{ such that } \phi_1 = \phi_2 + a \text{ and } \kappa_1 = \kappa_2 - a.
			\end{align*}
			Let $\|(\kappa, \phi)\|_{\widetilde{C}^0} := \inf_{a \in \R} \|\kappa - a\|_\infty + \|\phi + a\|_\infty$. Written for our settings, one consequence of Proposition 2.5 in \cite{carlier2024displacement} is that, for a constant $C_\epsilon$ that depends on $\epsilon$ and any integer $s > (K-1) / 2$, we have
			\begin{align}\label{eq:stmt:prop2.5}
				\|\Phi_1 - \Phi_0\|_{\widetilde{C}^0} & = \|(\widehat\kappa^-_\epsilon, \widehat\phi^-_\epsilon) - (\kappa^-_\epsilon, \phi^-_\epsilon )\|_{\widetilde{C}^0} \nonumber \\
				& \leq C_\epsilon \left\{\|F_{U} - \widehat{F}_{U}\|_{H^{-s}(\mathcal{U})} + \|F_{V} - \widehat{F}_{V}\|_{H^{-s}(\mathcal{V})}\right\}
			\end{align}
			As argued next, this is enough to conclude that
			\begin{align*}
				& \|\widehat\kappa^-_\epsilon - \kappa^-_\epsilon\|_{L_2(F_{U})} + \|\widehat\phi^-_\epsilon - \phi^-_\epsilon\|_{L_2(F_{V})} \lesssim C_\epsilon\left\{\|F_{U} - \widehat{F}_{U}\|_{H^{-s}(\mathcal{U})} + \|F_{V} - \widehat{F}_{V}\|_{H^{-s}(\mathcal{V})}\right\}.
			\end{align*}
			First notice that, their result establishes that there exists $a^* \in \R$ such that
			\begin{align*}
				& \|\widehat\kappa^-_\epsilon - \kappa^-_\epsilon - a^*\|_{C^0} + \|\widehat\phi^-_\epsilon - \phi^-_\epsilon + a^*\|_{C^0} \\
				& \leq C_\epsilon \left\{\|F_{U} - \widehat{F}_{U}\|_{H^{-s}(\mathcal{U})} + \|F_{V} - \widehat{F}_{V}\|_{H^{-s}(\mathcal{V})}\right\}
			\end{align*}
			Under the normalizations
			\begin{align*}
				\int \kappa^-_\epsilon(u) dF_{U}(u) = \int \phi^-_\epsilon(v) dF_{V}(v) \text{ and } \int \widehat\kappa^-_\epsilon(u) d\widehat{F}_{U}(u) = \int \widehat\phi^-_\epsilon(v) d\widehat{F}_{V}(v),
			\end{align*}
			we have
			\begin{align*}
				& \int \kappa^-_\epsilon(u) d\widehat{F}_U(u) + \int \{\widehat\kappa^-_\epsilon(u) - \kappa^-_\epsilon(u) - a^*\} d\widehat{F}_U(u) + a^* \\
				& = \int \phi^-_\epsilon(v) d\widehat{F}_V(v) + \int \{\widehat\phi^-_\epsilon(v) - \phi^-_\epsilon(v) + a^*\} d\widehat{F}_V(v) - a^*,
			\end{align*}
			which implies
			\begin{align*}
				2a^* & = \int \phi^-_\epsilon(v) (d\widehat{F}_V - dF_{V})(v) + \int \{\widehat\phi^-_\epsilon(v) - \phi^-_\epsilon(v) + a^*\}d\widehat{F}_V(v) \\
				& \quad - \int \kappa^-_\epsilon(u)  (d\widehat{F}_U - dF_U)(u) - \int \{\widehat\kappa^-_\epsilon(u) - \kappa^-_\epsilon(u) - a^*\}d\widehat{F}_U(u).
			\end{align*}
			In this light,
			\begin{align*}
				2|a^*| & \leq \|\phi^-_\epsilon\|_{H^{s}(\mathcal{V})} \|\widehat{F}_V - F_V\|_{H^{-s}(\mathcal{V})} + \|\kappa^-_\epsilon\|_{H^s(\mathcal{U})} \|\widehat{F}_U - F_U\|_{H^{-s}(\mathcal{U})} \\
				& \quad + \ \|\widehat\kappa^-_\epsilon - \kappa^-_\epsilon - a^*\|_{C^0} + \|\widehat\phi^-_\epsilon - \phi^-_\epsilon + a^*\|_{C^0} \\
				& \leq \left[\max\{\|\phi^-_\epsilon\|_{H^{s}(\mathcal{V})}, \|\kappa^-_\epsilon\|_{H^s(\mathcal{U})} \} + C_\epsilon\right] \left\{\|F_{U} - \widehat{F}_{U}\|_{H^{-s}(\mathcal{U})} + \|F_{V} - \widehat{F}_{V}\|_{H^{-s}(\mathcal{V})}\right\}
			\end{align*}
			Finally,
			\begin{align*} & \|\widehat\kappa^-_\epsilon -\kappa^-_\epsilon\|_{L_2(F_{U \mid W})} + \|\widehat\phi^-_\epsilon -\phi^-_\epsilon\|_{L_2(F_{V \mid W})} \\
				& \leq \|\widehat\kappa^-_\epsilon - \kappa^-_\epsilon - a^*\|_{C^0} + \|\widehat\phi^-_\epsilon - \phi^-_\epsilon + a^*\|_{C^0} + 2|a^*|\\
				& \leq \left[\max\{\|\phi^-_\epsilon\|_{H^{s}(\mathcal{V})}, \|\kappa^-_\epsilon\|_{H^s(\mathcal{U})} \} + 2C_\epsilon\right]\left\{\|F_{U} - \widehat{F}_{U}\|_{H^{-s}(\mathcal{U})} + \|F_{V} - \widehat{F}_{V}\|_{H^{-s}(\mathcal{V})}\right\}.
			\end{align*}
            Notice that
\begin{align*}
    \|\phi_\epsilon^-\|^2_{H^s(\mathcal{V})}
    &=
        \sum_{|\alpha|\leq s}
        \int_{\mathcal{V}}
        |D^\alpha\phi_\epsilon^-(v)|^2\,dv \lesssim 
        R_U^2R_V^2
        +
        \sum_{1\leq|\alpha|\leq s}
        C_\alpha^2 R_U^{2|\alpha|}
        \epsilon^{2(1-|\alpha|)} \lesssim \epsilon^{2-2s}.
\end{align*}
The same argument yields
$\|\kappa_\epsilon^-\|_{H^s(\mathcal{U})}
\lesssim \epsilon^{1-s}$.
			We are left with giving the sketch of the proof of \eqref{eq:stmt:prop2.5}. As we show next, $t \mapsto \Phi_t$ is differentiable as a curve in $\widetilde{C}^0$, so that, using
			\begin{align*}
				\|\Phi_1 - \Phi_0\|_{\widetilde{C}^0} \leq \int_0^1 \left\|\dot\Phi_t\right\|_{\widetilde{C}^0} dt,
			\end{align*}
			the proof is complete if one can show that
			\begin{align*}
				\left\|\dot\Phi_t\right\|_{\widetilde{C}^0} \leq C_\epsilon \left\{ \|\widehat{F}_V - F_V\|_{H^{-s}(\mathcal{V})} + \|\widehat{F}_U - F_U\|_{H^{-s}(\mathcal{U})}\right\}.
			\end{align*}
			By the chain rule, we have $D_\Phi G(\Phi_t, t)(\dot\Phi_t) = - D_t G(\Phi_t, t)$, so that the result follows if
			\begin{align*}
				& \|D_t G(\Phi_t, t)\|_{\widetilde{C}^0} \lesssim  \epsilon^{1-s}\exp\left(\frac{C R_U R_V}{\epsilon}\right) \left\{ \|\widehat{F}_V - F_V\|_{H^{-s}(\mathcal{V})} + \|\widehat{F}_U - F_U\|_{H^{-s}(\mathcal{U})}\right\} \text{ and} \\
				& \sup_{t \in [0, 1]} \|\{D_{\Phi} G(\Phi_t, t)\}^{-1}\|_{\rm op} \lesssim \exp\left(\frac{C R_U R_V}{\epsilon}\right).
			\end{align*}
			To derive the first statement, it is sufficient to uniformly bound $D_t G_1(\Phi_t, t)$ and $D_t G_2(\Phi_t, t)$. We have
			\begin{align*}
				D_t G_1(\Phi_t, t)(u) & = \frac{\epsilon \int r^-_{\epsilon,t}(u, v) (d\widehat{F}_V - dF_V)(v)}{\int r^-_{\epsilon,t}(u, v) d\nu_t(v)} \\
				& = \frac{ \epsilon \int \exp\left(\epsilon^{-1}\left\{\phi^-_{\epsilon,t}(v) - u^\intercal v\right\}\right) d(\widehat{F}_V - F_V)(v)}{\int \exp\left(\epsilon^{-1}\left\{\phi^-_{\epsilon,t}(v) - u^\intercal v\right\}\right)d \nu_t(v)} \\
				& = e^{\epsilon^{-1} \kappa^-_{\epsilon,t}(u)}{\epsilon} \int \exp\left(\epsilon^{-1}\left\{\phi^-_{\epsilon,t}(v) - u^\intercal v\right\}\right) d(\widehat{F}_V - F_V)(v)
			\end{align*}
			For $|\alpha| \leq s$, a direct calculation yields:
			\begin{align*}
				\sup_{u \in \mathcal U,\, v \in \mathcal V}
				\left|
				D_v^\alpha
				\exp\left(
				\frac{\phi^-_{\epsilon,t}(v)-u^\top v}{\epsilon}
				\right)
				\right|
				\leq
				C_\alpha
				R_U^{|\alpha|}
				\epsilon^{-|\alpha|}
				\exp\left(
				\frac{C R_U R_V}{\epsilon}
				\right).
			\end{align*}
			Hence, we have reached
			\begin{align*}
				\sup_{u \in \mathcal{U}} \left |D_t G_1(\Phi_t, t)(u)\right| \lesssim\epsilon^{1-s}\exp\left(\frac{C R_U R_V}{\epsilon}\right) \|\widehat{F}_V - F_V\|_{H^{-s}(\mathcal{V})}
			\end{align*}
			Together with a similar calculation for $D_tG_2(\Phi_t, t)$, this yields
			\begin{align*}
				\|D_t G(\Phi_t, t)\|_{\widetilde{C}^0} \lesssim \epsilon^{1-s}\exp\left(\frac{C R_U R_V}{\epsilon}\right) \left\{ \|\widehat{F}_V - F_V\|_{H^{-s}(\mathcal{V})} + \|\widehat{F}_U - F_U\|_{H^{-s}(\mathcal{U})}\right\}.
			\end{align*}
			It remains to derive $\sup_{t \in [0, 1]} \|\{D_{\Phi} G(\Phi_t, t)\}^{-1}\|_{\rm op} \leq \exp\left(\frac{C R_U R_V}{\epsilon}\right)$. Fixing $t$ and perturbing in the direction $h = (h_1, h_2) \in \widetilde{C}^0$, we have
			\begin{align*}
				D_\Phi G_1(\Phi_t, t)(h)(u) & = h_1(u) + \int h_2(v) r^-_{\epsilon,t}(u, v) d\nu_t(v) \equiv h_1(u) + P^{\nu}_t h_2 \\
				D_\Phi G_2(\Phi_t, t)(h)(v) & = h_2(v) + \int h_1(u)r^-_{\epsilon,t}(u,v) d\mu_t(u) \equiv h_2(v) + P^{\mu}_t h_1
			\end{align*}
			Written more succinctly, $D_\Phi G(\Phi_t, t)(h) = (I + L_t) h$ where $L_t(h_1, h_2) = (P^\nu_t h_2, P^\mu_t h_1)$. As argued in \cite{carlier2024displacement}, by the Fredholm Alternative Theorem (Chapter 6 in \cite{brezis2011functional}), $D_{\Phi} G(\Phi_t, t): \widetilde{C}^0 \mapsto \widetilde{C}^0$ is invertible if $D_\Phi G(\Phi_t, t)$ is injective and $L_t$ is compact.
			
			To show injectivity, suppose that, for some $h \in \widetilde{C}^0$, we have $(I + L_t)h = 0$. The zero element in the quotient space $\widetilde{C}^0$ is the equivalent class $\{(\lambda, -\lambda):\lambda \in \R\}$. In this light,
			\begin{align*}
				h_1 + P^\nu_t h_2 = \lambda \quad \text{and} \quad h_2 + P^\mu_t h_1 = -\lambda.
			\end{align*}
			Now, we have $\int r^-_{\epsilon,t}(u,v) d\mu_t(u) = \int r^-_{\epsilon,t}(u,v) d\nu_t(v) = 1$ so that
			\begin{align*}
				\int h_1(u) d \mu_t(u) + \int h_2(v) d\nu_t(v) = \lambda = \int h_2(v) d\nu_t(v) + \int h_1(u) d\mu_t(u) = -\lambda \implies \lambda = 0.
			\end{align*}
			Therefore,
			\begin{align*}
				0 & = \int h_1(h_1 + P_t^\nu h_2) d\mu_t + \int h_2(h_2 + P_t^\mu h_1) d\nu_t \\
				& = \int \int \{h_1(u) + h_2(v)\}^2 r^-_{\epsilon,t}(u, v) d\mu_t(u) d\nu_t(v) \\
				& \implies h_1(u) = a \text{ and } h_2(v) = -a \quad \mu_t \otimes \nu_t\text{ -ae},
			\end{align*}
			where in the last step we used the fact that $r^-_{\epsilon,t}(u, v) > 0$ by Lemma \ref{lemma:EOT_unif_bounds}. Furthermore, $P_t^\nu h_2 = -a \implies h_1(u) = a$ for every $u$. Similarly, $h_2(v) = -a$ for every $v$. Thus, $(I + L_t) h = 0$ implies that $h = 0$ and hence $D_\Phi G(\Phi_t, t)$ is injective as a self-map of $\widetilde{C}^0$.
			
			Compactness of $L_t$ follows by Arzela-Ascoli's theorem. We have
			\begin{align*}
				& \left|P_t^\nu h_{2, n} \right| \leq \|h_{2, n}\|_\infty \int r^-_{\epsilon,t}(u, v) d\nu_t(v) = \|h_{2, n}\|_\infty.
			\end{align*}
			Furthermore,
			\begin{align*}
				\left|P_t^\nu h_{2, n}(u) -  P_t^\nu h_{2, n}(u') \right| & \leq \|h_{2, n}\|_\infty \int |r^-_{\epsilon,t}(u, v) - r^-_{\epsilon,t}(u', v)| d\nu_t(v) \\
				& \leq \|h_{2, n}\|_\infty \sup_{v \in \mathcal{V}} |r^-_{\epsilon,t}(u, v) - r^-_{\epsilon,t}(u', v)|
			\end{align*}
			Because the cost $u^\intercal v$ is arbitrarily smooth and the domains $\mathcal{U}$ and $\mathcal{V}$ are compact, $r^-_{\epsilon,t}(u, v)$ is uniformly continuous; in this light, $\{P_t^\nu h_{2, n}\}$ is bounded and equi-continuous and thus compact. The same reasoning applies to $\{P_t^\mu h_{1, n}\}$ and hence $L_t$ is compact.
			Thus, we have proven invertibility of $D_{\Phi} G(\Phi_t, t)$ as a self-map of $\widetilde{C}^0$, and it remains to bound its inverse's operator norm. Let $h \in \widetilde{C}^0$ and $g \in \widetilde{C}^0$ be such that $(I + L_t) h = g$ and choose the representative of $g$ to satisfy $\int g_1(u) d\mu_t(u) = \int g_2(v) d\nu_t(v)$. It can be shown that this choice yields the minimum of 
			\begin{align*}
				\|g\|^2_{\widetilde{L}^2_{Q_t}} := \min_\lambda \int (g_1 - \lambda)^2 d\mu_t + \int (g_2 + \lambda)^2 d\nu_t.
			\end{align*}
			We have
			\begin{align*}
				\int g_1(u) h_1(u) d\mu_t(u) + \int g_2(v) h_2(v) d\nu_t(v) = \int \{h_1(u) + h_2(v)\}^2 r^-_{\epsilon,t}(u, v) d\mu_t(u) d\nu_t(v).
			\end{align*}
			Let $h$ satisfy $\int h_1 d\mu_t = \int h_2 d\nu_t$ and notice that, by Lemma 3.3 in \cite{carlier2024displacement}, we have
			\begin{align*}
				\|h\|^2_{\widetilde{L}^2_{Q_t}} & = \|h_1\|^2_{L^2(\mu_t)} + \|h_2\|^2_{L^2(\nu_t)}  \leq \|h_1 + h_2\|^2_{L^2(\mu_t \otimes \nu_t)} \\
				& \leq e^{6 R_UR_V/\epsilon} \|h_1 + h_2\|^2_{L^2(Q_t)} \\
				& \leq e^{6 R_UR_V/\epsilon} \sqrt{\|g_1\|^2_{L^2(\mu_t)} +  \|g_2\|^2_{L^2(\nu_t)}} \sqrt{\|h_1\|^2_{L^2(\mu_t)} + \|h_2\|^2_{L^2(\nu_t)}}
			\end{align*}
			so that
			\begin{align*}
				\|h_1\|^2_{L^2(\mu_t)} + \|h_2\|^2_{L^2(\nu_t)} \leq e^{12 R_UR_V/\epsilon} (\|g_1\|^2_{L^2(\mu_t)} +  \|g_2\|^2_{L^2(\nu_t)}) = e^{12 R_UR_V/\epsilon}\| g\|^2_{\widetilde{L}^2_{Q_t}} \leq e^{12 R_UR_V/\epsilon}\|g\|^2_{\widetilde{C}^0}.
			\end{align*}
			Next, writing $h_1 = g_1 - P_t^\nu h_2$, we have, for $\lambda_1 + \lambda_2 = 0$:
			\begin{align*}
				\|h_1 + \lambda_1\|_\infty \leq \|g_1 + \lambda_1\|_\infty + e^{3 R_UR_V/\epsilon} \|h_2\|_{L^2(\nu_t)} \leq \|g_1 + \lambda_1\|_\infty +  e^{9 R_UR_V/\epsilon} \|g\|_{\widetilde{C}^0} 
			\end{align*}
            and similarly for $\|h_2 + \lambda_2\|_\infty$, thus 
            implying $\|h\|_{\widetilde{C}^0} \lesssim e^{9 R_UR_V/\epsilon} \|g\|_{\widetilde{C}^0}$.
			This concludes the proof that $\sup_{t \in [0, 1]} \|\{D_{\Phi} G(\Phi_t, t)\}^{-1}\|_{\rm op} \lesssim e^{C R_UR_V/\epsilon} $.
		\end{proof}
		\section{Data analysis with a three-category mediator}\label{app:job-corps-eot}
		
		Table~\ref{tab:job-corps-eot} reports the path-specific and natural effects from Section~\ref{sec:application} with year-2 employment divided into three categories: no employment, some employment, and employment in all 52 weeks. The partially identified effects are estimated via EOT with $\epsilon=1$. For enlargement, let $U_j(w,z)=\mu_1(w,z,j)-\mu_1(w,z,0)$ for $j=1,2$ and suppose $\|U\|_\infty\leq B=1500$ as in Section~\ref{sec:application}. The largest fitted $\|U\|_\infty$ observed in our analysis is \$877.25. Proposition~\ref{prop:population_bounds_discreteM} gives an enlargement of \$8.36 per endpoint. As in the binary-mediator analysis, the confidence intervals for the total, direct, and $A\to M\to Y$ effects are positive. The interval for $\chi_{P_2}$ is positive before enlargement, $[1.43,15.95]$, but includes zero after enlargement, $[-6.93,24.31]$. The intervals for $\chi_{P_3}$ and NIE include zero with and without enlargement. The NDE interval is positive before enlargement but includes zero after enlargement.
		
        		\begin{table}[!ht]
			\centering
			\small
			\caption{Job Corps EOT estimates and regions for year-3 weekly earnings with three-category year-2 employment as mediator, in 1995 dollars.}\label{tab:job-corps-eot}
			\setlength{\tabcolsep}{3pt}
			\renewcommand{\arraystretch}{1.12}
			\begin{tabular}{@{}lcccc@{}}
				\toprule
				& \multicolumn{2}{c}{Without enlargement} & \multicolumn{2}{c}{With enlargement} \\
				\cmidrule(lr){2-3}\cmidrule(l){4-5}
				Effect & Estimate/region & 95\% interval & Estimate/region & 95\% interval \\
				\midrule
				Total effect & $14.22$ & $[8.08,\ 20.36]$ & $14.22$ & $[8.08,\ 20.36]$ \\
				$\chi_{P_1}$: $A\to Y$ & $7.61$ & $[0.96,\ 14.27]$ & $7.61$ & $[0.96,\ 14.27]$ \\
				$\chi_{P_2}$: $A\to Z\to Y$ & $[6.41,\ 12.23]$ & $[1.43,\ 15.95]$ & $[-1.95,\ 20.59]$ & $[-6.93,\ 24.31]$ \\
				$\chi_{P_3}$: $A\to Z\to M\to Y$ & $[-9.29,\ -3.47]$ & $[-11.88,\ 0.54]$ & $[-17.65,\ 4.89]$ & $[-20.24,\ 8.90]$ \\
				$\chi_{P_4}$: $A\to M\to Y$ & $3.67$ & $[0.71,\ 6.62]$ & $3.67$ & $[0.71,\ 6.62]$ \\
				\addlinespace
				NDE & $[14.02,\ 19.84]$ & $[7.84,\ 24.99]$ & $[5.66,\ 28.21]$ & $[-0.50,\ 33.34]$ \\
				NIE & $[-5.62,\ 0.20]$ & $[-8.59,\ 4.69]$ & $[-13.99,\ 8.56]$ & $[-16.95,\ 13.05]$ \\
				\bottomrule
			\end{tabular}
			\par\smallskip\begin{minipage}{\linewidth}\footnotesize
			\end{minipage}
		\end{table}
		\clearpage
	\end{appendices}
	
\end{document}